\documentclass[10pt]{iopart}
\expandafter\let\csname equation*\endcsname\relax
\expandafter\let\csname endequation*\endcsname\relax
\usepackage{graphicx}% Include figure files
\usepackage{dcolumn}% Align table columns on decimal point
\usepackage[utf8]{inputenc}
\usepackage{orcidlink}
\usepackage{cite}

\usepackage{hyperref}% add hypertext capabilities

\usepackage{verbatim}
\usepackage{tabularx}
\usepackage{booktabs}
\usepackage{array}
\usepackage{braket}
\newcolumntype{C}[1]{>{\centering\let\newline\\\arraybackslash\hspace{0pt}}m{#1}}
\usepackage{multirow}
\usepackage{mathtools}

\usepackage{slashed}
\usepackage{tikz-feynman}
\usepackage{xcolor}
\usepackage{siunitx}
\usepackage{placeins}
\usepackage{amsmath}
\usepackage{amssymb}
\usepackage{bbold}
\usepackage{pifont}
\usepackage{subcaption}
\usepackage{enumitem}
\usepackage{xspace}
\usepackage{accsupp}
\DeclareMathOperator{\arctanh}{arctanh}

\newcommand{\beq}{\begin{equation}}
	\newcommand{\eeq}{\end{equation}}
\newcommand{\beqa}{\begin{eqnarray}}
	\newcommand{\eeqa}{\end{eqnarray}}

\newcommand{\RN}[1]{%
	\textup{\uppercase\expandafter{\romannumeral#1}}%
}

\DeclareFontEncoding{LS1}{}{}
\DeclareFontSubstitution{LS1}{stix}{m}{n}
\DeclareSymbolFont{stixletters}{LS1}{stix}{m}{it}
\DeclareMathAccent{\cev}{\mathord}{stixletters}{"91}
\DeclareMathAccent{\vec}{\mathord}{stixletters}{"92}
\DeclareMathAccent{\vecev}{\mathord}{stixletters}{"95}

\newlength{\halffill}
\newsavebox{\MYfootball}
\newsavebox{\MYtrileft}
\newsavebox{\MYtriright}
\newsavebox{\MYtrileftdec}
\newsavebox{\MYtrirightdec}
\newsavebox{\MYboxdiagram}
\newsavebox{\MYboxdiagramleftdec}
\newsavebox{\MYboxdiagramrightdec}
\newsavebox{\MYboxdiagrambothdec}
\newsavebox{\MYcrossedboxdiagram}
\newsavebox{\MYcrossedboxleftdec}
\newsavebox{\MYcrossedboxrightdec}
\newsavebox{\MYcrossedboxbothdec}
\def\myscalesymbols{0.25}
\def\myscalefootball{0.4}
\savebox{\MYtrileft}{\begin{tikzpicture}[scale=\myscalesymbols]
		\begin{feynman}
			\def\a{1cm}
			\def\b{0.86603cm}
			\vertex at (0,\a/2) (lu);
			\vertex at (0,-\a/2) (ld);
			\vertex at (\b,0) (r);
			\diagram*{
				(lu) -- (ld),
				(ld) -- (r),
				(r) -- (lu),
			};
		\end{feynman}
\end{tikzpicture}}
\savebox{\MYtrileftdec}{\begin{tikzpicture}[scale=\myscalesymbols]
		\begin{feynman}
			\def\a{1cm}
			\def\b{0.86603cm}
			\vertex at (0,\a/2) (lu);
			\vertex at (0,-\a/2) (ld);
			\vertex at (\b,0) (r);
			\diagram*{
				(lu) --[double] (ld),
				(ld) -- (r),
				(r) -- (lu),
			};
		\end{feynman}
\end{tikzpicture}}
\savebox{\MYtriright}{\begin{tikzpicture}[scale=\myscalesymbols]
		\begin{feynman}
			\def\a{1cm}
			\def\b{0.86603cm}
			\vertex at (0,\a/2) (lu);
			\vertex at (0,-\a/2) (ld);
			\vertex at (-\b,0) (r);
			\diagram*{
				(lu) -- (ld),
				(ld) -- (r),
				(r) -- (lu),
			};
		\end{feynman}
\end{tikzpicture}}
\savebox{\MYtrirightdec}{\begin{tikzpicture}[scale=\myscalesymbols]
		\begin{feynman}
			\def\a{1cm}
			\def\b{0.86603cm}
			\vertex at (0,\a/2) (lu);
			\vertex at (0,-\a/2) (ld);
			\vertex at (-\b,0) (r);
			\diagram*{
				(lu) -- [double] (ld),
				(ld) -- (r),
				(r) -- (lu),
			};
		\end{feynman}
\end{tikzpicture}}
\savebox{\MYfootball}{\begin{tikzpicture}[scale=\myscalefootball]
		\begin{feynman}
			\def\a{1cm}
			\def\b{0.86603cm}
			\vertex at (-\b/2,\a/3) (l);
			\vertex at (\b/2,\a/3) (r);
			\diagram*{
				(l)--[in=130,out=50](r),
				(r)--[in=-50,out=-130](l),
			};
		\end{feynman}
\end{tikzpicture}}
\savebox{\MYboxdiagram}{\begin{tikzpicture}[scale=\myscalesymbols]
		\begin{feynman}
			\def\a{1cm}
			\def\b{0.86603cm}
			\vertex at (-\a/2,\a/2) (lu);
			\vertex at (\a/2,\a/2) (ru);
			\vertex at (-\a/2,-\a/2) (ld);
			\vertex at (\a/2,-\a/2) (rd);
			\diagram*{
				(lu) -- (ru),
				(lu) -- (ld),
				(ru) -- (rd),
				(rd) -- (ld),
			};
		\end{feynman}
\end{tikzpicture}}
\savebox{\MYboxdiagramleftdec}{\begin{tikzpicture}[scale=\myscalesymbols]
		\begin{feynman}
			\def\a{1cm}
			\def\b{0.86603cm}
			\vertex at (-\a/2,\a/2) (lu);
			\vertex at (\a/2,\a/2) (ru);
			\vertex at (-\a/2,-\a/2) (ld);
			\vertex at (\a/2,-\a/2) (rd);
			\diagram*{
				(lu) -- (ru),
				(lu) -- [double](ld),
				(ru) -- (rd),
				(rd) -- (ld),
			};
		\end{feynman}
\end{tikzpicture}}
\savebox{\MYboxdiagramrightdec}{\begin{tikzpicture}[scale=\myscalesymbols]
		\begin{feynman}
			\def\a{1cm}
			\def\b{0.86603cm}
			\vertex at (-\a/2,\a/2) (lu);
			\vertex at (\a/2,\a/2) (ru);
			\vertex at (-\a/2,-\a/2) (ld);
			\vertex at (\a/2,-\a/2) (rd);
			\diagram*{
				(lu) -- (ru),
				(ru) -- [double](rd),
				(lu) -- (ld),
				(rd) -- (ld),
			};
		\end{feynman}
\end{tikzpicture}}
\savebox{\MYboxdiagrambothdec}{\begin{tikzpicture}[scale=\myscalesymbols]
		\begin{feynman}
			\def\a{1cm}
			\def\b{0.86603cm}
			\vertex at (-\a/2,\a/2) (lu);
			\vertex at (\a/2,\a/2) (ru);
			\vertex at (-\a/2,-\a/2) (ld);
			\vertex at (\a/2,-\a/2) (rd);
			\diagram*{
				(lu) -- (ru),
				(lu) -- [double](ld),
				(ru) --[double] (rd),
				(rd) -- (ld),
			};
		\end{feynman}
\end{tikzpicture}}
\savebox{\MYcrossedboxdiagram}{\begin{tikzpicture}[scale=\myscalesymbols]
		\begin{feynman}
			\def\a{1cm}
			\def\b{0.86603cm}
			\vertex at (-\a/2,\a/2) (lu);
			\vertex at (\a/2,\a/2) (ru);
			\vertex at (-\a/2,-\a/2) (ld);
			\vertex at (\a/2,-\a/2) (rd);
			\diagram*{
				(lu) -- (rd),
				(lu) -- (ld),
				(ru) -- (rd),
				(ru) -- (ld),
			};
		\end{feynman}
\end{tikzpicture}}
\savebox{\MYcrossedboxleftdec}{\begin{tikzpicture}[scale=\myscalesymbols]
		\begin{feynman}
			\def\a{1cm}
			\def\b{0.86603cm}
			\vertex at (-\a/2,\a/2) (lu);
			\vertex at (\a/2,\a/2) (ru);
			\vertex at (-\a/2,-\a/2) (ld);
			\vertex at (\a/2,-\a/2) (rd);
			\diagram*{
				(lu) -- (rd),
				(lu) --[double] (ld),
				(ru) -- (rd),
				(ru) -- (ld),
			};
		\end{feynman}
\end{tikzpicture}}
\savebox{\MYcrossedboxrightdec}{\begin{tikzpicture}[scale=\myscalesymbols]
		\begin{feynman}
			\def\a{1cm}
			\def\b{0.86603cm}
			\vertex at (-\a/2,\a/2) (lu);
			\vertex at (\a/2,\a/2) (ru);
			\vertex at (-\a/2,-\a/2) (ld);
			\vertex at (\a/2,-\a/2) (rd);
			\diagram*{
				(lu) -- (rd),
				(lu) -- (ld),
				(ru) --[double] (rd),
				(ru) -- (ld),
			};
		\end{feynman}
\end{tikzpicture}}
\savebox{\MYcrossedboxbothdec}{\begin{tikzpicture}[scale=\myscalesymbols]
		\begin{feynman}
			\def\a{1cm}
			\def\b{0.86603cm}
			\vertex at (-\a/2,\a/2) (lu);
			\vertex at (\a/2,\a/2) (ru);
			\vertex at (-\a/2,-\a/2) (ld);
			\vertex at (\a/2,-\a/2) (rd);
			\diagram*{
				(lu) -- (rd),
				(lu) --[double] (ld),
				(ru) --[double] (rd),
				(ru) -- (ld),
			};
		\end{feynman}
\end{tikzpicture}}
\DeclareRobustCommand\diagsym[2]{\BeginAccSupp{method=escape,ActualText={#2}}\usebox{#1}\EndAccSupp{}\,\xspace}
\newcommand\football{\diagsym{\MYfootball}{[symbol:football]}}
\newcommand\trileft{\diagsym{\MYtrileft}{[symbol:triangle-left]}}
\newcommand\triright{\diagsym{\MYtriright}{[symbol:triangle-right]}}
\newcommand\trileftdec{\diagsym{\MYtrileftdec}{[symbol:triangle-left-decuplet]}}
\newcommand\trirightdec{\diagsym{\MYtrirightdec}{[symbol:triangle-right-decuplet]}}
\newcommand\boxdiagram{\diagsym{\MYboxdiagram}{[symbol:planar-box]}}
\newcommand\boxdiagramleftdec{\diagsym{\MYboxdiagramleftdec}{[symbol:planar-box-left-decuplet]}}
\newcommand\boxdiagramrightdec{\diagsym{\MYboxdiagramrightdec}{[symbol:planar-box-right-decuplet]}}
\newcommand\boxdiagrambothdec{\diagsym{\MYboxdiagrambothdec}{[symbol:planar-box-both-decuplet]}}
\newcommand\crossedboxdiagram{\diagsym{\MYcrossedboxdiagram}{[symbol:crossed-box]}}
\newcommand\crossedboxleftdec{\diagsym{\MYcrossedboxleftdec}{[symbol:crossed-box-left-decuplet]}}
\newcommand\crossedboxrightdec{\diagsym{\MYcrossedboxrightdec}{[symbol:crossed-box-right-decuplet]}}
\newcommand\crossedboxbothdec{\diagsym{\MYcrossedboxbothdec}{[symbol:crossed-box-both-decuplet]}}
\definecolor{mplblue}{rgb}{0.0,0.0,1.0}
\definecolor{tabblue}{rgb}{0.122, 0.467, 0.706}
\definecolor{mplcyan}{rgb}{0.0,1.0,1.0}
\definecolor{mplgreen}{rgb}{0.0,0.501960784314,0.0}
\definecolor{mpldarkgreen}{rgb}{0.0, 0.392, 0.0}
\definecolor{mplred}{rgb}{1.0,0.0,0.0}
\definecolor{tabred}{rgb}{0.839, 0.153, 0.157}
\definecolor{taborange}{rgb}{1.000, 0.498, 0.055}
\definecolor{tabpink}{rgb}{0.890, 0.467, 0.761}
\definecolor{tabbrown}{rgb}{0.549, 0.337, 0.294}

\usepackage{times}

\makeatletter

\def\@makefnmark{\hbox{$^{\@thefnmark}\m@th$}}
\long\def\@makefntext#1{\parindent 1em\noindent
	\makebox[1em][l]{\footnotesize\rm$^{\@thefnmark}\m@th$}%
	\footnotesize\rm #1}
\makeatother

\begin{document}

\title[Two-meson exchange $YN$ potential with explicit SU(3) symmetry breaking II]{Two-meson exchange hyperon-nucleon potential with explicit SU(3) symmetry breaking II: Planar and crossed box diagrams}
\author{Raphael Krueger \orcidlink{0009-0008-2463-977X}, Hermann Krebs \orcidlink{0000-0002-2263-0308}, Evgeny Epelbaum \orcidlink{0000-0002-7613-0210}}

\address{Ruhr-Universit\"at Bochum, Fakult\"at f\"ur Physik und Astronomie, Institut f\"ur Theoretische Physik II, D-44780 Bochum, Germany}

\eads{\mailto{raphael.krueger@rub.de},
\mailto{hermann.krebs@rub.de},
\mailto{evgeny.epelbaum@rub.de}}

\begin{abstract}
We complete the derivation of the strangeness $S=-1$ hyperon-nucleon two-meson exchange potential with intermediate decuplet baryon excitations in the framework of chiral effective field theory. As in our first paper on this topic, we account for flavor SU(3) symmetry breaking effects, stemming not only from different meson masses, but also from different SU(3) octet and decuplet baryon masses. We describe in detail the derivation of the planar and crossed box diagrams by reducing their analytic structure to that of the triangle diagram considered in our first paper. Similarly to the triangle contributions, the planar and crossed box diagrams also feature anomalous thresholds, which are related to the leading Landau singularity of the triangle diagram. We also provide coordinate-space results for selected potentials and compare them with previous calculations.
\end{abstract}

\vspace{2pc}

\maketitle
\setcounter{footnote}{0}
\section{Introduction}\label{sec:introduction}

In an earlier publication~\cite{ourFirstPaper}, we have worked towards a consistent hyperon-nucleon ($YN$) two-meson exchange potential in the strangeness $S=-1$ sector with explicit SU(3) symmetry breaking, and also presented results for the football and triangle diagrams. Our potential is developed in the framework of chiral effective field theory (EFT)~\cite{Weinberg:1990rz,Weinberg:1991um}, which is based on the chiral symmetry of QCD and allows for a systematic inclusion of higher-order terms. This is achieved by expanding in $Q/\Lambda_b$, where $Q\in\{\vert\mathbf p\vert, M\}$ is the soft scale, $\mathbf p$ refers to the external three-momenta of the baryons in the center-of-mass frame, $M$ denotes the masses of the light pseudoscalar mesons identified with the Nambu--Goldstone bosons of the spontaneously broken chiral symmetry, and $\Lambda_b$ is the breakdown scale of chiral EFT. A chiral EFT potential then consists of a Goldstone-boson exchange contribution, constrained by chiral symmetry, and short-range contact interactions, which must be fitted to data. In the present paper, we continue our previous development of the SU(3)-symmetry-breaking $YN$ two-meson exchange potential~\cite{ourFirstPaper} by computing the remaining planar and crossed box diagrams. This completes the derivation of the two-meson exchange potential, which we then analyze in coordinate space.

We develop our two-meson exchange potential up to next-to-leading order (NLO). By taking the complete meson and baryon octets into account, we formulate the potential with all terms allowed by flavor SU(3) symmetry. Additionally, we include intermediate decuplet baryon excitations using the formulation of Ref.~\cite{Hemmert:1997ye}. However, we depart from the exact flavor SU(3) symmetry by considering explicit SU(3) symmetry breaking for all hadron masses. This is achieved in the following way. First, we use the physical values of the meson masses, analogously to previous NLO $YN$ two-meson exchange potentials~\cite{Petschauer2011,Petschauer:2013axa,Haidenbauer:2013oca,Haidenbauer:2019boi,Petschauer:2020urh}. Second, we also include flavor SU(3) symmetry breaking in the baryon masses, which we first considered in Ref.~\cite{ourFirstPaper}. The existing potentials in Refs.~\cite{Petschauer2011,Petschauer:2013axa,Haidenbauer:2013oca,Haidenbauer:2019boi,Petschauer:2020urh} did not take these effects into account since they treat baryon mass differences as higher-order corrections in one-loop calculations, motivated by the chiral expansion of the octet baryon masses, $m_B=m_8+\mathcal O(Q^2/\Lambda_b)$, where $m_8$ is the octet baryon mass in the chiral limit. As an SU(3) generalization of Ref.~\cite{Kaiser:1998wa}, Refs.~\cite{Petschauer2011,Petschauer:2013axa} have further considered intermediate decuplet excitations in the same fashion, while assigning the resulting decuplet-octet baryon mass difference to the soft scale: $m_{10}-m_8\sim Q$. Here, we go one step further and consider flavor-SU(3)-symmetry-breaking effects by assigning baryon mass differences to the soft scale, $m_{B_i}-m_{B_j}\sim Q$. Only the $\Lambda \Sigma$ mass difference is treated differently by counting it as being of the same order as the kinetic energy in the Lippmann--Schwinger equation, $m_\Sigma-m_\Lambda\sim p^2/m\sim Q^3/\Lambda_b^2$\footnote{Here, $m$ denotes the baryon mass, and we use $m\sim \Lambda_b^2/Q$, in line with the common approach in the few-baryon sector~\cite{Epelbaum:2019kcf}.}, which formally enables $\Lambda N\leftrightarrow\Sigma N$ transitions in the coupled-channel formalism. Consequently, the $\Lambda$ and $\Sigma$ baryons are assigned a common averaged hyperon mass $m_Y$ in the loop diagrams. While any average can be used up to the order considered, we employ the Gell-Mann--Okubo average $m_Y=(3m_\Lambda+m_\Sigma)/4=(m_N+m_\Xi)/2$ for numerical applications in this paper.

In order to compute the planar and crossed box diagrams, we use the formalism laid out in our previous work~\cite{ourFirstPaper}. Specifically, all diagrams are split up into a numerical isospin-dependent prefactor and a kinematic potential. While the former depends on flavor SU(3) symmetry and is calculated straightforwardly, the computation of the latter is not trivial and forms the main body of this paper. Employing the heavy baryon formalism, we calculate the spectral functions of the $YN$ two-meson exchange potentials. Using Cutkosky cutting rules~\cite{Cutkosky:1960sp}, we reexpress the process as $B\bar B\rightarrow$ two mesons $\rightarrow B\bar B$, which simplifies our calculations significantly. These results are verified independently with a straightforward calculation of the spectral functions using Feynman diagrams. Since we can rewrite the planar and crossed box diagrams to resemble the triangle diagram with the help of derivatives and partial fraction decomposition, we can use significant parts of our previous calculations in Ref.~\cite{ourFirstPaper}. Then, just as for the triangle diagrams, we encounter anomalous contributions~\cite{Karplus:1958zz,Nambu:1958zze,Zwicky:2016lka,Zhiboedov,Hannesdottir:2022bmo} related to the leading Landau singularity~\cite{Landau:1959fi} of the triangle diagram for the $\pi K$, $\eta K$, and $KK$ exchanges when an intermediate nucleon is adjacent to a heavier external hyperon. The corresponding anomalous thresholds lie slightly below the normal ones at the total mass of the exchanged mesons. Within the calculation based on Cutkosky cutting rules of Ref.~\cite{ourFirstPaper}, we obtain the anomalous contribution by further setting the intermediate nucleon ``on-shell''. However, this on-shell condition can only be fulfilled for complex-valued loop momenta, i.e., the pole of the nucleon propagator lies off the real integration contour. Such a configuration cannot be treated with standard Cutkosky cutting rules formulated with delta functions. Instead, we make use of a generalized cutting rule by evaluating the integral along a circular contour around the complex-valued nucleon propagator pole, i.e., as its residue. This procedure corresponds to obtaining the anomalous contribution through an analytic continuation in the intermediate baryon mass from the case where no anomalous term is present.

We briefly recall the results of Ref.~\cite{ourFirstPaper} to present a complete overview of all two-meson exchange spectral functions. There, the isospin basis~\cite{Polinder:2006zh,Haidenbauer:2013oca,Haidenbauer:2023qhf,deSwart:1963pdg} is used, where the baryons are collected in their respective isospin structures, the doublet $N=(p,n)^T$, the triplet $\mathbf{\Sigma}=(-\Sigma^+,\Sigma^0,\Sigma^-)^T$, and the singlet $\Lambda$. The potential of the process $B_1(\mathbf p)+B_2(-\mathbf p)\rightarrow B_1'(\mathbf p')+B_2'(-\mathbf p')$ in the center-of-mass frame then reads
\begin{equation}
	V(B_1B_2\rightarrow B_1'B_2')=(-)^{\#(\Sigma^+)}\sum_I\langle I^1I^1_3I^2I^2_3\ket{II_3}\langle I^{1'}I^{1'}_3I^{2'}I^{2'}_3\ket{II_3}V_I\,,\label{eq:isospin-basis-introduction}
\end{equation}
where $I^{i}$ ($I^{i}_3$) denote the isospin (and its third component) of baryon $B_i$, $I$ ($I_3$) is the total isospin (and its third component) of the initial and final two-baryon states, and $(-)^{\#(\Sigma^+)}$ accounts for the minus sign in $\mathbf\Sigma$. The Clebsch--Gordan coefficients\footnote{Notice that we follow a convention where only the Clebsch--Gordan coefficients for direct no-strangeness-exchange diagrams $YN\rightarrow Y'N'$ are used; see Appendix~\ref{sec:exchange-diagrams-momentum-space} for the motivation and further implications of this choice.} help to decompose the original process into the isospin potentials $V_I$. All possible $YN$ isospin channels are $\Lambda N\rightarrow \Lambda N$ $(I=1/2)$, $\Lambda N\leftrightarrow\Sigma N$ $(I=1/2)$, and $\Sigma N\rightarrow \Sigma N$ $(I=1/2,\,3/2)$. We split the isospin potentials into $V_I=\mathcal N\mathcal V$, where $\mathcal N$ is an isospin-dependent prefactor containing the isospin factors and coupling constants, constrained by SU(3) symmetry, and $\mathcal V$ represents a purely kinematic potential. For the two-meson exchanges, $V_I$ can be decomposed as $V_I=V_{I;C}+V_{I;S}\,\boldsymbol\sigma_1\cdot\boldsymbol\sigma_2+V_{I;T}\,\mathbf q\cdot\boldsymbol\sigma_1\,\mathbf q\cdot\boldsymbol\sigma_2$ into a central ($C$), spin-spin ($S$), and tensor ($T$) contribution. We compute the spectral functions $\rho_{C,S,T}$, which define the (non-polynomial part of the) isospin potentials through the spectral representation
\begin{equation}
	V_{I;\,C,S,T}(q^2)=\sum_\text{diagrams}\frac 2\pi\int_{\mu_\text{thr.}}^\infty d\mu\mu\frac{\rho_{C,S,T}(\mu)}{\mu^2-q^2}\,,
\end{equation}
where we suppress the dependence of the spectral functions $\rho_{C,S,T}$ on the isospin $I$ for simplicity. The four-momentum transfer is $q^\mu=(q_0,\mathbf q)$ with $\mathbf q=\mathbf p'-\mathbf p$ (in practice, the integral is subtracted as described in Ref.~\cite{ourFirstPaper}; the subtraction constants are polynomials in $\mathbf q^2$ and can be absorbed into contact terms). Here, $q_0$ is a possible soft energy transfer, with $q_0=0$ for no-strangeness-exchange diagrams $YN\rightarrow Y'N'$ and $q_0=m_N-m_Y$ for strangeness-exchange diagrams $YN\rightarrow N'Y'$. Depending on the diagram, the threshold $\mu_\text{thr.}$ is either the normal threshold at the sum of the two meson masses, or the anomalous one slightly below, see Sec.~\ref{sec:2ME-coordinate-space-visualization} for formulae and values.

The spectral function of the football diagram \football is
\begin{align}
	\rho^{\football}_C
	&=\frac{\mathcal N^{\football}}{96\pi}\left\{ -\frac{w^3}\mu+\frac{\delta m^2}{\mu^2}\frac{w}\mu\left(3\frac{(M_1^2-M_2^2)^2}{\mu^2}+w^2\right)\right\}\,,\label{eq:football-spectral-function-C}
\end{align}
where the isospin-dependent prefactor $\mathcal N^{\football}$ depends on the exchanged mesons and is given in Ref.~\cite{ourFirstPaper}. The masses of the exchanged mesons are $M_1$ and $M_2$, the energy $w$ is defined via $w=\sqrt{(\mu^2-(M_1+M_2)^2)(\mu^2-(M_1-M_2)^2)/\mu^2}$, and we encounter baryon mass differences through $\delta m=-q_0$. For the left triangle diagram \trileft, we also encounter a baryon mass difference $\delta_1=m_1-m_{1I}$ between the initial baryon $B_1$ and intermediate baryon $B_1^I$, with masses $m_1$ and $m_{1I}$, respectively. Analogously, we define $\delta_2$ for \triright. Further, we introduce $v_0=\delta m/\mu$, $\vert\mathbf v\vert=\sqrt{1-v_0^2}$, $\omega_{1,2}=\sqrt{M_{1,2}^2+w^2/4}$, $a_{1,2}=(\pm \delta_{1,2}-v_0\omega_1)/\vert\mathbf v\vert$, $b_{1,2}=2a_{1,2}/w$, and $C_0=\vert\mathbf v\vert^2(-\mu^2+M_1^2+M_2^2)/2-v_0^2w^2/4$. The spectral functions of the triangle diagrams \trileft and \triright then read
\begin{align}
	\rho^{\trileft}_C&=-\frac{\mathcal N^{\trileft}}{16\pi}\frac{w}\mu\Biggl\{(\mu^2-(M_1^2+M_2^2))\left(1-v_0^2\right)-\frac{w^2}6\left(1-4v_0^2\right)\nonumber\\
	&\hspace{1cm}+(2\delta_1-\delta m)(a_1\vert\mathbf v\vert+v_0(\omega_1-\omega_2))\Biggl.\nonumber\\
	&\hspace{1cm}+\Biggl.(2\delta_1-\delta m)\frac 2w\left(\frac{C_0}{\vert\mathbf v\vert }-\vert\mathbf v\vert a_1^2-a_1v_0(\omega_1-\omega_2)\right)\arctan\left(\frac 1{b_1}\right)\Biggr\}\,,\label{eq:triangle-left-spectral-function-C}\\
	\rho_{C,\,a}^{\trileft}&=\mathcal N^{\trileft}\frac{2\delta_1-\delta m}{8\mu\vert\mathbf v\vert}\left(-\frac{w^2}4-\mathbf v^2a_1^2-\omega_1\omega_2\mathbf v^2-a_1(\omega_1-\omega_2)v_0\vert\mathbf v\vert\right)\,,\label{eq:triangle-left-spectral-function-Ca}\\
		\rho^{\triright}_C&=-\frac{\mathcal N^{\triright}}{16\pi}\frac{w}\mu\Biggl\{(\mu^2-(M_1^2+M_2^2))\left(1-v_0^2\right)-\frac{w^2}6\left(1-4v_0^2\right)\nonumber\\
	&\hspace{1cm}+(-2\delta_2-\delta m)(a_2\vert\mathbf v\vert+v_0(\omega_1-\omega_2))\Biggl.\nonumber\\
		&\hspace{1cm}+\Biggl.(-2\delta_2-\delta m)\frac 2w\left(\frac{C_0}{\vert\mathbf v\vert }-\vert\mathbf v\vert a_2^2-a_2v_0(\omega_1-\omega_2)\right)\arctan\left(\frac 1{b_2}\right)\Biggr\}\,,\label{eq:triangle-right-spectral-function-C}\\
	\rho_{C,\,a}^{\triright}&=\mathcal N^{\triright}\frac{2\delta_2+\delta m}{8\mu\vert\mathbf v\vert}\left(-\frac{w^2}4-\mathbf v^2a_2^2-\omega_1\omega_2\mathbf v^2-a_2(\omega_1-\omega_2)v_0\vert\mathbf v\vert\right)\,,\label{eq:triangle-right-spectral-function-Ca}
\end{align}
where the subscript $a$ indicates an anomalous contribution, its absence a normal contribution, and the isospin-dependent prefactors are given in Ref.~\cite{ourFirstPaper}. The anomalous contributions only exist if an intermediate nucleon is adjacent to an external hyperon, and they start at the anomalous threshold, see Eqs.~(\ref{eq:threshold-anom-piK}) to~(\ref{eq:threshold-anom-KK}). This can only occur for diagrams involving kaons, i.e., for the $\pi K$, $\eta K$, and $KK$ exchanges. The football and triangle diagrams contribute only to the central potential. Throughout this manuscript, we denote all possible diagram types with the pictograms \football, \trileft, \trileftdec, \triright, \trirightdec, \mbox{\boxdiagram,} \mbox{\boxdiagramleftdec,} \mbox{\boxdiagramrightdec,} \mbox{\boxdiagrambothdec,} \mbox{\crossedboxdiagram,} \crossedboxleftdec, \crossedboxrightdec, and \crossedboxbothdec, where double lines indicate intermediate decuplet baryons.

Our paper is organized as follows. We begin directly with the calculation of the spectral functions for the planar and crossed box diagrams in Secs.~\ref{sec:planar-box} and \ref{sec:crossed-box}, respectively. In Sec.~\ref{sec:2ME-coordinate-space-visualization}, we then compare our $YN$ two-meson exchange potentials in coordinate space with previous results for selected channels. Finally, we summarize our results in Sec.~\ref{sec:summary}. Further calculations and technical details are relegated to the Appendices~\ref{sec:planar-box-alternative} to \ref{sec:exchange-diagrams-momentum-space}.

\section{Planar box diagram}\label{sec:planar-box}
We calculate the planar box diagram by splitting its isospin potential into two factors, $V^{\boxdiagram}_I=\mathcal N^{\boxdiagram}\mathcal V^{\boxdiagram}$, which are both computed following the formalism laid out in Ref.~\cite{ourFirstPaper}. First, the isospin-dependent prefactor $\mathcal N^{\boxdiagram}$ is calculated in Sec.~\ref{sec:planar-box-isospin}. Subsequently, we discuss when and how the planar box diagram is split into the iterated and irreducible part in Sec.~\ref{sec:iterated-planar-box-diagram}. The kinematic potential $\mathcal V^{\boxdiagram}$ is finally computed in Sec.~\ref{sec:planar-box-kinematics}.
%%%%%%%%%%%%%%%%%%%%%%%%%%%%%%%%%%%%
%%%%%%%%%%%%%%%%%%%%%%%%%%%%%%%%%%%%
\subsection{Isospin-dependent part}\label{sec:planar-box-isospin}

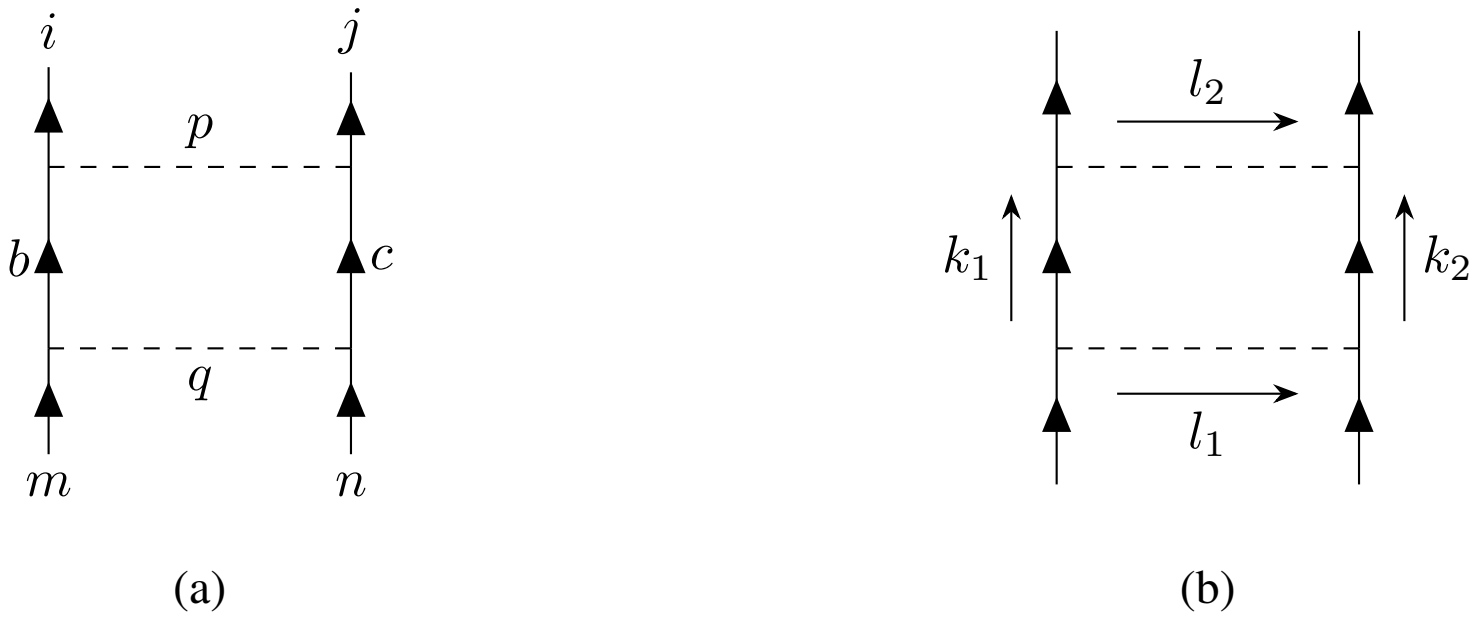
\begin{figure}
	\centering
	\begin{subfigure}{0.49\textwidth}
		\centering
		\begin{tikzpicture}
				\useasboundingbox (-0.6,-1.8) rectangle (2.6,1.8);
			\begin{feynman}
				\def \l{1.5cm}
				\def\o{2.cm}
				\def\u{0.6cm}
				\vertex at (0,-\l) (ld) {$m$};
				\vertex at (0,0) (lm);
				\vertex at (0,\l) (lu) {$i$};
				\vertex at (0,\u) (lum);
				\vertex at (0,-\u) (ldm);
				\vertex at (\o,-\l) (rd) {$n$};
				\vertex at (\o,0) (rm);
				\vertex at (\o,\l) (ru) {$j$};
				\vertex at (\o,\u) (rum);
				\vertex at (\o,-\u) (rdm);
				\diagram* {
					(ld)--[fermion](ldm),
					(ldm)--[fermion,edge label=$b$](lum),
					(lum)--[fermion](lu),
					(rd)--[fermion](rdm),
					(rdm)--[fermion,edge label'=$c$](rum),
					(rum)--[fermion](ru),
					(lum)--[dashed,edge label=$p$](rum),
					(rdm)--[dashed,edge label=$q$](ldm),
				};
			\end{feynman}
		\end{tikzpicture}
		\caption{}
		\label{fig:planar-box-isospin}
	\end{subfigure}
	\hfill
	\begin{subfigure}{0.49\textwidth}
		\centering
		\begin{tikzpicture}
				\useasboundingbox (-0.6,-1.8) rectangle (2.6,1.8);
			\begin{feynman}
				\def \l{1.5cm}
				\def\o{2.cm}
				\def\u{0.6cm}
				\vertex at (0,-\l) (ld);
				\vertex at (0,0) (lm);
				\vertex at (0,\l) (lu) ;
				\vertex at (0,\u) (lum);
				\vertex at (0,-\u) (ldm);
				\vertex at (\o,-\l) (rd) ;
				\vertex at (\o,0) (rm);
				\vertex at (\o,\l) (ru) ;
				\vertex at (\o,\u) (rum);
				\vertex at (\o,-\u) (rdm);
				\diagram* {
					(ld)--[fermion](ldm),
					(ldm)--[fermion,momentum=$k_1$](lum),
					(lum)--[fermion](lu),
					(rd)--[fermion](rdm),
					(rdm)--[fermion,momentum'=$k_2$](rum),
					(rum)--[fermion](ru),
					(lum)--[dashed,momentum={[arrow shorten=.2] $l_2$}](rum),
					(ldm)--[dashed,momentum'={[arrow shorten=.2] $l_1$}](rdm),
				};
			\end{feynman}
		\end{tikzpicture}
		\caption{}
		\label{fig:planar-box-kinematics}
	\end{subfigure}
	\caption{Planar box diagram. (a) Notation for the isospin-dependent part: in Cartesian fields $\psi_m\psi_n\rightarrow\psi_i\psi_j$ with exchanged mesons $\phi_p$ and $\phi_q$, and intermediate baryons $\psi_b$ and $\psi_c$. (b) Notation for the kinematic potential: the exchanged mesons have momenta $l_1$ and $l_2$, while the intermediate baryons have momenta $k_1$ and $k_2$.}
	\label{fig:planar-box}
\end{figure}

The isospin-dependent part of the planar box diagram with intermediate octet baryons (denoted by \boxdiagram) in terms of external Cartesian baryon fields $\psi_i$ (see also Fig.~\ref{fig:planar-box-isospin}) is
\begin{equation}
	\mathcal M^{\boxdiagram}[i,j;m,n]\coloneqq\sum_{p,q,b,c}^{'}H_1[p,b,i]H_1[p,c,j]H_1[q,m,b]H_1[q,n,c]\,,\label{eq:M-box-original}
\end{equation}
where the function $H_1$ contains the flavor SU(3) structure of the axial-vector coupling, see Ref.~\cite{ourFirstPaper}.
The $'$ symbol indicates that we pick out the relevant $p$, $q$, $b$, and $c$ for the process considered. Recall that, for the meson indices $p$ and $q$, we use $p,q= \{1,2,3 \}$ for a pion, $p,q= \{ 4,5,6,7\}$ for a kaon, and $p,q=8$ for an eta meson. Similarly, $b,c=\{ 1,2,3\}$ for an intermediate $\Sigma$ baryon, $b,c=8$ for an intermediate $\Lambda$ baryon, and $b,c=\{4,5,6,7\} $ for both intermediate nucleon and cascade states.

In the convenient isospin basis~\cite{Polinder:2006zh,Haidenbauer:2013oca,Haidenbauer:2023qhf,deSwart:1963pdg,ourFirstPaper}, the final planar box potential for the process $B_1B_2\rightarrow B_1'B_2'$ reads
\begin{align}
	V^{\boxdiagram}(B_1B_2\rightarrow B_1'B_2')
	&=(-)^{\#(\Sigma^+)}\sum_{I}C^{B_1B_2B_1'B_2'}(I)\mathcal N^{\boxdiagram} \mathcal V^{\boxdiagram}\,,
\end{align}
where $C^{B_1B_2B_1'B_2'}$ represents the Clebsch--Gordan coefficients of Eq.~(\ref{eq:isospin-basis-introduction}), $\mathcal N^{\boxdiagram}$ is the isospin-dependent prefactor of the \boxdiagram diagram, and $\mathcal V^{\boxdiagram}$ is the purely kinematic potential calculated in Sec.~\ref{sec:planar-box-kinematics}. It is advantageous to express the isospin structure of the planar box diagram \boxdiagram with only intermediate octet baryons in terms of that of the one-meson exchange (1ME), which was computed in Ref.~\cite{ourFirstPaper}. Using isospin conservation and the orthogonality relation of the Clebsch--Gordan coefficients, one can easily show
\begin{equation}
	\mathcal N^{\boxdiagram}=\mathcal N^{\text{1ME}}\mathcal N^{\text{1ME}}\,,
\end{equation}
which leads to
\begin{align}
\mathcal N^{\boxdiagram} &=\mathcal I^{\boxdiagram}(I)f_{B_1B_1^IP_1}f_{B_2B_2^IP_1}f_{B_1^IB_1'P_2}f_{B_2^IB_2'P_2}\,,\label{eq:planar-box-isospin}
\end{align}
where $P_1$ ($P_2$) is the lower (upper) meson in Fig.~\ref{fig:planar-box}, with Cartesian label $q$ ($p$) and momentum $l_1$ ($l_2$), $B_{1,2}^I$ are the intermediate baryons, the isospin-basis axial-vector couplings $f_{BB'P}$ can be found in Ref.~\cite{ourFirstPaper}, and
\begin{equation}
	\mathcal I^{\boxdiagram}(I)=\mathcal I^{\text{1ME}}(I)\mathcal I^{\text{1ME}}(I)\,.
\end{equation}
The resulting isospin factors, obtained from the one-meson exchange isospin factors, are listed in Tab.~\ref{tab:isospin-factors-planar-box}. They are equivalent to the ones in Ref.~\cite{Haidenbauer:2013oca}. Furthermore, the isospin-dependent prefactors $\mathcal N^{\boxdiagram}$, and thus in turn the isospin factors $\mathcal I^{\boxdiagram}(I)$, fulfill the SU(3) symmetry relations discussed in Ref.~\cite{ourFirstPaper}.

\begin{table}
	\centering
	\caption{Isospin factors $\mathcal I^{\boxdiagram}(I)$ for the two-meson exchange planar box diagrams. $B_1^I$ ($B_2^I$) denotes the intermediate octet baryon at the left (right) baryon leg. Further, the order of the exchanged mesons matters: the first meson $P_1$ corresponds to the lower meson depicted in Fig.~\ref{fig:planar-box} (with Cartesian label $q$ and four-momentum $l_1^\mu$), while the second meson $P_2$ refers to the upper one (with Cartesian label $p$ and four-momentum $l_2^\mu$). Blank spaces denote diagrams forbidden by strangeness conservation, while dashes ``--'' refer to vanishing diagrams due to zero-valued axial-vector vertices.}\label{tab:isospin-factors-planar-box}
	\setlength{\tabcolsep}{.8em}

	\resizebox{\textwidth}{!}{
	\begin{tabular}{@{\hspace{.2em}}cc @{\extracolsep{\halffill}} c|c cccccccc@{\hspace{.2em}}}
		\specialrule{1pt}{0pt}{0pt}
		\rule{0pt}{1.2em}channel&\multirow{2}{*}{$B_1^IB_2^I$}&&\multirow{2}{*}{$\pi\pi$}&\multirow{2}{*}{$\eta\eta$}&\multirow{2}{*}{$KK$}&\multirow{2}{*}{$\pi\eta$}&\multirow{2}{*}{$\eta\pi$}&\multirow{2}{*}{$\pi K$}&\multirow{2}{*}{$\eta K$}&\multirow{2}{*}{$K\pi $}&\multirow{2}{*}{$K\eta $}\\
		(isospin)&&&&&&&&&&&\rule[-0.5em]{0pt}{1.2em}\\\hline
		\rule{0pt}{1.2em}$NN\rightarrow NN$&&&&&&&&&&&\\
		$(I=0)$&$NN$&&9&1&&$-3$&$-3$&&&&\rule[-0.5em]{0pt}{1.2em}\\
		\rule{0pt}{1.2em}$(I=1)$&$NN$&&1&1&&1&1&&&&\rule[-0.5em]{0pt}{1.2em}\\\hline
		\rule{0pt}{1.2em}$\Lambda N\rightarrow \Lambda N$&&&&&&&&&&&\\
		$(I=1/2)$&$\Sigma N$&&3&--&&--&--&3&--&&\\
		&$\Lambda N$&&--&1&&--&--&--&1&&\\
		&$N\Sigma $&&&&3&&&&&3&--\\
		&$N\Lambda $&&&&1&&&&&--&1\rule[-0.5em]{0pt}{1.2em}\\\hline
		\rule{0pt}{1.2em}$\Lambda N\rightarrow \Sigma N$&&&&&&&&&&&\\
		$(I=1/2)$&$\Sigma N$&&$2\sqrt 3$&--&&$-\sqrt 3$&--&$\sqrt 3$&--&&\\
		&$\Lambda N$&&--&--&&--&$-\sqrt 3$&--&$-\sqrt 3$&&\\
		&$N\Sigma $&&&&$\sqrt 3$&&&&&$2\sqrt 3$&$-\sqrt 3$\\
		&$N\Lambda $&&&&$-\sqrt 3$&&&&&$-\sqrt 3$&--\rule[-0.5em]{0pt}{1.2em}\\\hline
		\rule{0pt}{1.2em}$\Sigma N\rightarrow \Lambda N$&&&&&&&&&&&\\
		$(I=1/2)$&$\Sigma N$&&$2\sqrt 3$&--&&--&$-\sqrt 3$&$2\sqrt 3$&$-\sqrt 3$&&\\
		&$\Lambda N$&&--&--&&$-\sqrt 3$&--&$-\sqrt 3$&--&&\\
		&$N\Sigma $&&&&$\sqrt 3$&&&&&$\sqrt 3$&--\\
		&$N\Lambda $&&&&$-\sqrt 3$&&&&&--&$-\sqrt 3$\rule[-0.5em]{0pt}{1.2em}\\\hline
		\rule{0pt}{1.2em}$\Sigma N\rightarrow \Sigma N$&&&&&&&&&&&\\
		$(I=1/2)$ &$\Sigma N$&&4&1&&$-2$&$-2$&2&$-1$&&\\
		&$\Lambda N$&&3&--&&--&--&3&--&&\\
		&$N\Sigma $&&&&1&&&&&2&$-1$\\
		&$N\Lambda $&&&&3&&&&&3&--\rule[-0.5em]{0pt}{1.2em}\\
		\rule{0pt}{1.2em}$(I=3/2)$&$\Sigma N$&&1&1&&1&1&2&2&&\\
		&$N\Sigma $&&&&4&&&&&2&2\rule[-0.5em]{0pt}{1.2em}\\
		\specialrule{1pt}{0pt}{0pt}
	\end{tabular}}
\end{table}

Next, we focus on the case where we have at least one intermediate decuplet baryon. The isospin-dependent amplitudes for external baryon fields $\psi_i$ are
\begin{align}
	\mathcal M^{\boxdiagramleftdec}[i,j;m,n]&\coloneqq\sum_{p,q,b,c}^{'}H_\text{in}^\text{dec}[p,b,i]H_1[p,c,j]H_\text{out}^\text{dec}[q,m,b]H_1[q,n,c]\,,\\
		\mathcal M^{\boxdiagramrightdec}[i,j;m,n]&\coloneqq\sum_{p,q,b,c}^{'}H_1[p,b,i]H_\text{in}^\text{dec}[p,c,j]H_1[q,m,b]H_\text{out}^\text{dec}[q,n,c]\,,\\
		\mathcal M^{\boxdiagrambothdec}[i,j;m,n]&\coloneqq\sum_{p,q,b,c}^{'}H_\text{in}^\text{dec}[p,b,i]H_\text{in}^\text{dec}[p,c,j]H_\text{out}^\text{dec}[q,m,b]H_\text{out}^\text{dec}[q,n,c]\,,
\end{align}
where the functions $H_\text{in}^{\text{dec}}$ and $H_\text{out}^\text{dec}$ contain the SU(3) flavor structure of the decuplet-octet baryon meson coupling, see Ref.~\cite{ourFirstPaper}. Then, the potentials of the process $B_1B_2\rightarrow B_1'B_2'$ for the planar box diagram with decuplet excitations read
\begin{align}
V^{\boxdiagramleftdec}(B_1B_2\rightarrow B_1'B_2')&=\langle B_1'\vert i\rangle\langle B_2'\vert j\rangle\langle m\vert B_1\rangle\langle n\vert B_2\rangle\sum_{p,q,b,c}^{'} H_\text{in}^\text{dec}[p,b,i]H_1[p,c,j]\nonumber\\
&\quad\qquad\times H_\text{out}^\text{dec}[q,m,b]H_1[q,n,c]\,\mathcal C\,\mathcal V^{\boxdiagram}\,,\\
V^{\boxdiagramrightdec}(B_1B_2\rightarrow B_1'B_2')&=\langle B_1'\vert i\rangle\langle B_2'\vert j\rangle\langle m\vert B_1\rangle\langle n\vert B_2\rangle\sum_{p,q,b,c}^{'}H_1[p,b,i]H_\text{in}^\text{dec}[p,c,j]\nonumber\\
&\quad\qquad\times H_1[q,m,b]H_\text{out}^\text{dec}[q,n,c]\,\mathcal C\,\mathcal V^{\boxdiagram}\,,\\
V^{\boxdiagrambothdec}(B_1B_2\rightarrow B_1'B_2')&=\langle B_1'\vert i\rangle\langle B_2'\vert j\rangle\langle m\vert B_1\rangle\langle n\vert B_2\rangle\sum_{p,q,b,c}^{'}H_\text{in}^\text{dec}[p,b,i]H_\text{in}^\text{dec}[p,c,j]\nonumber\\
&\quad\qquad\times H_\text{out}^\text{dec}[q,m,b]H_\text{out}^\text{dec}[q,n,c]\,\mathcal C^2\,\mathcal V^{\boxdiagram}\,.
\end{align}
After comparing this to the potential in the isospin notation, we find
\begin{align}
	\mathcal N^{\boxdiagramleftdec}&=\mathcal C\, \mathcal I^{\boxdiagramleftdec}(I) f_{B_2B_2^IP_1}f_{B_2^IB_2'P_2}\left(\frac{h_A}{2f_0}\right)^2\,,\label{eq:planar-box-left-dec-isospin}\\
	\mathcal N^{\boxdiagramrightdec}&=\mathcal C \,\mathcal I^{\boxdiagramrightdec}(I) f_{B_1B_1^IP_1}f_{B_1^IB_1'P_2}\left(\frac{h_A}{2f_0}\right)^2\,,\label{eq:planar-box-right-dec-isospin}\\
	\mathcal N^{\boxdiagrambothdec}&=\mathcal C^2\,\mathcal I^{\boxdiagrambothdec}(I) \left(\frac{h_A}{2f_0}\right)^4\,,\label{eq:planar-box-both-dec-isospin}
\end{align}
where $h_A$ is the octet-decuplet baryon meson coupling and $f_0$ the Goldstone-boson decay constant in the chiral limit. The factor of $\mathcal C$ takes the spin-3/2 nature of the intermediate decuplet baryons into account. Unlike the product of two spin-1/2 matrices at one baryon leg with an intermediate octet baryon ($\sigma^i\sigma^j=\delta^{ij}+i\epsilon^{ijk}\sigma^k$), we encounter $\mathcal S^i\mathcal S^{j\dagger}=(2\delta^{ij}-i\epsilon^{ijk}\sigma^k)/3$ in the case of an intermediate spin-3/2 baryon. From this, we directly obtain different values of $\mathcal C$ for the central ($C$), tensor ($T$), and spin-spin ($S$) potentials,
\begin{equation}
	\mathcal C_C=\frac 23\,, \qquad \qquad\mathcal C_{T}=\mathcal C_S=-\frac 13\,.
\end{equation}
Consequently, the kinematic potential with intermediate decuplet baryons follows from the same planar box integral $\mathcal V^{\boxdiagram}$, evaluated with the decuplet masses; however, unlike for intermediate octet baryons, the total (not just the irreducible) planar box is needed, see Sec.~\ref{sec:iterated-planar-box-diagram}.

The resulting isospin factors of the planar box diagram with decuplet excitations can be found in Tabs.~\ref{tab:isospin-factors-planar-box-1dec} and \ref{tab:isospin-factors-planar-box-2dec}. We verified that the sum $\mathcal N^{\boxdiagramleftdec}+\mathcal N^{\boxdiagramrightdec}$ and the prefactor $\mathcal N^{\boxdiagrambothdec}$, and thus in turn the isospin factors, fulfill the SU(3) symmetry relations discussed in Ref.~\cite{ourFirstPaper}.
\begin{table}
	\centering
	\caption{Isospin factors $\mathcal I^{\boxdiagramleftdec}(I)$ and $\mathcal I^{\boxdiagramrightdec}(I)$ for the two-meson exchange planar box diagrams with one intermediate decuplet baryon. $B_1^I$ ($B_2^I$) denotes the intermediate octet baryon at the left (right) baryon leg, while the intermediate decuplet baryon at the left (right) baryon leg is denoted as $T_1^I$ ($T_2^I$). Further, the order of the exchanged mesons matters: the first meson $P_1$ corresponds to the lower meson depicted in Fig.~\ref{fig:planar-box} (with Cartesian label $q$ and four-momentum $l_1^\mu$), while the second meson $P_2$ refers to the upper one (with Cartesian label $p$ and four-momentum $l_2^\mu$).}\label{tab:isospin-factors-planar-box-1dec}
	\setlength{\tabcolsep}{.4em}
	\resizebox{\textwidth}{!}{
		\begin{tabular}{@{\hspace{.2em}}c @{\extracolsep{\halffill}} c |cc @{\extracolsep{\halffill}} c |cc @{\extracolsep{\halffill}} c |cc @{\extracolsep{\halffill}} c |cc@{\hspace{.2em}}}
			\specialrule{1pt}{0pt}{0pt}
			\rule{0pt}{1.2em}channel&&\multirow{2}{*}{$B_1^IT_2^IP_1P_2$}&\multirow{2}{*}{$\mathcal I^{\boxdiagramrightdec}(I)$}&&\multirow{2}{*}{$B_1^IT_2^IP_1P_2$}&\multirow{2}{*}{$\mathcal I^{\boxdiagramrightdec}(I)$}&&\multirow{2}{*}{$T_1^IB_2^IP_1P_2$}&\multirow{2}{*}{$\mathcal I^{\boxdiagramleftdec}(I)$}&&\multirow{2}{*}{$T_1^IB_2^IP_1P_2$}&\multirow{2}{*}{$\mathcal I^{\boxdiagramleftdec}(I)$}\\
			(isospin)&&&&&&&&&&&&\rule[-0.5em]{0pt}{1.2em}\\\hline
			\rule{0pt}{1.2em}$NN\rightarrow NN$&&&&&&&&&&&&\\
			$(I=0)$&&&&&&&&&&&&\rule[-0.5em]{0pt}{1.2em}\\
			\rule{0pt}{1.2em}$(I=1)$&&$N\Delta\pi\pi$&$8/3$&&&&&$ \Delta N\pi\pi$&$8/3$&&&\rule[-0.5em]{0pt}{1.2em}\\\hline
			\rule{0pt}{1.2em}$\Lambda N\rightarrow \Lambda N$&&&&&&&&&&&&\\
			$(I=1/2)$&&$ \Sigma\Delta\pi\pi$&2&&$N\Sigma^*KK $&$1/2$&&$\Sigma^* N\pi\pi$&$3/2$&&&\\
			&&$N\Sigma^*K\pi$&$-\sqrt 3/2$&&&&&$\Sigma^*N\pi K$&$-\sqrt 3/2$&&&\rule[-0.5em]{0pt}{1.2em}\\\hline
			\rule{0pt}{1.2em}$\Lambda N\rightarrow \Sigma N$&&&&&&&&&&&&\\
			$(I=1/2)$&&$\Sigma\Delta\pi\pi$&$-2/\sqrt 3$&&$N\Sigma^*KK$&$1/2\sqrt 3$&&$\Sigma^*N\pi\pi$&$-1$&&$\Sigma^*N\pi\eta$&$\sqrt 3/2$\\
			&&$\Sigma\Delta\pi K$&$4/\sqrt 3$&&$N\Sigma^*K\pi$&$1/\sqrt 3$&&$\Sigma^*N\pi K$&$-1/2$&&&\\
			&&$N\Sigma^*K\eta$&$-1/2$&&&&&&&&&\rule[-0.5em]{0pt}{1.2em}\\\hline
			\rule{0pt}{1.2em}$\Sigma N\rightarrow \Lambda N$&&&&&&&&&&&&\\
			$(I=1/2)$&&$\Sigma\Delta\pi\pi$&$-2/\sqrt 3$&&$N\Sigma^*KK$&$1/2\sqrt 3$&&$\Sigma^*N\pi\pi$&$-1$&&$\Sigma^*N\eta\pi$&$\sqrt 3/2$\\
			&&$N\Sigma^*K\pi$&$-1/2$&&&&&$\Delta\Sigma K\pi$&$4/\sqrt 3$&&$\Sigma^*N\pi K$&$1/\sqrt 3$\\
			&&&&&&&&$\Sigma^*N\eta K$&$-1/2$&&&\rule[-0.5em]{0pt}{1.2em}\\\hline
			\rule{0pt}{1.2em}$\Sigma N\rightarrow \Sigma N$&&&&&&&&&&&&\\
			$(I=1/2)$&& $\Sigma\Delta\pi\pi$&$2/3$&&&&&$\Sigma^*N\pi\pi$&$2/3$&&$\Sigma^*N\eta\eta$&$1/2$\\
			&&&&&&&&$\Sigma^*N\pi\eta$&$-1/\sqrt 3$&&$\Sigma^*N\eta\pi$&$-1/\sqrt 3$\\
			&&$N\Sigma^*KK$&$1/6$&&&&&$\Delta\Sigma KK$&$8/3$&&&\\
			&&$\Sigma\Delta \pi K$&$-4/3$&&&&&$\Delta\Sigma K\pi$&$-4/3$&&&\\
			&&$N\Sigma^* K\pi$&$1/3$&&$N\Sigma^* K\eta$&$-1/2\sqrt 3$&&$\Sigma^*N\pi K$&$1/3$&&$\Sigma^*N\eta K$&$-1/2\sqrt 3$\rule[-0.5em]{0pt}{1.2em}\\
			\rule{0pt}{1.2em}$(I=3/2)$&& $\Sigma\Delta\pi\pi$&$5/3$&&$\Lambda\Delta\pi\pi$&1&&$\Sigma^*N\pi\pi$&$1/6$&&$\Sigma^*N\eta\eta$&$1/2$\\
			&&&&&&&&$\Sigma^*N\pi\eta$&$1/2\sqrt 3$&&$\Sigma^*N\eta\pi$&$1/2\sqrt 3$\\
			&&$N\Sigma^*KK$&$2/3$&&&&&$\Delta\Sigma KK$&$5/3$&&$\Delta\Lambda KK$&1\\
			&&$\Sigma\Delta \pi K$&$5/3$&&$\Lambda\Delta \pi K$&$-1$&&$\Delta\Sigma K\pi$&$5/3$&&$\Delta\Lambda K\pi$&$-1$\\
			&&$N\Sigma^* K\pi$&$1/3$&&$N\Sigma^* K\eta$&$1/\sqrt 3$&&$\Sigma^*N\pi K$&$1/3$&&$\Sigma^*N\eta K$&$1/\sqrt 3$\rule[-0.5em]{0pt}{1.2em}\\
			\specialrule{1pt}{0pt}{0pt}
		\end{tabular}}
\end{table}%
\begin{table}
	\centering
	\caption{Isospin factors $\mathcal I^{\boxdiagrambothdec}(I)$ for the two-meson exchange planar box diagrams with two intermediate decuplet baryons. $T_1^I$ ($T_2^I$) denotes the intermediate decuplet baryon at the left (right) baryon leg. Further, the order of the exchanged mesons matters: the first meson $P_1$ corresponds to the lower meson depicted in Fig.~\ref{fig:planar-box} (with Cartesian label $q$ and four-momentum $l_1^\mu$), while the second meson $P_2$ refers to the upper one (with Cartesian label $p$ and four-momentum $l_2^\mu$).}\label{tab:isospin-factors-planar-box-2dec}
	\setlength{\tabcolsep}{.4em}
	\resizebox{\textwidth}{!}{
		\begin{tabular}{@{\hspace{.2em}}c @{\extracolsep{\halffill}} c |cc @{\extracolsep{\halffill}} c |cc @{\extracolsep{\halffill}} c |cc @{\extracolsep{\halffill}} c |cc@{\hspace{.2em}}}
			\specialrule{1pt}{0pt}{0pt}
		\rule{0pt}{1.2em}channel&&\multirow{2}{*}{$T_1^IT_2^IP_1P_2$}&\multirow{2}{*}{$\mathcal I^{\boxdiagrambothdec}(I)$}&&\multirow{2}{*}{$T_1^IT_2^IP_1P_2$}&\multirow{2}{*}{$\mathcal I^{\boxdiagrambothdec}(I)$}&&\multirow{2}{*}{$T_1^IT_2^IP_1P_2$}&\multirow{2}{*}{$\mathcal I^{\boxdiagrambothdec}(I)$}&&\multirow{2}{*}{$T_1^IT_2^IP_1P_2$}&\multirow{2}{*}{$\mathcal I^{\boxdiagrambothdec}(I)$}\\
		(isospin)&&&&&&&&&&&&\rule[-0.5em]{0pt}{1.2em}\\\hline
		\rule{0pt}{1.2em}$NN\rightarrow NN$&&&&&&&&&&&&\\
		$(I=0)$&&$\Delta\Delta\pi\pi$&$18/9$&&&&&&&&&\rule[-0.5em]{0pt}{1.2em}\\
		\rule{0pt}{1.2em}$(I=1)$&&$\Delta\Delta\pi\pi$&$10/9$&&&&&&&&&\rule[-0.5em]{0pt}{1.2em}\\\hline
		\rule{0pt}{1.2em}$\Lambda N\rightarrow \Lambda N$&&&&&&&&&&&&\\
		$(I=1/2)$&&$\Sigma^*\Delta\pi\pi$&1&&&&&&&&&\rule[-0.5em]{0pt}{1.2em}\\\hline
		\rule{0pt}{1.2em}$\Lambda N\rightarrow \Sigma N$&&&&&&&&&&&&\\
		$(I=1/2)$&&$\Sigma^*\Delta\pi\pi$&$1/3$&&$\Sigma^*\Delta\pi K$&$-2/3$&&&&&&\rule[-0.5em]{0pt}{1.2em}\\\hline
		\rule{0pt}{1.2em}$\Sigma N\rightarrow \Lambda N$&&&&&&&&&&&&\\
		$(I=1/2)$&&$\Sigma^*\Delta\pi\pi$&$1/3$&&$\Delta\Sigma^* K\pi$&$-2/3$&&&&&&\rule[-0.5em]{0pt}{1.2em}\\\hline
		\rule{0pt}{1.2em}$\Sigma N\rightarrow \Sigma N$&&&&&&&&&&&&\\
		$(I=1/2)$&&$\Sigma^*\Delta\pi\pi$&$1/9$&&$\Delta\Sigma^* KK$&$4/9$&&$\Sigma^*\Delta\pi K$&$-2/9$&&$\Delta\Sigma^* K\pi$&$-2/9$\rule[-0.5em]{0pt}{1.2em}\\
		\rule{0pt}{1.2em}$(I=3/2)$&&$\Sigma^*\Delta\pi\pi$&$5/18$&&$\Delta\Sigma^* KK$&$5/18$&&$\Sigma^*\Delta \pi K$&$5/18$&&$\Delta\Sigma^* K\pi$&$5/18$\rule[-0.5em]{0pt}{1.2em}\\
		\specialrule{1pt}{0pt}{0pt}
	\end{tabular}}
\end{table}%
To the best of our knowledge, the isospin factors for intermediate decuplet baryons have not been tabulated in the isospin basis for all $YN$ channels; Refs.~\cite{Petschauer2011,Petschauer:2013axa} give the corresponding potentials in the particle basis for selected channels. However, the isospin factors for the SU(2) case can be extracted from previous results of the $NN$ potential with intermediate $\Delta$ excitations~\cite{Kaiser:1998wa} to verify parts of our results. These results can additionally be reproduced by examining the isospin structure of a planar box diagram with two intermediate nucleons,
\begin{equation}
	\tau_1^b\tau_1^a\tau_2^b\tau_2^a=3-2\boldsymbol{\tau_1}\cdot\boldsymbol{\tau_2}=\left\{\begin{array}{lr}9\,,\qquad&\text{for }I=0\,,\\
		1\,,&\text{for }I=1\,.
	\end{array}\right.
\end{equation}
Likewise, for an intermediate $N\Delta$ or $\Delta N$ state, we obtain
\begin{equation}
	T_1^bT_1^{a\dagger}\tau_2^b\tau_2^a=2+\frac23\boldsymbol{\tau_1}\cdot\boldsymbol{\tau_2}=\left\{\begin{array}{lr}0\,,\qquad&\text{for }I=0\,,\\
		8/3\,,&\text{for }I=1\,, 	\end{array}\right.
\end{equation}
where we used $T^iT^{j\dagger}=(2\delta^{ij}-i\epsilon^{ijk}\tau^k)/3$ for the isospin-3/2-to-isospin-1/2 transition matrix $T$. In the case of an intermediate $\Delta\Delta$ state, the isospin structure reads
\begin{equation}
	T_1^bT_1^{a\dagger}T_2^bT_2^{a\dagger}=\frac{12}9-\frac29\boldsymbol{\tau_1}\cdot\boldsymbol{\tau_2}=\left\{\begin{array}{lr}18/9\,,\quad&\text{for }I=0\,,\\
		10/9\,,&\text{for }I=1\,. 	\end{array}\right.
\end{equation}
All these results agree directly with the subset of SU(2) isospin factors presented in Tabs.~\ref{tab:isospin-factors-planar-box},~\ref{tab:isospin-factors-planar-box-1dec}, and \ref{tab:isospin-factors-planar-box-2dec}.
%%%%%%%%%%%%%%%%%%%%%%%%%%%%%%%%%%%%
%%%%%%%%%%%%%%%%%%%%%%%%%%%%%%%%%%%%
\subsection{Iterated vs. irreducible planar box}\label{sec:iterated-planar-box-diagram}

In this section, we separate the planar box diagram with only intermediate octet baryons into its reducible and irreducible contributions. For this, we employ $S$-matrix matching~\cite{Kaiser:1997mw}; we have explicitly checked that the method of unitary transformation~\cite{Epelbaum:1998ka} yields the same results up to NLO. Since the factorizability of the isospin-dependent part of the planar box diagram is straightforward (see Sec.~\ref{sec:planar-box-isospin}), we compute only the kinematic part of the planar box diagram as visualized in Fig.~\ref{fig:planar-box-kinematics}. Using Feynman rules, we obtain the amplitude
\begin{align}
	\mathcal A^{\boxdiagram}&= i\int\frac{d^4l_1}{(2\pi)^4}\int\frac{d^4l_2}{(2\pi)^4}\bar u_1(\mathbf{p'})\slashed l_2\gamma_5i\frac{\slashed k_1+m_{1I}}{k_1^2-m_{1I}^2+i\epsilon}\slashed l_1\gamma_5u_1(\mathbf{p})\frac i{l_1^2-M_1^2+i\epsilon}\nonumber\\
	&\qquad\times \bar u_2(-\mathbf{p'})(-\slashed l_2)\gamma_5i\frac{\slashed k_2+m_{2I}}{k_2^2-m_{2I}^2+i\epsilon}(-\slashed l_1)\gamma_5u_2(-\mathbf{p})\frac i{l_2^2-M_2^2+i\epsilon}\nonumber\\
	&\qquad\times(2\pi)^4\delta^{(4)}(l_1+l_2+q)\nonumber\\
&= i\int\frac{d^4l}{(2\pi)^4}\bar u_1(\mathbf{p'})(-\slashed l-\slashed q)\gamma_5i\frac{\slashed k_1+m_{1I}}{k_1^2-m_{1I}^2+i\epsilon}\slashed l\gamma_5u_1(\mathbf{p})\frac i{l^2-M_1^2+i\epsilon}\nonumber\\
	&\qquad\times \bar u_2(-\mathbf{p'})(\slashed l+\slashed q)\gamma_5i\frac{\slashed k_2+m_{2I}}{k_2^2-m_{2I}^2+i\epsilon}(-\slashed l)\gamma_5 u_2(-\mathbf{p})\frac i{(l+q)^2-M_2^2+i\epsilon}\,,\label{eq:total-planar-box-feynman-rules}
\end{align}
where the momenta of the exchanged mesons are $l_1=l$ and $l_2=-l-q$, and their masses are $M_1$ and $M_2$, respectively. The intermediate baryon momentum at the left leg is $k_1^\mu=(E_{\mathbf{p}}^1-l_0,\mathbf{p}-\mathbf{l})$, while for the right leg it is $k_2^\mu=(E_{\mathbf{p}}^2+l_0,-\mathbf{p}+\mathbf{l})$.

If one or both intermediate baryons are spin-3/2 decuplet baryons, the amplitude in Eq.~(\ref{eq:total-planar-box-feynman-rules}) only contains irreducible contributions as we consider decuplet baryons only as internal degrees of freedom (they do not appear in the Hilbert space). In this case, the amplitude of the planar box diagram directly corresponds to the total (superscript ``tot'') planar box two-meson exchange potential,
\begin{equation}
	\mathcal A^{\boxdiagram}=\mathcal V^{\boxdiagram\,\text{tot}}\,,
\end{equation}
which we further verified with the method of unitary transformation up to NLO. Notice that we account for the spin-3/2 nature of the decuplet baryons by including appropriate numerical factors $\mathcal C$ in the isospin-dependent prefactors $\mathcal N$, as detailed in Sec.~\ref{sec:planar-box-isospin}. This allows us to use the same kinematic amplitude $\mathcal A^{\boxdiagram}$ as for intermediate octet baryons, evaluated with the decuplet baryon masses.

Next, we investigate the case of only octet baryons ($YN$) in the intermediate state of the planar box diagram. Then, the amplitude of the planar box diagram in Eq.~(\ref{eq:total-planar-box-feynman-rules}) does not only contain the irreducible planar box contribution to the two-meson exchange potential $\mathcal V^{\boxdiagram\,\text{irr}}$, but also the once-iterated one-meson exchange $\mathcal V^{\boxdiagram}_\text{it}$. In operator form (indicated by hats over the symbols),
\begin{equation}
	\hat{\mathcal A}^{\boxdiagram}=\hat {\mathcal V}^\text{1ME} \hat {\mathcal G}_0 \hat{\mathcal V}^\text{1ME}+\hat {\mathcal V}^{\boxdiagram\,\text{irr}}\eqcolon\hat{\mathcal V}^{\boxdiagram}_\text{it}+\hat {\mathcal V}^{\boxdiagram\,\text{irr}}\,,\label{eq:A-operator-form}
\end{equation}
where $\hat{\mathcal G}_0=(E-\hat H_0+i\epsilon)^{-1}$ is the free Green's function (Lippmann--Schwinger propagator) of the intermediate $YN$ state. Translated to momentum-space potentials, the first term in Eq.~(\ref{eq:A-operator-form}) then corresponds to one iteration of the one-meson exchange potential in the Lippmann--Schwinger equation. The NLO one-meson exchange potential reads~\cite{Haidenbauer:2013oca}
\begin{align}
	\mathcal V^\text{1ME}&=\frac {-1}{\mathbf{q}^2+M^2-q_0^2}\left( \boldsymbol{\sigma_1}\cdot \mathbf q\,\boldsymbol{\sigma_2}\cdot \mathbf q +\frac {q_0}{2m}\left(\boldsymbol{\sigma_1}\cdot \mathbf q\,\boldsymbol{\sigma_2}\cdot \mathbf k-\boldsymbol{\sigma_1}\cdot \mathbf k\,\boldsymbol{\sigma_2}\cdot \mathbf q\right)\right)\,.\label{eq:V-1ME}
\end{align}
Here, $M$ is the mass of the exchanged meson. Up to the order considered, we may take any baryon mass $m$. The four-momentum transfer between the baryon legs is $q^\mu=(q_0,\mathbf q)$, with $\mathbf q=\mathbf p'-\mathbf p$, while the sum of the baryon momenta is $\mathbf k=\mathbf p'+\mathbf p$. We only encounter a non-zero energy transfer $q_0=m_N-m_Y\sim Q$ for the one-kaon exchange. Therefore, the term proportional to $q_0/2m\sim Q^2/\Lambda_b^2$ appears at NLO. 

The irreducible planar box contribution to the two-meson exchange potential is straightforwardly obtained through $S$-matrix matching~\cite{Kaiser:1997mw}: we subtract the once-iterated one-meson exchange potential from the amplitude $\mathcal A^{\boxdiagram}$ in Eq.~(\ref{eq:total-planar-box-feynman-rules}), as outlined in Eq.~(\ref{eq:A-operator-form}). It is possible to directly obtain the irreducible contribution from $\mathcal A^{\boxdiagram}$ with a simple replacement in the baryon propagators, whose derivation is presented later in this section. Replacing
\begin{equation}
	\frac 1{(\delta_1-v\cdot l_1+i\epsilon)(\delta_2+v\cdot l_1+i\epsilon)}\xrightarrow[]{\text{ irr. }}	-\frac 12\left(\frac 1{(\delta_1-v\cdot l_1+i\epsilon)^2}+\frac 1{(\delta_1-v\cdot l_1-i\epsilon)^2}\right)\,,\label{eq:replacement-irreducible}
\end{equation}
gives the irreducible part of the planar box two-meson exchange potential. Here, we have already recast the baryon propagators to their heavy-baryon versions by performing a $1/m$ expansion in Eq.~(\ref{eq:total-planar-box-feynman-rules}). For an intermediate $YN$ state, the baryon mass differences 
\begin{equation}
	\delta_1=m_1-m_{1I}\,, \qquad\quad \delta_2=m_2-m_{2I}\,,
\end{equation}
fulfill, by definition, $\delta_1+\delta_2=0$. The heavy-baryon four-velocity is $v^\mu$; in the baryon rest frame defined via $v^{\mu}=(1,\mathbf 0)$, we recover the baryon propagators of Eq.~(\ref{eq:total-planar-box-feynman-rules}) at leading order in $1/m$. Notice that the replacement rule in Eq.~(\ref{eq:replacement-irreducible}) strongly resembles the $\epsilon$-flip of a nucleon propagator used in the SU(2) sector for the two-pion exchange diagram, see, e.g., Ref.~\cite{Kaiser:1997mw}. However, given a possible non-zero baryon mass difference $\delta_1$, we must include an averaged version of the $\epsilon$-flip over both baryon propagators. We recover the SU(2) version when setting $\delta_1=0$ and substituting $v\cdot l_1\rightarrow-v\cdot l_1$, i.e., $l_0\rightarrow-l_0$ in the baryon rest frame, in one of the terms on the right-hand side of Eq.~(\ref{eq:replacement-irreducible}). For $q_0=0$, the remaining integrand is invariant under this substitution, since the meson propagators depend only on $l_0^2$ and the leading heavy-baryon vertices only on the spatial momenta. Furthermore, we verified that the replacement rule in Eq.~(\ref{eq:replacement-irreducible}) agrees with an NLO derivation of the irreducible planar box diagram using the method of unitary transformation.

We conclude this section by explicitly deriving the baryon-propagator replacement rule for obtaining the irreducible contribution to the planar box diagram. For this, we rewrite the complete amplitude $\mathcal A^{\boxdiagram}$ in Eq.~(\ref{eq:total-planar-box-feynman-rules}) into a form in which we can isolate the once-iterated NLO one-meson exchange potential of Eq.~(\ref{eq:V-1ME}). The irreducible planar box diagram is then obtained by subtracting this iteration.
This is shown in two steps. First, we focus on the spin structure, i.e., the numerators of the amplitude in Eq.~(\ref{eq:total-planar-box-feynman-rules}). As a second step, we show the correspondence between the baryon denominators and the propagator inside the Lippmann--Schwinger equation. We begin by considering the term 
\begin{equation}
	l_2^\mu l_1^\nu\bar u_1(\mathbf{p'})\gamma_\mu\gamma_5(\slashed k_1+m_{1I})\gamma_\nu\gamma_5 u_1(\mathbf {p})\,,\label{eq:baryon-bilinear-for-iterated-1ME-beginning}
\end{equation}
from Eq.~(\ref{eq:total-planar-box-feynman-rules}), where we perform a $1/m$ expansion. In line with our power counting, we only need to consider terms that contribute up to NLO. In Eq.~(\ref{eq:baryon-bilinear-for-iterated-1ME-beginning}), the leading term is proportional to $Q^2m\sim Q\Lambda_b^2$. Consequently, we only include terms that are suppressed at most by $Q/m\sim Q^2/\Lambda_b^2$ (NLO), which leads to an absolute scaling $ Q^2m\times Q/m\sim Q^3$. We obtain
\begin{align}
	l_2^\mu& l_1^\nu\bar u_1(\mathbf{p'})\gamma_\mu\gamma_5(\slashed k_1+m_{1I})\gamma_\nu\gamma_5 u_1(\mathbf {p})\nonumber\\
	&=-(k_1^0+m_{1I})\Bigg[
	-(l_i+q_i)\frac{l_0}{2m}\big(\boldsymbol{\sigma_1}^i\,\mathbf p\cdot\boldsymbol{\sigma_1}+\boldsymbol{\sigma_1}^i\,(\mathbf p-\mathbf l)\cdot \boldsymbol{\sigma_1}\big)\Bigg.\nonumber\\
	&\hspace{1.5cm}-\frac {l_0+q_0}{2m}l_j\big(\mathbf p'\cdot\boldsymbol{\sigma_1}\,\boldsymbol{\sigma_1}^j+(\mathbf p-\mathbf l)\cdot \boldsymbol{\sigma_1}\,\boldsymbol{\sigma_1}^j\big)+\Bigg.(l_i+q_i)l_j\boldsymbol{\sigma_1}^i\boldsymbol{\sigma_1}^j \Bigg]\,,\label{eq:left-baryon-leg-step-2}
\end{align}
where we have already assumed that we will evaluate this expression at the pole $l_0=\zeta_1+i\epsilon$, see the discussion starting from Eq.~(\ref{eq:start-discussion-propagators}). Next, we perform a shift of integration variables, so that $\mathbf p-\mathbf l\rightarrow \mathbf l$. Thus, the baryons in the intermediate state now have the three-momenta $\mathbf l$ and $-\mathbf l$ for the left (label 1) and right (label 2) baryon, respectively. We define the following set of three-momenta,
\begin{alignat}{2}
	\mathbf q_a&=\mathbf l-\mathbf p\,,\qquad\qquad &\mathbf k_a&=\mathbf l+\mathbf p\,,\\
	\mathbf q_b&=\mathbf p'-\mathbf l\,,\qquad\qquad &\mathbf k_b&=\mathbf p'+\mathbf l\,,
\end{alignat}
where the subscript $a$ indicates the transition from the initial to the intermediate state and the subscript $b$ the transition from the intermediate to the final state. Additionally, we identify
\begin{equation}
	-l_0=q_{0a}\,,\qquad\qquad l_0+q_0=q_{0b}\,,
\end{equation}
where, evaluated at $l_0=\zeta_1+i\epsilon$, we obtain the expected results for the energy transfers
\begin{equation}
	q_{0a}=-m_1-\frac{\mathbf p^2}{2m_1}+m_{1I}+\frac{\mathbf l^2}{2m_{1I}}\,,\qquad\quad q_{0b}=m_1'+\frac{\mathbf p'^2}{2m_{1}'}-m_{1I}-\frac{\mathbf l^2}{2m_{1I}}\,.
\end{equation}
Having this in mind, we can express Eq.~(\ref{eq:left-baryon-leg-step-2}) for the left baryon leg as
\begin{align}
	l_2^\mu &l_1^\nu\bar u_1(\mathbf{p'})\gamma_\mu\gamma_5(\slashed k_1+m_{1I})\gamma_\nu\gamma_5 u_1(\mathbf {p})\nonumber\\
	&=-(k_1^0+m_{1I})\left(\frac {q_{0a}}{2m} \mathbf q_b\cdot\boldsymbol{\sigma_1}\,\mathbf k_a \cdot \boldsymbol{\sigma_1}+\frac{q_{0b}}{2m} \mathbf k_b\cdot \boldsymbol{\sigma_1}\,\mathbf q_a\cdot \boldsymbol{\sigma_1}-\mathbf q_b\cdot \boldsymbol{\sigma_1}\,\mathbf q_a\cdot \boldsymbol{\sigma_1} \right)\,.\label{eq:left-baryon-leg-it-1ME}
\end{align}
Similarly, we obtain for the right baryon leg (label 2)
\begin{align}
	l_2^\mu& l_1^\nu\bar u_2(-\mathbf{p'})\gamma_\mu\gamma_5(\slashed k_2+m_{2I})\gamma_\nu\gamma_5 u_2(-\mathbf {p})\nonumber\\
	&=-(k_{2}^0+m_{2I})\left( -\frac {q_{0a}}{2m} \mathbf q_b\cdot\boldsymbol{\sigma_2}\,\mathbf k_a \cdot \boldsymbol{\sigma_2}-\frac{q_{0b}}{2m} \mathbf k_b\cdot \boldsymbol{\sigma_2}\,\mathbf q_a\cdot \boldsymbol{\sigma_2}-\mathbf q_b\cdot \boldsymbol{\sigma_2}\,\mathbf q_a\cdot \boldsymbol{\sigma_2} \right)\,.\label{eq:right-baryon-leg-it-1ME}
\end{align}
After multiplying both terms, we straightforwardly obtain
\begin{align}
	l_2^\mu &l_1^\nu\bar u_1(\mathbf{p'})\gamma_\mu\gamma_5(\slashed k_1+m_{1I})\gamma_\nu\gamma_5 u_1(\mathbf {p})l_2^\rho l_1^\sigma\bar u_2(-\mathbf{p'})\gamma_\rho\gamma_5(\slashed k_2+m_{2I})\gamma_\sigma\gamma_5 u_2(-\mathbf {p})\nonumber\\
	&=(k_1^0+m_{1I})(k_2^0+m_{2I}) \nonumber\\
	&\qquad\times\left(\mathbf q_b\cdot \boldsymbol{\sigma_1}\,\mathbf q_b\cdot \boldsymbol{\sigma_2}+\frac{q_{0b}}{2m}\left( \mathbf q_b\cdot\boldsymbol{\sigma_1}\,\mathbf k_b\cdot\boldsymbol{\sigma_2}- \mathbf k_b\cdot\boldsymbol{\sigma_1}\,\mathbf q_b\cdot\boldsymbol{\sigma_2}\right)+\mathcal O\left(\frac{Q^6}{\Lambda_b^4}\right) \right)\nonumber\\
	& \qquad\times \left(\mathbf q_a\cdot \boldsymbol{\sigma_1}\,\mathbf q_a\cdot \boldsymbol{\sigma_2}+\frac{q_{0a}}{2m}\left( \mathbf q_a\cdot\boldsymbol{\sigma_1}\,\mathbf k_a\cdot\boldsymbol{\sigma_2}- \mathbf k_a\cdot\boldsymbol{\sigma_1}\,\mathbf q_a\cdot\boldsymbol{\sigma_2}\right)+\mathcal O\left(\frac{Q^6}{\Lambda_b^4}\right) \right)\,,\label{eq:spin-structure-iterated-potential}
\end{align}
which has the expected spin structure of the once-iterated one-meson exchange, see Eq.~(\ref{eq:V-1ME}). Notice that the higher-order terms $\sim Q^6/\Lambda_b^4$ stem from corrections beyond the order considered when multiplying Eqs.~(\ref{eq:left-baryon-leg-it-1ME}) and (\ref{eq:right-baryon-leg-it-1ME}). In fact, the terms scaling as $Q^6/\Lambda_b^4\sim Q^2\times Q^2/m^2$ correspond to higher-order $1/m$ corrections.

Next, we focus on the second step for deriving the baryon-propagator replacement rule in Eq.~(\ref{eq:replacement-irreducible}) for obtaining the irreducible planar box diagram. For this, we take the denominators of the baryon propagators of the amplitude $\mathcal A^{\boxdiagram}$ in Eq.~(\ref{eq:total-planar-box-feynman-rules}) together with the prefactors $(k_1^0+m_{1I})(k_2^0+m_{2I})$ from Eq.~(\ref{eq:spin-structure-iterated-potential}),
\begin{align}
	&\frac{k_1^0+m_{1I}}{k_1^2-m_{1I}^2+i\epsilon}\frac{k_2^0+m_{2I}}{k_2^2-m_{2I}^2+i\epsilon}\nonumber\\
	&\qquad=\left[k_1^0-m_{1I}-\frac{\mathbf k_1^2}{k_1^0+m_{1I}}+i\epsilon\right]^{-1}\left[k_2^0-m_{2I}-\frac{\mathbf k_2^2}{k_2^0+m_{2I}}+i\epsilon\right]^{-1}\nonumber\\
	&\qquad=\left[ m_1+\frac{\mathbf p^2}{2m_1}-l_0-m_{1I}-\frac{\mathbf l^2}{m_1-l_0+m_{1I}}+i\epsilon \right]^{-1}\nonumber\\
	&\qquad\qquad\qquad\times\left[ m_2+\frac{\mathbf p^2}{2m_2}+l_0-m_{2I}-\frac{\mathbf l^2}{m_2+l_0+m_{2I}}+i\epsilon \right]^{-1}\nonumber\\
	&\qquad\eqcolon\left[-l_0+\zeta_1+i\epsilon\right]^{-1}\left[l_0+\zeta_2+i\epsilon\right]^{-1}\,.\label{eq:start-discussion-propagators}
\end{align}
Then, the complete amplitude reads
\begin{align}
	\mathcal A^{\boxdiagram}&= i \int \frac{d^4l}{(2\pi)^4} \frac{\textit{(spin structure)}}{(l_0^2-(\mathbf l-\mathbf p)^2-M_1^2+i\epsilon)((l_0+q_0)^2-(\mathbf p'-\mathbf l)^2-M_2^2+i\epsilon)}\nonumber\\
	&\hspace{3cm}\times\frac 1{(-l_0+\zeta_1+i\epsilon)(l_0+\zeta_2+i\epsilon)}\,,
\end{align}
where $\textit{(spin structure)}$ corresponds to the last two lines of Eq.~(\ref{eq:spin-structure-iterated-potential}). Next, we introduce a Feynman parameter,
\begin{align}
	\mathcal A^{\boxdiagram}&=i\int_0^1dx\int\frac{d^4l}{(2\pi)^4}\nonumber\\
	&\quad\times\frac{\textit{(spin structure)}}{\left[l_0^2+(2l_0q_0+q_0^2)x-((\mathbf p'-\mathbf l)^2+M_2^2)x-((\mathbf l-\mathbf p)^2+M_1^2)(1-x)+i\epsilon\right]^2}\nonumber\\
	&\hspace{5cm}\times\frac 1{(-l_0+\zeta_1+i\epsilon)(l_0+\zeta_2+i\epsilon)}\nonumber\\
	&=i\int_0^1dx\int\frac{d^4l}{(2\pi)^4}\frac{\textit{(spin structure)}}{(l_0-\bar l_{01}+i\epsilon)^2(l_0+\bar l_{01}-i\epsilon)^2 }\nonumber\\
	&\hspace{2cm}\times\frac 1{(-l_0+q_0x+\zeta_1+i\epsilon)(l_0-q_0x +\zeta_2+i\epsilon) }\,,\label{eq:planar-box-before-trick}
\end{align}
where we have further shifted $l_0\rightarrow l_0'= l_0+q_0x$ and defined
\begin{equation}
	\bar l_{01}^2=q_0^2(x^2-x)+ x\left((\mathbf p'-\mathbf l)^2+M_2^2\right)+(1-x)\left((\mathbf l-\mathbf p)^2+M_1^2\right) \,.
\end{equation}
Notice that $\bar l_{01}$ coincides with $l_{01}$ of Appendices~\ref{sec:planar-box-alternative} and~\ref{sec:crossed-box-alternative} after the shift $\mathbf l\rightarrow\mathbf l-x\mathbf p'-(1-x)\mathbf p$, which we do not perform here.

Subsequently, we use the residue theorem to evaluate the $dl_0$ integration of $\mathcal A^{\boxdiagram}$ in Eq.~(\ref{eq:planar-box-before-trick}). For this, we notice that there are four poles in the complex $l_0$ plane, two of which always lie in the upper and two in the lower half plane. We now refer to the poles in the upper half plane (symbol $+$) as ``pole $1+$'' and ``pole $2+$'' for $l_0^\text{pole}=q_0x+\zeta_1+i\epsilon$ and $l_0^\text{pole}=-\bar l_{01}+i\epsilon$, respectively. Analogously, the poles in the lower half plane (symbol $-$) are referred to as ``pole $1-$'' and ``pole $2-$'' for $l_0^\text{pole}=q_0x-\zeta_2-i\epsilon$ and $l_0^\text{pole}=\bar l_{01}-i\epsilon$, respectively. Consequently, the $dl_0$ integration can be solved by closing the contour either over the upper or lower half plane. Via the residue theorem, we obtain
\begin{equation}
	\mathcal A^{\boxdiagram}=\mathcal A^{\boxdiagram}_{\text{pole }1+}+\mathcal A^{\boxdiagram}_{\text{pole }2+}=\mathcal A^{\boxdiagram}_{\text{pole }1-}+\mathcal A^{\boxdiagram}_{\text{pole }2-}\,,
\end{equation}
where, e.g., $\mathcal A^{\boxdiagram}_{\text{pole }1+}$ denotes the contribution of ``pole $1+$'' at $l_0^\text{pole}=q_0x+\zeta_1+i\epsilon$ to the $dl_0$ integration, i.e., $2\pi i$ times its residue, up to the remaining prefactors and integrations. For $\mathcal A^{\boxdiagram}_{\text{pole }1+}$, we obtain
\begin{align}
	\mathcal A^{\boxdiagram}_{\text{pole }1+}&=i\,i\,(-1)\int_0^1dx\int \frac{d^3l}{(2\pi)^3}\frac{\textit{(spin structure)}}{\left[(q_0x+\zeta_1)^2-\bar l_{01}^2\right]^2(\zeta_1+\zeta_2+i\epsilon)}\nonumber\\
	&=\int_0^1dx\int \frac{d^3l}{(2\pi)^3}\frac{\textit{(spin structure)}}{\left[(l_{02}+\xi)^2-\bar l_{01}^2\right]^2(2\xi+i\epsilon)}\,,\label{eq:naive-iterated-potential}
\end{align}
with
\begin{align}
	\zeta_1&=m_1-m_{1I}+\frac{\mathbf p^2-\mathbf l^2}{2m}\eqcolon\delta_1+\xi\,,\\
	\zeta_2&=m_2-m_{2I}+\frac{\mathbf p^2-\mathbf l^2}{2m}\eqcolon\delta_2+\xi=-\delta_1+\xi\,,\\
	l_{02}&\coloneq\delta_1+q_0x=-\delta_2+q_0x\,.
\end{align}
Here, the Lippmann--Schwinger propagator is identified as
\begin{equation}
	2\xi+i\epsilon=\zeta_1+\zeta_2+i\epsilon=m_1+m_2+\frac{\mathbf p^2}{m}-m_{1I}-m_{2I}-\frac{\mathbf l^2}{m}+i\epsilon=E(\mathbf p)-E_I(\mathbf l)+i\epsilon\,.
\end{equation}

Although the result in Eq.~(\ref{eq:naive-iterated-potential}) resembles the once-iterated one-meson exchange potential inside the Lippmann--Schwinger equation, it contains more than the actual iterated potential. After expanding in the Lippmann--Schwinger propagator $2\xi+i\epsilon\sim Q^3/\Lambda_b^2$, we obtain
\begin{align}
\mathcal A^{\boxdiagram}_{\text{pole }1+}&=\int_0^1dx\int \frac{d^3l}{(2\pi)^3}\textit{(spin structure)}\nonumber\\
	&\hspace{2cm}\times\left(\frac{1}{\left[l_{02}^2-\bar l_{01}^2\right]^2(2\xi+i\epsilon)}+\frac{2l_{02}}{\left[\bar l_{01}^2- l_{02}^2\right]^3}+\mathcal O\left(\frac{\xi}{Q^6}\right)\right)\nonumber\\
	&\eqcolon\mathcal V^{\boxdiagram}_\text{it}+\delta\mathcal A^{\boxdiagram\,\text{irr}}\,,\label{eq:naive-iterated-potential-expanded}
\end{align}
from which only the first term gives us the once-iterated one-meson exchange potential. The second contribution $\delta\mathcal A^{\boxdiagram\,\text{irr}}$ is, by definition, part of the irreducible planar box potential. It is proportional to $l_{02}=\delta_1+q_0x$ and thus vanishes in the SU(2) case, where $\delta_1=q_0=0$. Its appearance is therefore a direct consequence of assigning the baryon mass differences to the soft scale $Q$: it stems from $1/m$ corrections to iterations involving the one-kaon exchange, which carries a constant non-zero energy transfer $\sim Q$ (due to non-zero $\delta_1$ and/or $q_0$); see, e.g., Ref.~\cite{Springer:2025ojd} for the connection between the separation of iterated and irreducible potentials and $1/m$ corrections. The reducible, iterated one-meson exchange reads
\begin{equation}
	\mathcal V^{\boxdiagram}_\text{it}=\int_0^1dx\int \frac{d^3l}{(2\pi)^3}\frac{\textit{(spin structure)}}{\left[l_{02}^2-\bar l_{01}^2\right]^2(2\xi+i\epsilon)}\,,
\end{equation}
which can be simplified using
\begin{equation}
	l_{02}=\delta_1+q_0x=-q_{0a}+q_0x+\mathcal O(\xi)\,,
\end{equation}
and $q_0=q_{0a}+q_{0b}$. Then
\begin{align}
	l_{02}^2-\bar l_{01}^2&=-x\left((\mathbf p'-\mathbf l)^2+M_2^2-q_{0b}^2\right) -(1-x)\left((\mathbf l-\mathbf p)^2+M_1^2-q_{0a}^2\right)\,,
\end{align}
where we dropped terms of $\mathcal O(\xi)$, which are beyond the order considered. After integrating over the Feynman parameter $x$, we obtain
\begin{align}
	\mathcal V^{\boxdiagram}_\text{it}&=\int \frac{d^3l}{(2\pi)^3}\frac{\textit{(spin structure)}}{E(\mathbf p)-E_I(\mathbf l) +i\epsilon}\nonumber\\
	&\quad\times\frac 1{\left[ (\mathbf p'-\mathbf l)^2+M_2^2-q_{0b}^2-i\epsilon\right]\left[ (\mathbf l-\mathbf p)^2+M_1^2-q_{0a}^2-i\epsilon\right]}\nonumber\\
	&=\int \frac{d^3l}{(2\pi)^3}\frac{\mathcal V^\text{1ME}(\mathbf l,\mathbf p') \,\mathcal V^\text{1ME}(\mathbf p,\mathbf l)}{E(\mathbf p)-E_I(\mathbf l) +i\epsilon}\,,
\end{align}
which is exactly the once-iterated one-meson exchange in the Lippmann--Schwinger equation.

By definition, the irreducible contribution to the planar box two-meson exchange potential is obtained through
\begin{equation}
	\mathcal V^{\boxdiagram\,\text{irr}}=\mathcal A^{\boxdiagram}-\mathcal V^{\boxdiagram}_\text{it}=\mathcal A^{\boxdiagram}_{\text{pole } 2+}+\delta \mathcal A^{\boxdiagram\,\text{irr}}\,.
\end{equation}
In order to derive the convenient baryon-propagator replacement rule in Eq.~(\ref{eq:replacement-irreducible}) for the irreducible planar box potential, we further consider the second possibility for closing the contour for the $dl_0$ integration of Eq.~(\ref{eq:planar-box-before-trick}) via the residue theorem. We obtain
\begin{equation}
	\mathcal A^{\boxdiagram}=\mathcal A^{\boxdiagram}_{\text{pole }1-}+\mathcal A^{\boxdiagram}_{\text{pole }2-}\,.
\end{equation}
Analogously to Eq.~(\ref{eq:naive-iterated-potential-expanded}), we perform an expansion in the Lippmann--Schwinger propagator and obtain
\begin{equation}
	\mathcal A^{\boxdiagram}_{\text{pole }1-}=\mathcal V^{\boxdiagram}_\text{it}-\delta\mathcal A^{\boxdiagram\,\text{irr}}\,.
\end{equation}
Therefore, we immediately find
\begin{equation}
	\mathcal V^{\boxdiagram}_\text{it}=\frac{\mathcal A^{\boxdiagram}_{\text{pole }1+}+\mathcal A^{\boxdiagram}_{\text{pole }1-}}2\,,\qquad\quad \mathcal V^{\boxdiagram\,\text{irr}}=\frac{\mathcal A^{\boxdiagram}_{\text{pole }2+}+\mathcal A^{\boxdiagram}_{\text{pole }2-}}2\,.
\end{equation}
The contributions from the poles $2\pm$ can be obtained directly by an $\epsilon$-flip in one of the baryon propagators. Replacing $+i\epsilon\rightarrow-i\epsilon$ in the left (right) baryon propagator of Eq.~(\ref{eq:planar-box-before-trick}) moves both baryon poles to the lower (upper) half plane and removes the pinch singularity responsible for the iterated part~\cite{Kaiser:1997mw}. Closing the contour over the upper (lower) half plane then only encloses the meson pole $2+$ ($2-$), and we recover $\mathcal A^{\boxdiagram}_{\text{pole }2+}$ ($\mathcal A^{\boxdiagram}_{\text{pole }2-}$) up to terms of $\mathcal O(\xi)$ beyond the order considered. Setting $\xi\rightarrow0$ in the baryon propagators, the irreducible planar box is therefore obtained by averaging over both $\epsilon$-flips,
\begin{equation}
	\frac 1{(-l_0+l_{02}+i\epsilon)(l_0-l_{02}+i\epsilon)}\xrightarrow[]{\text{ irr. }}-\frac 12\left(\frac 1{(l_0-l_{02}+i\epsilon)^2}+\frac 1{(l_0-l_{02}-i\epsilon)^2}\right)\,,
\end{equation}
which, in heavy-baryon notation, is the replacement rule in Eq.~(\ref{eq:replacement-irreducible}).
%%%%%%%%%%%%%%%%%%%%%%%%%%%%%%%%%%%%
%%%%%%%%%%%%%%%%%%%%%%%%%%%%%%%%%%%%
\subsection{Spectral functions}\label{sec:planar-box-kinematics}

We begin the computation of the spectral functions for the planar box diagram \boxdiagram with the kinematic potential formulated using the heavy-baryon Feynman rules,
\begin{align}
	\mathcal V^{\boxdiagram}&=i\int\frac{d^4l_1}{(2\pi)^4}\int\frac{d^4l_2}{(2\pi)^4}\frac{\bar u_v2S_{(1)}\cdot l_2P^+_v2S_{(1)}\cdot l_1u_v}{\delta_1-v\cdot l_1+i\epsilon}\frac{\bar u_v2S_{(2)}\cdot l_2P^+_v2S_{(2)}\cdot l_1u_v}{\delta_2+v\cdot l_1+i\epsilon}\nonumber\\
	&\hspace{2cm}\times \frac{(2\pi)^4\delta^{(4)}(p_1-p_1'-l_1-l_2)}{\left[l_1^2-M_1^2+i\epsilon\right]\left[l_2^2-M_2^2+i\epsilon\right]}\,,\label{eq:starting-point-planar-box}
\end{align}
where
\begin{equation}
	\delta_1=m_1-m_{1I}\,,\qquad\qquad \delta_2=m_2-m_{2I}\,.
\end{equation}

First, we investigate the baryon propagators in more detail. In the heavy baryon approach~\cite{Bernard:1992qa}, the momentum of an intermediate baryon reads
\begin{equation}
	k^\mu=m_I v^\mu+\tilde k^\mu\,,\label{eq:k-heavy-baryon}
\end{equation}
where the four-velocity $v^\mu=(v_0,i\mathbf v)$ with $\mathbf v=\vert\mathbf v\vert\hat e_z=\sqrt{1-v_0^2}\hat e_z$ defines the baryon reference frame. Following our approach in Ref.~\cite{ourFirstPaper}, we work with $v_0=\delta m/\mu$, where $\delta m=0$ for direct no-strangeness-exchange diagrams ($YN\rightarrow Y'N'$) while $\delta m=m_Y-m_N$ for strangeness-exchange diagrams ($YN\rightarrow N'Y'$). Eq.~(\ref{eq:k-heavy-baryon}) leads to the heavy-baryon propagator
\begin{equation}
	\frac 1{v\cdot \tilde k+i\epsilon}\,.
\end{equation}
Consequently, we need to calculate
\begin{equation}
	v\cdot\tilde k_1=v\cdot p_1-m_{1I}-v\cdot l_1\,,
\end{equation}
for the baryon propagator on the left baryon leg. Here, $p_1^\mu$ is the momentum of the incoming baryon. For direct diagrams $YN\rightarrow Y'N'$, i.e., in the case of no strangeness exchange, $p_1^\mu=(\mu/2,\mathbf 0)+\tilde m_Yv^\mu$ with $\tilde m_Y=\sqrt{m_Y^2-\mu^2/4}$. Then
\begin{equation}
	v\cdot \tilde k_1=\tilde m_Y-m_{1I}-v\cdot l_1\simeq m_Y-m_{1I}-\frac{\mu^2}{8m_Y}-v\cdot l_1=\delta_1-v\cdot l_1-\epsilon'\,,\label{eq:baryon-propagator-infinitesimal-real-part}
\end{equation}
with $\epsilon'=\mu^2/(8m_Y)$. For strangeness-exchange processes, $p_1^\mu=(\mu/2,\mathbf 0)+\tilde mv^\mu$ with $\tilde m=\bar m+(\delta m^2-\mu^2)/(8\bar m)$ and $\bar m=(m_Y+m_N)/2$. Then
\begin{equation}
	v\cdot \tilde k_1=v_0\frac\mu2+\tilde m-m_{1I}-v\cdot l_1\simeq\frac{\delta m}2+\bar m-m_{1I}+\frac{\delta m^2-\mu^2}{8\bar m}-v\cdot l_1=\delta_1-v\cdot l_1-\epsilon'\,,
\end{equation}
with $\epsilon'=(\mu^2-\delta m^2)/(8\bar m)$. Analogously, the baryon propagator of the right leg reads
\begin{equation}
v\cdot \tilde k_2=\delta_2+v\cdot l_1-\epsilon'\,.
\end{equation}
All these baryon propagator denominators have a small negative contribution since $\epsilon'>0$. Typically, the $-\epsilon'$ term can be omitted. However, if $\delta_{1,2}\mp v\cdot l_1=0$, we can use that $v\cdot\tilde k_{1,2}\rightarrow0^-$, which is equivalent to taking $\delta_{1,2}=-\epsilon'$. This situation in fact occurs in the discussion around Eqs.~(\ref{eq:discussion-on-sign-of-a1-1}) and~(\ref{eq:discussion-on-sign-of-a1-2}), where using $\delta_{1,2}=-\epsilon'$ helps to separate the normal and anomalous contributions in a physically motivated fashion.

Next, we simplify the baryon propagators. First, we consider an intermediate hyperon-nucleon state, where, by definition
\begin{equation}
	\delta_1+\delta_2=m_1+m_2-m_{1I}-m_{2I}=0\,.
\end{equation}
Applying the averaged $\epsilon$-flip, the irreducible contribution follows as
\begin{gather}
	\frac 1{(\delta_1-v\cdot l_1+i\epsilon)(\delta_2+v\cdot l_1+i\epsilon)}\xrightarrow[]{\text{ irr. }}	-\frac 12\left(\frac 1{(\delta_1-v\cdot l_1+i\epsilon)^2}+\frac 1{(\delta_1-v\cdot l_1-i\epsilon)^2}\right)\nonumber\\
	=\frac 12\frac\partial{\partial\delta_1}\left(\frac 1{\delta_1-v\cdot l_1+i\epsilon}-\frac 1{-\delta_1+v\cdot l_1+i\epsilon}\right)\,.\label{eq:simplification-planar-box-irr-propagators}
\end{gather}
If at least one of the intermediate baryons is a decuplet particle, we need to consider the total planar box diagram. Then $\delta_1+\delta_2<0$, and we use partial fraction decomposition
\begin{equation}
	\frac 1{(\delta_1-v\cdot l_1+i\epsilon)(\delta_2+v\cdot l_1+i\epsilon)}=\frac 1{\delta_1+\delta_2}\left(\frac 1{\delta_1-v\cdot l_1+i\epsilon}+\frac 1{\delta_2+v\cdot l_1+i\epsilon}\right)\,.
\end{equation}

Since these two options are fundamentally different, we calculate them separately. In order to keep the notation short, we refer to the irreducible planar box as ``\boxdiagram irr'', while the total planar box with at least one decuplet baryon is ``\boxdiagram tot''.

Another crucial ingredient for the final spectral functions is the spin structure of the baryon legs. Anticipating the Cutkosky cuts below, we evaluate the spin structures for on-shell mesons with $l_{1,2}^\mu=(\omega_{1,2},\pm\mathbf l)$, $\omega_1+\omega_2=\mu$, and $x=\hat{\mathbf l}\cdot\hat e_z$. For the left and right baryon legs, we then obtain
\begin{align}
	\bar u_v &2S_{(1)}\cdot l_2 P_v^+2S_{(1)}\cdot l_1 u_v\nonumber\\
	&=\vert\mathbf l\vert^2(-1+x^2\mathbf v^2)-\omega_1\omega_2\mathbf v^2+ix\vert\mathbf l\vert (\omega_1-\omega_2)v_0\vert\mathbf v\vert
	+(\omega_1+\omega_2)(\mathbf l\times\boldsymbol{\sigma_1})\cdot\mathbf v\,,\\
	\bar u_v &2S_{(2)}\cdot( -l_2) P_v^+2S_{(2)}\cdot (-l_1) u_v\nonumber\\
	&=\vert\mathbf l\vert^2(-1+x^2\mathbf v^2)-\omega_1\omega_2\mathbf v^2+ix\vert\mathbf l\vert (\omega_1-\omega_2)v_0\vert\mathbf v\vert+(\omega_1+\omega_2)(\mathbf l\times \boldsymbol{\sigma_2})\cdot\mathbf v\,.
\end{align}
Multiplying both terms with each other and omitting vanishing terms (odd in $l_x$ or $l_y$),
\begin{align}
	S^{\boxdiagram}(x)&=\left( \vert\mathbf l\vert^2(-1+x^2\vert\mathbf v\vert^2)-\omega_1\omega_2\mathbf v^2+ix\vert\mathbf l\vert (\omega_1-\omega_2)v_0\sqrt{1-v_0^2}\right)^2\nonumber\\
	&\qquad+(\omega_1+\omega_2)^2(\mathbf l\times\boldsymbol{\sigma_1})\cdot\mathbf v\,(\mathbf l\times\boldsymbol{\sigma_2})\cdot\mathbf v\,.
\end{align}
Clearly, the central contribution of the potential is proportional to the term
\begin{align}
	S^{\boxdiagram}_C(x)
	&=\left( \vert\mathbf l\vert^2(-1+x^2\vert\mathbf v\vert^2)-\omega_1\omega_2\mathbf v^2+ix\vert\mathbf l\vert (\omega_1-\omega_2)v_0\sqrt{1-v_0^2}\right)^2\,.
\end{align}
For the tensor and spin-spin parts a short calculation is needed. Again, we directly discard terms odd in $l_x$ or $l_y$. Then
\begin{align}
	S^{\boxdiagram}_{T\&S}(x)&=(\omega_1+\omega_2)^2(\mathbf l\times\boldsymbol{\sigma_1})\cdot\mathbf v\,(\mathbf l\times\boldsymbol{\sigma_2})\cdot\mathbf v\nonumber\\
	&=\mu^2\mathbf v^2\left(\mathbf l\times\boldsymbol{\sigma_1}\right)_z\left(\mathbf l\times\boldsymbol{\sigma_2}\right)_z\nonumber\\
	&=\mu^2\mathbf v^2\left(l_x\sigma_{1y}-l_y\sigma_{1x}\right)\left(l_x\sigma_{2y}-l_y\sigma_{2x}\right)\nonumber\\
	&=\mu^2\mathbf v^2\left(l_x^2\sigma_{1y}\sigma_{2y}+l_y^2\sigma_{1x}\sigma_{2x}\right)\nonumber\\
	&=\mu^2\mathbf v^2 \frac{l_x^2+l_y^2}2\left(\sigma_{1y}\sigma_{2y}+\sigma_{1x}\sigma_{2x}\right)\nonumber\\
	&=\frac{\vert \mathbf l\vert^2(1-x^2)}2\mu^2\mathbf v^2 (\hat e_z\times\boldsymbol{\sigma_1})\cdot(\hat e_z\times\boldsymbol{\sigma_2})\nonumber\\
	&=\frac{\vert \mathbf l\vert^2(1-x^2)}2\left(-\mu^2+\delta m^2\right) \left((\hat e_z\cdot\boldsymbol{\sigma_1})(\hat e_z\cdot\boldsymbol{\sigma_2})-\boldsymbol{\sigma_1}\cdot\boldsymbol{\sigma_2}\right)\,.
\end{align}
Setting $\mu^2=q^2$ and utilizing $\delta m=-q_0$, we obtain
\begin{align}
	\left(-\mu^2+\delta m^2\right)&\left((\hat e_z\cdot\boldsymbol{\sigma_1})(\hat e_z\cdot\boldsymbol{\sigma_2})-\boldsymbol{\sigma_1}\cdot\boldsymbol{\sigma_2}\right)\nonumber\\
	&=\left(-q_0^2+\mathbf q^2+q_0^2\right)\left((\hat e_z\cdot\boldsymbol{\sigma_1})(\hat e_z\cdot\boldsymbol{\sigma_2})-\boldsymbol{\sigma_1}\cdot\boldsymbol{\sigma_2}\right)\nonumber\\
	&=(\mathbf q\cdot\boldsymbol{\sigma_1})(\mathbf q\cdot\boldsymbol{\sigma_2})-\mathbf q^2\boldsymbol{\sigma_1}\cdot\boldsymbol{\sigma_2}\,,
\end{align}
where we use $\mathbf q=\vert\mathbf q\vert \hat e_z$. As expected, we recover the familiar expression $\mathcal V_S=-\mathbf q^2 \mathcal V_T$. The tensor contribution to the spin structure thus reads
\begin{align}
	S^{\boxdiagram}_T(x)&=\frac{\vert \mathbf l\vert^2(1-x^2)}2\,.
\end{align}

Next, we proceed along the lines of Ref.~\cite{ourFirstPaper} to compute the discontinuity and, in turn, the spectral function. For this, we investigate the crossed channel $B\bar B\rightarrow$ two mesons $\rightarrow B\bar B$, by setting the intermediate mesons on-shell with Cutkosky cutting rules
\begin{equation}
	\frac 1{l_i^2-M_i^2+i\epsilon}\rightarrow(-2\pi i)\theta(l_i^0)\frac{\delta(l_i^0-\omega_i)}{2\omega_i}\,,
\end{equation}
where $ \omega_i=\sqrt{\mathbf l_i^2+M_i^2}$. Subsequently, these delta functions are used to evaluate the $dl_{1,2}^0$ integrations in Eq.~(\ref{eq:starting-point-planar-box}). After performing a trivial three-momentum integration (e.g., $d^3l_2$ in Eq.~(\ref{eq:starting-point-planar-box})),
\begin{align}
	\text{disc}\left(\mathcal V^{\boxdiagram\,\text{irr}}_X\right)&=-i\int\frac{d^3l}{(2\pi)^3}\,S^{\boxdiagram}_X(x)\frac{(2\pi)\delta(\mu-\omega_1-\omega_2)}{2\omega_12\omega_2}\nonumber\\
	&\hspace{2cm}\times\frac 12\frac\partial{\partial \delta_1}\left(\frac 1{\delta_1-v\cdot l_1+i\epsilon}-\frac1{-\delta_1+v\cdot l_1+i\epsilon}\right)\,,\\
	\text{disc}\left(\mathcal V^{\boxdiagram\,\text{tot}}_X\right)&=-i\int\frac{d^3l}{(2\pi)^3}\,S^{\boxdiagram}_X(x)\frac{(2\pi)\delta(\mu-\omega_1-\omega_2)}{2\omega_12\omega_2}\nonumber\\
	&\hspace{2cm}\times\frac 1{\delta_1+\delta_2}\left(\frac 1{\delta_1-v\cdot l_1+i\epsilon}+\frac1{\delta_2+v\cdot l_1+i\epsilon}\right)\,,
\end{align}
where $X$ represents either a central ($C$) or tensor ($T$) potential. We further use that the four-momenta of the external baryons fulfill $p_1^0-p_1^{\prime 0}=\mu$ and $\mathbf p_1-\mathbf p_1'=\mathbf 0$. Using
\begin{equation}
	\frac{\delta(\mu-\omega_1-\omega_2)}{2\omega_12\omega_2}=\frac{\delta\left(\vert\mathbf l\vert-\frac w2\right)}{2w\mu}\,,
\end{equation}
we obtain
\begin{align}
	\text{disc}\left(\mathcal V^{\boxdiagram\,\text{irr}}_X\right)&=-\frac i{4\pi\mu\vert\mathbf v\vert^2w}\int_{-1}^1dx\,S^{\boxdiagram}_X(x)\frac 12\frac\partial{\partial b_1}\left(\frac 1{b_1+ix}-\frac 1{-b_1-ix}\right)\,,\label{eq:disc-planar-box-irr-start}\\
	\text{disc}\left(\mathcal V^{\boxdiagram\,\text{tot}}_X\right)&=-\frac i{4\pi\mu\vert\mathbf v\vert^2w}\int_{-1}^1dx\,S^{\boxdiagram}_X(x)\frac 1{b_1-b_2}\left(\frac 1{b_1+ix}-\frac 1{b_2+ix}\right)\,,\label{eq:disc-planar-box-tot-start}
\end{align}
where $b_{1,2}=2(\pm\delta_{1,2}-v_0\omega_1)/(\vert\mathbf v\vert w)$. Notice that we refrain here from including the $+i\epsilon$ terms, as they do not influence the resulting discontinuities directly. However, it is essential for the anomalous contribution to remember the correspondence between the baryon propagators above and the intermediate baryons to which they originally belong (i.e., whether they are located at the left or right baryon leg). The $+i\epsilon$ prescription helps to distinguish the baryon propagators accordingly.
%%%%%%%%%%%%%%%%%%%%%%%%%%%%%%%%%%%%
%%%%%%%%%%%%%%%%%%%%%%%%%%%%%%%%%%%%
\subsubsection{Tensor and spin-spin contribution}\label{sec:planar-box-tensor}\phantom{x}
\newline
\newline
We begin with the irreducible \boxdiagram. Using Eq.~(\ref{eq:disc-planar-box-irr-start}), we obtain the normal contribution through
\begin{align}
	\text{disc}\left(\mathcal V^{\boxdiagram\, \text{irr}}_T\right)	&=-\frac i{4\pi\mu\vert\mathbf v\vert^2w} \int_{-1}^1dx\,S^{\boxdiagram}_T(x)\frac\partial{\partial b_1}\frac{1}{b_1+ix}\nonumber\\
	&=2i\frac 1{16\pi}\frac w{\mu\vert\mathbf v\vert^2}\left(1-b_1\arctan\left(\frac1{b_1}\right)\right)\,,\label{eq:disc-V_T-irr}
\end{align}
where $b_1=2a_1/w$ with $a_1=(\delta_1-v_0\omega_1)/\vert\mathbf v\vert$.

Since for the $\pi K$, $\eta K$, and $KK$ exchanges the intermediate nucleon is adjacent to an external hyperon, there is always an anomalous contribution to the irreducible \boxdiagram for these exchanges. We calculate it using the method developed in Ref.~\cite{ourFirstPaper}, where we obtain the anomalous contribution as an analytic continuation from the normal discontinuity. This procedure is equivalent to setting the intermediate nucleon on-shell through the generalized Cutkosky cutting rule, where the nucleon propagator is effectively replaced with a small circular contour around its complex-valued singularity, i.e., as its residue. We fix the orientation of the contour, and thus the overall sign of the anomalous contribution, through the analytic continuation from the case where only a normal contribution exists.

First, we investigate the situation where the intermediate nucleon is located at the left baryon leg. After performing the averaged $\epsilon$-flip and the simplification with the derivative in Eq.~(\ref{eq:simplification-planar-box-irr-propagators}), we can still identify the nucleon propagator with the first term $1/(\delta_1-v\cdot l_1+i\epsilon)$. If no anomalous contribution occurred at the left baryon leg, we would have $b_1<0$ (for $\mu>M_1+M_2$) and the baryon propagator pole at $x=ib_1$ (see Eq.~(\ref{eq:disc-planar-box-irr-start})) would lie in the lower half plane below the $dx$ integration contour from $-1$ to $1$ along the real axis. This situation is analogous to the calculation of the anomalous contribution to the \trileft diagram in Ref.~\cite{ourFirstPaper}. Then, we analytically continue the intermediate baryon mass at the left baryon leg to $m_N$, which leads to $b_1>0$ (for $\mu>M_1+M_2$)\footnote{For the anomalous contribution, we can lower $\mu$ below the normal threshold $\mu_\text{thr.}^\text{norm.}=M_1+M_2$ where $b_1$ becomes purely imaginary. It is only possible to lower $\mu$ until we reach the anomalous threshold $\mu_\text{thr.}^\text{anom.}$, which is defined through the resulting singularity at the endpoint of the original $dx$ integration from $-1$ to $1$~\cite{ourFirstPaper}; see also Eqs.~(\ref{eq:threshold-anom-piK}) to~(\ref{eq:threshold-anom-KK}) for the formulae of the anomalous thresholds of the $\pi K$, $\eta K$, and $KK$ exchanges, respectively.}. During this process, the pole at $x=ib_1$ crosses the original $dx$ integration contour along the real axis and we pick up an additional integral along a clockwise contour $\gamma_1$ around the complex-valued pole of the nucleon propagator at $x=ib_1$. Consequently,
\begin{align}
	\text{disc}\left(\mathcal V^{\boxdiagram\,\text{irr}}_{T,\,a1}\right)&=-\frac i{4\pi\mu\vert\mathbf v\vert^2w}\oint_{\gamma_1}dx\, S^{\boxdiagram}_T(x)\frac 12\frac\partial{\partial b_1}\frac 1{i(x-ib_1)}\nonumber\\
	&=-\frac i{4\pi\mu\vert\mathbf v\vert^2w}(-2\pi i)\frac 12\frac\partial{\partial b_1} \frac{S^{\boxdiagram}_T(ib_1)}i\nonumber\\
	&=2i\frac {w\pi b_1}{32\pi\mu\vert\mathbf v\vert^2}\nonumber\\
	&=2i \frac 1{16\pi}\pi \frac {a_1}{\mu\vert\mathbf v\vert^2}\,,\label{eq:disc-V_T-irr-a1}
\end{align}
where the subscript $a1$ indicates that this anomalous contribution is obtained through an on-shell nucleon at the left baryon leg.

The anomalous contribution $a2$ exists if the intermediate nucleon is located at the right baryon leg, a situation analogous to the discussion of the \triright diagram in Ref.~\cite{ourFirstPaper}. The right-leg baryon propagator \mbox{$1/(-\delta_1+v\cdot l_1+i\epsilon)$} follows from Eq.~(\ref{eq:simplification-planar-box-irr-propagators}), and corresponding anomalous contributions only occur if $b_1<0$ (for $\mu>M_1+M_2$). Then, the complex-valued pole at $x=ib_1$ is located in the lower half plane. Following exactly the same steps as for an intermediate nucleon at the left baryon leg, we eventually find that the additional integration contour $\gamma_1'$ around the complex-valued pole at $x=ib_1$ must be oriented counterclockwise. This leads to a different overall sign for the anomalous contribution $a2$,
\begin{align}
	\text{disc}\left(\mathcal V^{\boxdiagram\,\text{irr}}_{T,\,a2}\right)&=-\frac i{4\pi\mu\vert\mathbf v\vert^2w}\oint_{\gamma_1'}dx\, S^{\boxdiagram}_T(x)\frac 12\frac\partial{\partial b_1}\frac 1{i(x-ib_1)}\nonumber\\
	&=-\text{disc}\left(\mathcal V^{\boxdiagram\,\text{irr}}_{T,\,a1}\right)\nonumber\\
	&=-2i \frac 1{16\pi}\pi \frac {a_1}{\mu\vert\mathbf v\vert^2}\,.\label{eq:disc-V_T-irr-a2}
\end{align}
Since the anomalous contribution $a1$ only exists for $b_1>0$ and the $a2$ contribution only for $b_1<0$, exactly one of them contributes to each irreducible $\pi K$, $\eta K$, or $KK$ planar box diagram.

Next, we compute the total \boxdiagram with at least one intermediate decuplet particle. Using Eq.~(\ref{eq:disc-planar-box-tot-start}), the normal contribution reads
\begin{align}
	\text{disc}\left(\mathcal V^{\boxdiagram\, \text{tot}}_T\right)	&=-\frac i{4\pi\mu\vert\mathbf v\vert^2w}\int_{-1}^1 dx\,S^{\boxdiagram}_T(x)\frac{1}{b_1-b_2}\left(\frac {1}{b_1+ix}-\frac {1}{b_2+ix}\right)\nonumber\\
	&=2i\frac{1}{16\pi}\left(\frac w{2\mu\vert\mathbf v\vert^2}-\frac{4a_1^2+ w^2}{4\mu\vert\mathbf v\vert(\delta_1+\delta_2)}\arctan\left(\frac{ 1}{b_1} \right)\right.\nonumber\\
	&\hspace{3cm}\left. +\frac{4a_2^2+ w^2}{4\mu\vert\mathbf v\vert(\delta_1+\delta_2)}\arctan\left(\frac{ 1}{b_2} \right)\right)\,,\label{eq:disc-V_T-tot}
\end{align}
where $b_{1,2}=2a_{1,2}/w$ and $a_{1,2}=(\pm\delta_{1,2}-v_0\omega_1)/\vert\mathbf v\vert$.

Again, the anomalous contribution $a1$ (corresponding to an on-shell nucleon at the left baryon leg) is only present if $b_1>0$ (for $\mu>M_1+M_2$) and the corresponding pole at $x=ib_1$ lies in the upper half plane. Consequently, the anomalous contribution $a1$ is obtained via the integral along a clockwise contour $\gamma_1$ around the pole $x=ib_1$,
\begin{align}
	\text{disc}\left(\mathcal V^{\boxdiagram\, \text{tot}}_{T,\, a1}\right)&=-\frac i{4\pi\mu\vert\mathbf v\vert^2w}\oint_{\gamma_1}dx\,S^{\boxdiagram}_T(x)\frac 1{b_1-b_2}\frac 1{i(x-ib_1)}\nonumber\\
	&= -\frac i{4\pi\mu\vert\mathbf v\vert^2w}(-2\pi i)\frac{S^{\boxdiagram}_T(ib_1)}{i(b_1-b_2)}\nonumber\\
	&=2i\frac{1}{16\pi}\pi \frac{w^2+4a_1^2}{4\mu\vert\mathbf v\vert(\delta_1+\delta_2)}\,.\label{eq:disc-V_T-tot-a1}
\end{align}
An anomalous contribution $a2$ occurs when an intermediate nucleon is located at the right baryon leg, adjacent to a heavier external hyperon, i.e., if $b_2<0$ (for $\mu>M_1+M_2$). The corresponding pole of the nucleon propagator at $x=ib_2$ is thus located in the lower half plane. Consequently, the anomalous contribution $a2$ is obtained via the integral along a counterclockwise contour $\gamma_2$ around the pole,
\begin{align}
	\text{disc}\left(\mathcal V^{\boxdiagram\, \text{tot}}_{T,\, a2}\right)&=-\frac i{4\pi\mu\vert\mathbf v\vert^2w}\oint_{\gamma_2}dx\,S^{\boxdiagram}_T(x)\frac 1{b_1-b_2}\frac {-1}{i(x-ib_2)}\nonumber\\
	&= -\frac i{4\pi\mu\vert\mathbf v\vert^2w}(2\pi i)\frac{-S^{\boxdiagram}_T(ib_2)}{i(b_1-b_2)}\nonumber\\
	&=2i\frac{1}{16\pi}\pi \frac{w^2+4a_2^2}{4\mu\vert\mathbf v\vert(\delta_1+\delta_2)}\nonumber\\
	&=\left.\text{disc}\left(\mathcal V^{\boxdiagram\, \text{tot}}_{T,\, a1}\right)\right\vert_{a_1\rightarrow a_2}\,.\label{eq:disc-V_T-tot-a2}
\end{align}

The spectral functions follow directly from the discontinuities. Generally, \mbox{$\rho=\mathcal N \text{\,Im\,} \mathcal V=\mathcal N \text{\,disc\,} \mathcal V/(2i)$} for any combination of sub- and superscripts. Then, the spectral functions for the tensor contribution of the planar box diagram read
\begin{align}
	\rho_T^{\boxdiagram\,\text{irr}}&=\frac{\mathcal N^{\boxdiagram}}{16\pi}\frac w{\mu\vert\mathbf v\vert^2}\left(1-b_1\arctan\left(\frac{1}{b_1} \right)\right)\,,\label{eq:planar-box-irr-spectral-function-T}\\
	\rho_{T,\,a1}^{\boxdiagram\,\text{irr}}&=\frac{\mathcal N^{\boxdiagram}}{16\pi}\pi\frac{a_1}{\mu\vert\mathbf v\vert^2}\,,\label{eq:planar-box-irr-spectral-function-Ta1}\\
	\rho_{T,\,a2}^{\boxdiagram\,\text{irr}}&=-\frac{\mathcal N^{\boxdiagram}}{16\pi}\pi\frac{a_1}{\mu\vert\mathbf v\vert^2}\,,\label{eq:planar-box-irr-spectral-function-Ta2}\\
	\rho_T^{\boxdiagram\,\text{tot}}&=\frac{\mathcal N^{\boxdiagram}}{16\pi}\left(\frac w{2\mu\vert\mathbf v\vert^2}-\frac{4a_1^2+ w^2}{4\mu\vert\mathbf v\vert(\delta_1+\delta_2)}\arctan\left(\frac{ 1}{b_1} \right)\right.\nonumber\\
	&\hspace{3cm}\left. +\frac{4a_2^2+ w^2}{4\mu\vert\mathbf v\vert(\delta_1+\delta_2)}\arctan\left(\frac{ 1}{b_2} \right)\right)\,,\label{eq:planar-box-dec-spectral-function-T}\\
	\rho_{T,\,a1}^{\boxdiagram\,\text{tot}}&=\frac{\mathcal N^{\boxdiagram}}{16\pi}\pi \frac{w^2+4a_1^2}{4\mu\vert\mathbf v\vert(\delta_1+\delta_2)}\,,\label{eq:planar-box-dec-spectral-function-Ta1}\\
	\rho_{T,\,a2}^{\boxdiagram\,\text{tot}}&=\frac{\mathcal N^{\boxdiagram}}{16\pi}\pi \frac{w^2+4a_2^2}{4\mu\vert\mathbf v\vert(\delta_1+\delta_2)}\,,\label{eq:planar-box-dec-spectral-function-Ta2}
\end{align}
with the baryon mass splitting $\delta_{1,2}=m_{1,2}-m_{1I,2I}$. Further, $b_{1,2}=2a_{1,2}/w$ with $a_{1,2}=(\pm\delta_{1,2}-v_0\omega_1)/\vert\mathbf v\vert $, $w=\sqrt{(\mu^2-(M_1+M_2)^2)(\mu^2-(M_1-M_2)^2)/\mu^2}$, $\omega_i=\sqrt{M_i^2+w^2/4}$, $v^\mu=(v_0,\mathbf v)$, $v_0=\delta m/\mu$, and $\vert\mathbf v\vert=\sqrt{1-v_0^2}$. The anomalous spectral functions $\rho_{T,\,a1}^{\boxdiagram\,\text{irr}}$ and $\rho_{T,\,a1}^{\boxdiagram\,\text{tot}}$ only contribute for $b_1>0$, $\rho_{T,\,a2}^{\boxdiagram\,\text{irr}}$ for $b_1<0$, and $\rho_{T,\,a2}^{\boxdiagram\,\text{tot}}$ for $b_2<0$ (all for $\mu>M_1+M_2$). Below the normal threshold, the anomalous contributions extend down to the anomalous threshold $\mu_\text{thr.}^\text{anom.}$, see Eqs.~(\ref{eq:threshold-anom-piK}) to~(\ref{eq:threshold-anom-KK}). We numerically verified that these results agree with the ones from the explicit calculation in Appendix~\ref{sec:alternative-planar-box-tensor}. Notice that we keep the isospin-dependent prefactor $\mathcal N^{\boxdiagram}$ general. For an intermediate octet baryon state, i.e., for the irreducible planar box diagram, we use $\mathcal N^{\boxdiagram}$ as defined in Eq.~(\ref{eq:planar-box-isospin}). If we encounter intermediate decuplet excitations, i.e., for the total planar box diagram, the appropriate usage of $\mathcal N^{\boxdiagramleftdec}$, $\mathcal N^{\boxdiagramrightdec}$, or $\mathcal N^{\boxdiagrambothdec}$ is implied, see Eqs.~(\ref{eq:planar-box-left-dec-isospin}),~(\ref{eq:planar-box-right-dec-isospin}), and~(\ref{eq:planar-box-both-dec-isospin}), respectively.

Before closing this subsection, we discuss an interesting feature of the spectral functions for the total \boxdiagram (needed for at least one intermediate decuplet baryon)\footnote{The same considerations can be made for the \crossedboxdiagram and for the central contribution of the \boxdiagram.}. When taking $b_{1}\rightarrow 0^\pm$ (analogously for $b_2$), an ambiguity appears in $\rho_T^{\boxdiagram\,\text{tot}}$, as there $\arctan(1/b_1)=\pm \pi/2$. This is resolved once the complete spectral function including the anomalous contribution is considered. Clearly, the anomalous contribution must only be taken into account if $b_1>0$. Then
\begin{alignat}{2}
	b_1&\rightarrow0^+:\qquad &\rho^{\boxdiagram\, \text{tot}}_{T}+\rho^{\boxdiagram\, \text{tot}}_{T,\,a1}&=\frac{\mathcal N^{\boxdiagram}}{16\pi}\left(\frac w{2\mu}-\frac{w^2}{4\mu\delta_2}\frac\pi 2\right.\nonumber\\
	&&&\qquad\qquad\left.+\frac{4a_2^2+ w^2}{4\mu\delta_2}\arctan\left(\frac{1}{b_2} \right)+\pi \frac{w^2}{4\mu\delta_2}\right)\,,\label{eq:discussion-on-sign-of-a1-1}\\
	b_1&\rightarrow0^-:\quad&\rho^{\boxdiagram\, \text{tot}}_{T}&=\frac{\mathcal N^{\boxdiagram}}{16\pi}\left(\frac w{2\mu}-\frac{w^2}{4\mu\delta_2}\left(-\frac\pi 2\right)\right.\nonumber\\
	&&&\qquad\qquad\left.+\frac{4a_2^2+w^2}{4\mu\delta_2}\arctan\left(\frac{1}{b_2} \right)\right)\,.\label{eq:discussion-on-sign-of-a1-2}
\end{alignat}
Both cases yield the same result. While both options are valid, we should nevertheless prefer the option that does not need the anomalous contribution. Recall that in the discussion following Eq.~(\ref{eq:baryon-propagator-infinitesimal-real-part}), we motivated why for vanishing $\delta_1$ we should utilize $\delta_1=-\epsilon'<0$. This choice is reproduced when using $b_1\rightarrow0^-$.

%%%%%%%%%%%%%%%%%%%%%%%%%%%%%%%%%%%%
%%%%%%%%%%%%%%%%%%%%%%%%%%%%%%%%%%%%
\subsubsection{Central contribution}\label{sec:planar-box-central}\phantom{x}
\newline
\newline
We now calculate the central potential of the \boxdiagram diagram. Following Eq.~(\ref{eq:disc-planar-box-irr-start}), we obtain the normal contribution of the irreducible planar box diagram as
\begin{align}
	\text{disc}\left(\mathcal V^{\boxdiagram\, \text{irr}}_C\right)&=-\frac i{4\pi\mu\vert\mathbf v\vert^2w}\int_{-1}^1dx\,S_C^{\boxdiagram}(x)\frac{\partial}{\partial b_1}\frac{1}{b_1+ix}\nonumber\\
	&=2i\frac {-1}{4\pi\mu\vert\mathbf v\vert^3w^2}\frac\partial{\partial b_1}\int_{-1}^1dx\frac{\alpha_0b_1+\alpha_2b_1x^2+\tilde \alpha_2x^2+\alpha_4b_1x^4+\tilde\alpha_4x^4}{b_1^2+x^2}\nonumber\\
	&=2i\frac {-1}{4\pi\mu\vert\mathbf v\vert^3w^2}\frac\partial{\partial b_1}\left(2\alpha_2 b_1+2\tilde \alpha_2+\frac 23\alpha_4b_1+\frac 23\tilde \alpha_4-2\alpha_4b_1^3-2\tilde\alpha_4b_1^2\right.\nonumber\\
	&\hspace{2cm}\left. + 2\left(\alpha_0-\alpha_2b_1^2-\tilde\alpha_2b_1+\alpha_4b_1^4+\tilde\alpha_4b_1^3\right)\arctan\left(\frac 1{b_1}\right)\right)\nonumber\\
	&=2i\frac{1}{16\pi}\frac {-4}{ w^2\mu\vert\mathbf v\vert^3}\left(4\alpha_2+\frac 83\alpha_4-8\alpha_4 b_1^2-6\tilde \alpha_4 b_1\right.\nonumber\\
	&\hspace{2cm}\left.-2\frac{\alpha_0+\alpha_2+\alpha_4-(\tilde\alpha_2+\tilde\alpha_4)b_1}{1+b_1^2}\right.\nonumber\\
	&\hspace{2cm}\left.-2\left(2\alpha_2b_1+\tilde\alpha_2-4\alpha_4b_1^3-3\tilde\alpha_4 b_1^2\right)\arctan\left(\frac 1{b_1}\right)\right)\,,\label{eq:disc-V_C-irr}
\end{align}
with $v^\mu=(v_0,\mathbf v)$, $v_0=\delta m/\mu$, $\vert\mathbf v\vert=\sqrt{1-v_0^2}$, and
\begin{align}
	\alpha_0&=\left(\omega_1\omega_2\vert\mathbf v\vert^2+\frac{w^2}4\right)^2\frac{w\vert\mathbf v\vert}2\,,\label{eq:start-variables}\\
	\alpha_2&=\left(-2\vert\mathbf v\vert^2\frac{w^2}4\left(\omega_1\omega_2\vert\mathbf v\vert^2+\frac{w^2}4\right)-\vert\mathbf v\vert^2v_0^2\frac{w^2}4(\omega_1-\omega_2)^2\right)\frac{w\vert\mathbf v\vert}2\,,\\
	\tilde\alpha_2&=-2\vert\mathbf v\vert^2\frac{w^2}4(\omega_1-\omega_2)v_0\left(\omega_1\omega_2\vert\mathbf v\vert^2+\frac{w^2}4\right)\,,\\
	\alpha_4&=\vert\mathbf v\vert^4\frac{w^4}{16}\frac{w\vert\mathbf v\vert}2\,,\\
	\tilde\alpha_4&=2\vert\mathbf v\vert^4\frac{w^4}{16}(\omega_1-\omega_2)v_0\,,\\
	b_1&=\frac{2(\delta_1-v_0\omega_1)}{\vert\mathbf v\vert w}=\frac{2a_1}w\,,\\
	w&=\frac{\sqrt{(\mu^2-(M_1+M_2)^2)(\mu^2-(M_1-M_2)^2)}}\mu\,,\\
	\omega_i&=\sqrt{M_i^2+\frac{w^2}4}\,.\label{eq:end-variables}
\end{align}
For $\delta_1=\delta m=0$, i.e., $b_1=0$ and $\vert\mathbf v\vert=1$, the result reduces to
\begin{equation}
	\text{disc}\left(\mathcal V^{\boxdiagram\, \text{irr}}_C\right)=2i\frac{1}{16\pi}\frac 4{w^2\mu}\left(2\alpha_0-2\alpha_2-\frac 23\alpha_4\right)\,.
\end{equation}
For $\pi\pi$ exchange, this result and the corresponding tensor result reproduce the $g_A^4$ planar box contributions of the $NN$ potential in Ref.~\cite{Kaiser:1997mw}, up to the different overall sign convention. Next, we determine the anomalous contribution to the irreducible \boxdiagram. Analogously to the tensor potential in Sec.~\ref{sec:planar-box-tensor}, we obtain
\begin{align}
	\text{disc}\left(\mathcal V^{\boxdiagram\,\text{irr}}_{C,\,a1}\right)&=-\frac i{4\pi\mu\vert\mathbf v\vert^2w}\oint_{\gamma_1}dx\, S^{\boxdiagram}_C(x)\frac 12\frac\partial{\partial b_1}\frac 1{i(x-ib_1)}\nonumber\\
	&=-\frac i{4\pi\mu\vert\mathbf v\vert^2w}(-2\pi i)\frac 12\frac\partial{\partial b_1} \frac{S^{\boxdiagram}_C(ib_1)}i\nonumber\\
	&=2i\frac{1}{16\pi}\frac{2\pi}{\mu\vert\mathbf v\vert}\left(2\delta_1-\delta m\right)\left(\frac{w^2}4+a_1^2\vert\mathbf v\vert^2+\omega_1\omega_2\vert\mathbf v\vert^2 +a_1(\omega_1-\omega_2)v_0\vert\mathbf v\vert\right)\,,\label{eq:disc-V_C-irr-a1}
\end{align}
and
\begin{align}
	\text{disc}\left(\mathcal V^{\boxdiagram\,\text{irr}}_{C,\,a2}\right)&=-\frac i{4\pi\mu\vert\mathbf v\vert^2w}\oint_{\gamma_1'}dx\, S^{\boxdiagram}_C(x)\frac 12\frac\partial{\partial b_1}\frac 1{i(x-ib_1)}\nonumber\\
	&=-\text{disc}\left(\mathcal V^{\boxdiagram\,\text{irr}}_{C,\,a1}\right)\,.\label{eq:disc-V_C-irr-a2}
\end{align}

Following Eq.~(\ref{eq:disc-planar-box-tot-start}), we obtain the normal contribution of the total \boxdiagram with at least one intermediate decuplet baryon as
\begin{align}
	\text{disc}\left(\mathcal V^{\boxdiagram\, \text{tot}}_C\right)&=-\frac i{4\pi\mu\vert\mathbf v\vert^2w}\int_{-1}^1 dx\,S^{\boxdiagram}_C(x)\frac{1}{b_1-b_2}\left(\frac {1}{b_1+ix}-\frac {1}{b_2+ix}\right)\nonumber\\
	&=-2i\frac 1{4\pi \mu\vert\mathbf v\vert^3w^2}\frac1{ b_1-b_2}\int_{-1}^1dx\bigg\{\frac{\alpha_0b_1+\alpha_2b_1x^2+\tilde \alpha_2x^2+\alpha_4b_1x^4+\tilde\alpha_4x^4}{b_1^2+x^2}\nonumber\\
	&\hspace{1cm}-\frac{\alpha_0b_2+\alpha_2b_2x^2+\tilde \alpha_2x^2+\alpha_4b_2x^4+\tilde\alpha_4x^4}{b_2^2+x^2}\bigg\}\nonumber\\
	&=2i\frac{1}{16\pi } \left(-\frac{8}{w^2\mu\vert\mathbf v\vert^3}\left(\alpha_2+\alpha_4\left(\frac{1}3-b_1^2-b_1b_2-b_2^2\right)-\tilde\alpha_4(b_1+b_2)\right)\right.\nonumber\\
	&\hspace{1cm} -4\frac{\alpha_0-\alpha_2b_1^2-\tilde\alpha_2b_1+\alpha_4b_1^4+\tilde\alpha_4b_1^3}{w\mu \vert\mathbf v\vert^2(\delta_1+\delta_2)}\arctan\left(\frac 1{b_1}\right)\nonumber\\
	&\hspace{1cm}+\left. 4\frac{\alpha_0-\alpha_2b_2^2-\tilde\alpha_2b_2+\alpha_4b_2^4+\tilde\alpha_4b_2^3}{w\mu \vert\mathbf v\vert^2(\delta_1+\delta_2)}\arctan\left(\frac 1{b_2}\right)\right)\,,\label{eq:disc-V_C-tot}
\end{align}
where $b_{1,2}=2a_{1,2}/w$ with $a_{1,2}=(\pm\delta_{1,2}-v_0\omega_1)/\vert\mathbf v\vert$. Again, the anomalous contributions are obtained analogously to Sec.~\ref{sec:planar-box-tensor} as
\begin{align}
	\text{disc}\left(\mathcal V^{\boxdiagram\, \text{tot}}_{C,\, a1}\right)&=-\frac i{4\pi\mu\vert\mathbf v\vert^2w}\oint_{\gamma_1}dx\,S^{\boxdiagram}_C(x)\frac 1{b_1-b_2}\frac 1{i(x-ib_1)}\nonumber\\
	&= -\frac i{4\pi\mu\vert\mathbf v\vert^2w}(-2\pi i)\frac{S^{\boxdiagram}_C(ib_1)}{i(b_1-b_2)}\nonumber\\
	&=2i\frac{1}{16\pi}\frac{2\pi}{(\delta_1+\delta_2)\mu\vert\mathbf v\vert}\left(\frac{w^2}4+a_1^2\vert\mathbf v\vert^2+\omega_1\omega_2\vert\mathbf v\vert^2 +a_1(\omega_1-\omega_2)v_0\vert\mathbf v\vert\right)^2\,,\label{eq:disc-V_C-tot-a1}
\end{align}
and
\begin{align}
	\text{disc}\left(\mathcal V^{\boxdiagram\, \text{tot}}_{C,\, a2}\right)&=-\frac i{4\pi\mu\vert\mathbf v\vert^2w}\oint_{\gamma_2}dx\,S^{\boxdiagram}_C(x)\frac 1{b_1-b_2}\frac {-1}{i(x-ib_2)}\nonumber\\
	&= -\frac i{4\pi\mu\vert\mathbf v\vert^2w}(2\pi i)\frac{-S^{\boxdiagram}_C(ib_2)}{i(b_1-b_2)}\nonumber\\
	&=2i\frac{1}{16\pi}\frac{2\pi}{(\delta_1+\delta_2)\mu\vert\mathbf v\vert}\left(\frac{w^2}4+a_2^2\vert\mathbf v\vert^2+\omega_1\omega_2\vert\mathbf v\vert^2 +a_2(\omega_1-\omega_2)v_0\vert\mathbf v\vert\right)^2\nonumber\\
	&=\left.\text{disc}\left(\mathcal V^{\boxdiagram\, \text{tot}}_{C,\, a1}\right)\right\vert_{a_1\rightarrow a_2}\,.\label{eq:disc-V_C-tot-a2}
\end{align}

We now summarize all spectral functions for the central contribution of the \boxdiagram,
\begin{align}
	\rho_C^{\boxdiagram\,\text{irr}}&=\frac{\mathcal N^{\boxdiagram}}{16\pi}\frac {-4}{ w^2\mu\vert\mathbf v\vert^3}\left(4\alpha_2+\frac 83\alpha_4-8\alpha_4 b_1^2-6\tilde \alpha_4 b_1-2\frac{\alpha_0+\alpha_2+\alpha_4-(\tilde\alpha_2+\tilde\alpha_4)b_1}{1+b_1^2}\right.\nonumber\\
	&\hspace{3cm}\left.-2\left(2\alpha_2b_1+\tilde\alpha_2-4\alpha_4b_1^3-3\tilde\alpha_4 b_1^2\right)\arctan\left(\frac 1{b_1}\right)\right)\,,\label{eq:planar-box-irr-spectral-function-C}\\
	\rho_{C,\,a1}^{\boxdiagram\,\text{irr}}&=\frac{\mathcal N^{\boxdiagram}}{16\pi}\frac{2\pi}{\mu\vert\mathbf v\vert}\left(2\delta_1-\delta m\right)\left(\frac{w^2}4+a_1^2\vert\mathbf v\vert^2+\omega_1\omega_2\vert\mathbf v\vert^2 +a_1(\omega_1-\omega_2)v_0\vert\mathbf v\vert\right)\,,\label{eq:planar-box-irr-spectral-function-Ca1}\\
	\rho_{C,\,a2}^{\boxdiagram\,\text{irr}}&=-\frac{\mathcal N^{\boxdiagram}}{16\pi}\frac{2\pi}{\mu\vert\mathbf v\vert}\left(2\delta_1-\delta m\right)\left(\frac{w^2}4+a_1^2\vert\mathbf v\vert^2+\omega_1\omega_2\vert\mathbf v\vert^2 +a_1(\omega_1-\omega_2)v_0\vert\mathbf v\vert\right)\,,\label{eq:planar-box-irr-spectral-function-Ca2}\\
	\rho_C^{\boxdiagram\,\text{tot}}&=\frac{\mathcal N^{\boxdiagram}}{16\pi } \left(-\frac{8}{w^2\mu\vert\mathbf v\vert^3}\left(\alpha_2+\alpha_4\left(\frac{1}3-b_1^2-b_1b_2-b_2^2\right)-\tilde\alpha_4(b_1+b_2)\right)\right.\nonumber\\
	&\hspace{3cm} -4\frac{\alpha_0-\alpha_2b_1^2-\tilde\alpha_2b_1+\alpha_4b_1^4+\tilde\alpha_4b_1^3}{w\mu \vert\mathbf v\vert^2(\delta_1+\delta_2)}\arctan\left(\frac 1{b_1}\right)\nonumber\\
	&\hspace{3cm}\left. + 4\frac{\alpha_0-\alpha_2b_2^2-\tilde\alpha_2b_2+\alpha_4b_2^4+\tilde\alpha_4b_2^3}{w\mu \vert\mathbf v\vert^2(\delta_1+\delta_2)}\arctan\left(\frac 1{b_2}\right)\right)\,,\label{eq:planar-box-dec-spectral-function-C}\\
	\rho_{C,\,a1}^{\boxdiagram\,\text{tot}}&=\frac{\mathcal N^{\boxdiagram}}{16\pi}\frac{2\pi}{(\delta_1+\delta_2)\mu\vert\mathbf v\vert}\left(\frac{w^2}4+a_1^2\vert\mathbf v\vert^2+\omega_1\omega_2\vert\mathbf v\vert^2 +a_1(\omega_1-\omega_2)v_0\vert\mathbf v\vert\right)^2\,,\label{eq:planar-box-dec-spectral-function-Ca1}\\
	\rho_{C,\,a2}^{\boxdiagram\,\text{tot}}&=\frac{\mathcal N^{\boxdiagram}}{16\pi}\frac{2\pi}{(\delta_1+\delta_2)\mu\vert\mathbf v\vert}\left(\frac{w^2}4+a_2^2\vert\mathbf v\vert^2+\omega_1\omega_2\vert\mathbf v\vert^2 +a_2(\omega_1-\omega_2)v_0\vert\mathbf v\vert\right)^2\,,\label{eq:planar-box-dec-spectral-function-Ca2}
\end{align}
where all needed variables can be found in Eqs.~(\ref{eq:start-variables}) to~(\ref{eq:end-variables}). As for the tensor contribution, $\rho_{C,\,a1}^{\boxdiagram\,\text{irr}}$ and $\rho_{C,\,a1}^{\boxdiagram\,\text{tot}}$ only contribute for $b_1>0$, $\rho_{C,\,a2}^{\boxdiagram\,\text{irr}}$ for $b_1<0$, and $\rho_{C,\,a2}^{\boxdiagram\,\text{tot}}$ for $b_2<0$ (for $\mu>M_1+M_2$). Below the normal threshold, the anomalous contributions extend down to the anomalous threshold $\mu_\text{thr.}^\text{anom.}$, see Eqs.~(\ref{eq:threshold-anom-piK}) to~(\ref{eq:threshold-anom-KK}). We numerically verified that we obtain the same results as from the explicit calculation in Appendix~\ref{sec:alternative-planar-box-central}. Notice that we keep the isospin-dependent prefactor $\mathcal N^{\boxdiagram}$ general. For an intermediate octet baryon state, i.e., for the irreducible planar box diagram, we use $\mathcal N^{\boxdiagram}$ as defined in Eq.~(\ref{eq:planar-box-isospin}). If we encounter intermediate decuplet excitations, i.e., for the total planar box diagram, the appropriate usage of $\mathcal N^{\boxdiagramleftdec}$, $\mathcal N^{\boxdiagramrightdec}$, or $\mathcal N^{\boxdiagrambothdec}$ is implied, see Eqs.~(\ref{eq:planar-box-left-dec-isospin}),~(\ref{eq:planar-box-right-dec-isospin}), and~(\ref{eq:planar-box-both-dec-isospin}), respectively.
\section{Crossed box diagram}\label{sec:crossed-box}
To calculate the crossed box diagram, we split it into two factors, $V^{\crossedboxdiagram}_I=\mathcal N^{\crossedboxdiagram}\mathcal V^{\crossedboxdiagram}$, which are both computed following the formalism laid out in Ref.~\cite{ourFirstPaper}. First, the isospin-dependent prefactor $\mathcal N^{\crossedboxdiagram}$ is calculated in Sec.~\ref{sec:crossed-box-isospin}. The kinematic potential $\mathcal V^{\crossedboxdiagram}$ is then computed in Sec.~\ref{sec:crossed-box-kinematics}.
%%%%%%%%%%%%%%%%%%%%%%%%%%%%%%%%%%%%
%%%%%%%%%%%%%%%%%%%%%%%%%%%%%%%%%%%%
\subsection{Isospin-dependent part}\label{sec:crossed-box-isospin}

\begin{figure}
	\centering
	\begin{subfigure}{0.49\textwidth}
		\centering
		\begin{tikzpicture}
			\useasboundingbox (-0.6,-1.8) rectangle (2.6,1.8);
			\begin{feynman}
				\def \l{1.5cm}
				\def\o{2.cm}
				\def\u{0.6cm}
				\vertex at (1,0) (m);
				\vertex at (0,-\l) (ld) {$m$};
				\vertex at (0,0) (lm);
				\vertex at (0,\l) (lu) {$i$};
				\vertex at (0,\u) (lum);
				\vertex at (0,-\u) (ldm);
				\vertex at (\o,-\l) (rd) {$n$};
				\vertex at (\o,0) (rm);
				\vertex at (\o,\l) (ru) {$j$};
				\vertex at (\o,\u) (rum);
				\vertex at (\o,-\u) (rdm);
				\diagram* {
					(ld)--[fermion](ldm),
					(ldm)--[fermion,edge label=$b$](lum),
					(lum)--[fermion](lu),
					(rd)--[fermion](rdm),
					(rdm)--[fermion,edge label'=$c$](rum),
					(rum)--[fermion](ru),
					(lum)--[dashed,edge label=$p$](m),
					(m)--[dashed](rdm),
					(rum)--[dashed](m),
					(m)--[dashed,edge label=$q$](ldm),
				};
			\end{feynman}
		\end{tikzpicture}
		\caption{}
		\label{fig:crossed-box-isospin}
	\end{subfigure}
	\hfill
	\begin{subfigure}{0.49\textwidth}
		\centering
		\begin{tikzpicture}
			\useasboundingbox (-0.6,-1.8) rectangle (2.6,1.8);
			\begin{feynman}
				\def \l{1.5cm}
				\def\o{2.cm}
				\def\u{0.6cm}
				\vertex at (1,0) (m);
				\vertex at (0,-\l) (ld);
				\vertex at (0,0) (lm);
				\vertex at (0,\l) (lu) ;
				\vertex at (0,\u) (lum);
				\vertex at (0,-\u) (ldm);
				\vertex at (\o,-\l) (rd) ;
				\vertex at (\o,0) (rm);
				\vertex at (\o,\l) (ru) ;
				\vertex at (\o,\u) (rum);
				\vertex at (\o,-\u) (rdm);
				\diagram* {
					(ld)--[fermion](ldm),
					(ldm)--[fermion,momentum=$k_1$](lum),
					(lum)--[fermion](lu),
					(rd)--[fermion](rdm),
					(rdm)--[fermion,momentum'=$\bar k_2$](rum),
					(rum)--[fermion](ru),
					(lum)--[dashed,momentum=$l_2$](m),
					(m)--[dashed](rdm),
					(rum)--[dashed](m),
					(ldm)--[dashed,momentum'=$l_1$](m),
				};
			\end{feynman}
		\end{tikzpicture}
		\caption{}
		\label{fig:crossed-box-kinematics}
	\end{subfigure}
	\caption{Crossed box diagram. (a) Notation for the isospin-dependent part: in Cartesian fields $\psi_m\psi_n\rightarrow\psi_i\psi_j$ with exchanged mesons $\phi_p$ and $\phi_q$, and intermediate baryons $\psi_b$ and $\psi_c$. (b) Notation for the kinematic potential: the exchanged mesons have momenta $l_1$ and $l_2$, while the intermediate baryons have momenta $k_1$ and $\bar k_2$.}
	\label{fig:crossed-box}
\end{figure}
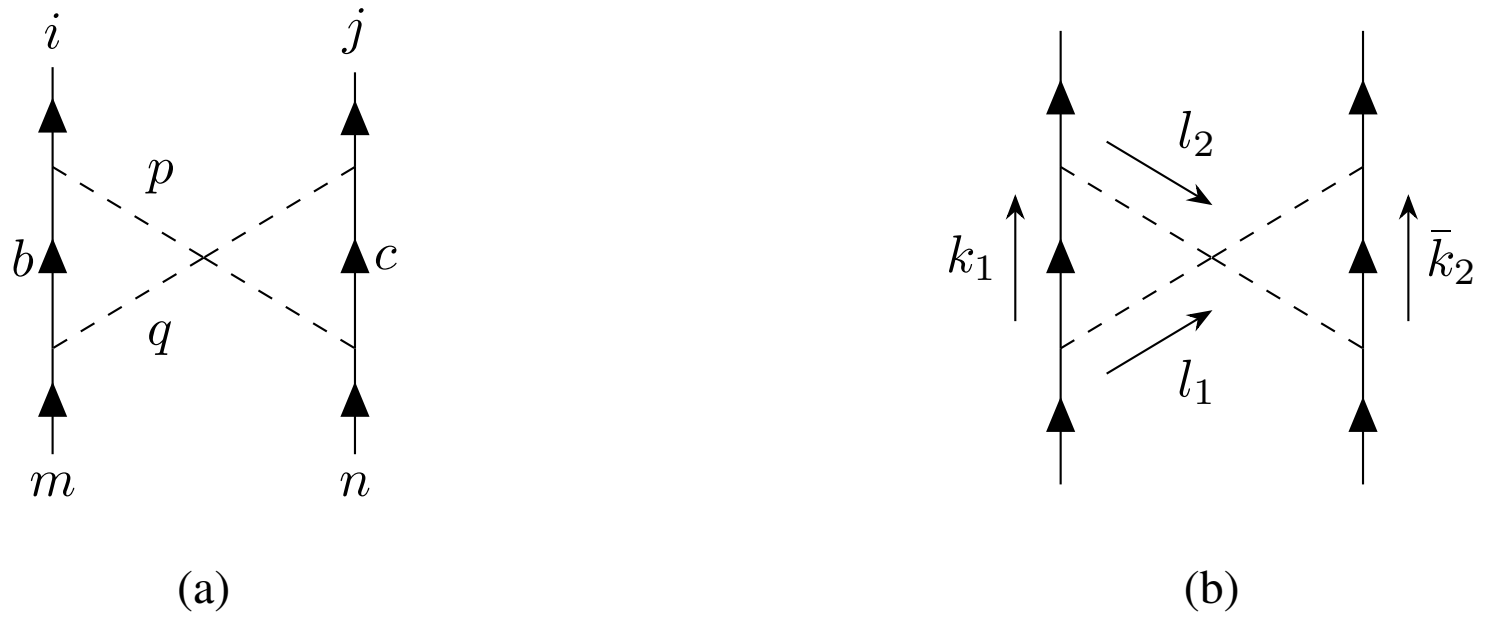

The isospin structure of the crossed box diagram \crossedboxdiagram in terms of external Cartesian baryon fields $\psi_i$ (see also Fig.~\ref{fig:crossed-box-isospin}) is
\begin{equation}
	\mathcal M^{\crossedboxdiagram}[i,j;m,n]\coloneqq\sum_{p,q,b,c}^{'}H_1[p,b,i]H_1[q,c,j]H_1[q,m,b]H_1[p,n,c]\,.
\end{equation}
The $'$ symbol indicates that we pick out the relevant $p$, $q$, $b$, and $c$ for the process considered. Recall that, for the meson indices $p$ and $q$, we use $p,q= \{1,2,3 \}$ for a pion, $p,q= \{ 4,5,6,7\}$ for a kaon, and $p,q=8$ for an eta meson. Similarly, $b,c=\{ 1,2,3\}$ for an intermediate $\Sigma$ baryon, $b,c=8$ for an intermediate $\Lambda$ baryon, and $b,c=\{4,5,6,7\} $ for both intermediate nucleon and cascade states.
\begin{table}
	\centering
	\caption{Isospin factors $\mathcal I^{\crossedboxdiagram}(I)$ for the two-meson exchange crossed box diagrams. $B_1^I$ ($B_2^I$) denotes the intermediate octet baryon at the left (right) baryon leg. Further, the order of the exchanged mesons matters: the first meson $P_1$ corresponds to the lower meson at the left baryon leg depicted in Fig.~\ref{fig:crossed-box} (with Cartesian label $q$ and four-momentum $l_1^\mu$), while the second meson $P_2$ refers to the upper one (with Cartesian label $p$ and four-momentum $l_2^\mu$).}\label{tab:isospin-factors-crossed-box}
	\setlength{\tabcolsep}{.4em}
	\resizebox{\textwidth}{!}{
		\begin{tabular}{@{\hspace{.2em}}c @{\extracolsep{\halffill}} c |cc @{\extracolsep{\halffill}} c |cc @{\extracolsep{\halffill}} c |cc @{\extracolsep{\halffill}} c |cc@{\hspace{.2em}}}
			\specialrule{1pt}{0pt}{0pt}
		\rule{0pt}{1.2em}channel&&\multirow{2}{*}{$B_1^IB_2^IP_1P_2$}&\multirow{2}{*}{$\mathcal I^{\crossedboxdiagram}(I)$}&&\multirow{2}{*}{$B_1^IB_2^IP_1P_2$}&\multirow{2}{*}{$\mathcal I^{\crossedboxdiagram}(I)$}&&\multirow{2}{*}{$B_1^IB_2^IP_1P_2$}&\multirow{2}{*}{$\mathcal I^{\crossedboxdiagram}(I)$}&&\multirow{2}{*}{$B_1^IB_2^IP_1P_2$}&\multirow{2}{*}{$\mathcal I^{\crossedboxdiagram}(I)$}\\
		(isospin)&&&&&&&&&&&&\rule[-0.5em]{0pt}{1.2em}\\\hline
		\rule{0pt}{1.2em}$NN\rightarrow NN$&&&&&&&&&&&&\\
		$(I=0)$&&$NN\pi\pi$&$-3$&&$NN\pi\eta$&$-3$&&$NN\eta\pi$&$-3$&&$NN\eta\eta$&$1$\\
		&&$\Sigma\Sigma KK$&3&&$\Sigma\Lambda KK$&$3$&&$\Lambda\Sigma KK$&3&&$\Lambda\Lambda KK$&$-1$\rule[-0.5em]{0pt}{1.2em}\\
		\rule{0pt}{1.2em}$(I=1)$&&$NN\pi\pi$&$5$&&$NN\pi\eta$&$1$&&$NN\eta\pi$&1&&$NN\eta\eta$&$1$\\
		&&$\Sigma\Sigma KK$&5&&$\Sigma\Lambda KK$&$1$&&$\Lambda\Sigma KK$&1&&$\Lambda\Lambda KK$&$1$\rule[-0.5em]{0pt}{1.2em}\\\hline
		\rule{0pt}{1.2em}$\Lambda N\rightarrow \Lambda N$&&&&&&&&&&&&\\
		$(I=1/2)$&&$\Sigma N\pi\pi$&3&&$\Lambda N\eta\eta$&1&&$\Xi\Sigma KK$&3&&$\Xi \Lambda KK$&1\\
		&&$\Sigma\Sigma \pi K$&3&&$\Lambda\Lambda \eta K$&1&&$NN K\pi$&3&&$NN K\eta$&1\rule[-0.5em]{0pt}{1.2em}\\\hline
		\rule{0pt}{1.2em}$\Lambda N\rightarrow \Sigma N$&&&&&&&&&&&&\\
		$(I=1/2)$&&$\Sigma N\pi\pi$&$-2\sqrt 3$&&$\Sigma N\pi\eta$&$-\sqrt 3$&&$\Lambda N\eta\pi$&$-\sqrt 3$&&$\Sigma\Sigma \pi K$&$2\sqrt 3$\\
		&&$\Lambda\Sigma \eta K$&$-\sqrt 3$&&$\Sigma\Lambda \pi K$&$-\sqrt 3$&&$\Xi\Sigma KK$&$-\sqrt 3$&&$\Xi \Lambda KK$&$\sqrt 3$\\
		&&$NN K\pi$&$\sqrt 3$&&$NN K\eta$&$-\sqrt 3$&&&&&&\rule[-0.5em]{0pt}{1.2em}\\\hline
		\rule{0pt}{1.2em}$\Sigma N\rightarrow \Lambda N$&&&&&&&&&&&&\\
		$(I=1/2)$&&$\Sigma N\pi\pi$&$-2\sqrt 3$&&$\Sigma N\eta\pi$&$-\sqrt 3$&&$\Lambda N\pi\eta$&$-\sqrt 3$&&$\Sigma\Sigma \pi K$&$2\sqrt 3$\\
		&&$\Sigma \Lambda\eta K$&$-\sqrt 3$&&$\Lambda\Sigma \pi K$&$-\sqrt 3$&&$\Xi\Sigma KK$&$-\sqrt 3$&&$\Xi \Lambda KK$&$\sqrt 3$\\
		&&$NN K\pi$&$\sqrt 3$&&$NN K\eta$&$-\sqrt 3$&&&&&&\rule[-0.5em]{0pt}{1.2em}\\\hline
		\rule{0pt}{1.2em}$\Sigma N\rightarrow \Sigma N$&&&&&&&&&&&&\\
		$(I=1/2)$&&$\Sigma N \pi\pi$&0&&$\Lambda N\pi\pi$&$-1$&&$\Sigma N\eta\eta$&1&&$\Sigma N\eta\pi$&$-2$\\
		&&$\Sigma N\pi\eta$&$-2$&&$\Xi\Sigma KK$&5&&$\Xi \Lambda KK$&$-1$&&$\Sigma\Sigma \pi K$&0\\
		&&$\Sigma\Sigma \eta K$&$-1$&&$\Sigma\Lambda \pi K$&2&&$\Lambda\Sigma \pi K$&2&&$\Lambda\Lambda \pi K$&1\\
		&&$NN K\pi$&5&&$NN K\eta$&$-1$&&&&&&\rule[-0.5em]{0pt}{1.2em}\\
		\rule{0pt}{1.2em}$(I=3/2)$&&$\Sigma N \pi\pi$&3&&$\Lambda N\pi\pi$&$2$&&$\Sigma N\eta\eta$&1&&$\Sigma N\eta\pi$&$1$\\
		&&$\Sigma N\pi\eta$&$1$&&$\Xi\Sigma KK$&2&&$\Xi \Lambda KK$&$2$&&$\Sigma\Sigma \pi K$&3\\
		&&$\Sigma\Sigma \eta K$&$2$&&$\Sigma\Lambda \pi K$&$-1$&&$\Lambda\Sigma \pi K$&$-1$&&$\Lambda\Lambda \pi K$&1\\
		&&$NN K\pi$&2&&$NN K\eta$&$2$&&&&&&\rule[-0.5em]{0pt}{1.2em}\\
		\specialrule{1pt}{0pt}{0pt}
		\end{tabular}}
\end{table}

The potential of the process $B_1B_2\rightarrow B_1'B_2'$ for the crossed box diagram \crossedboxdiagram then reads
\begin{align}
	V^{\crossedboxdiagram}(B_1B_2\rightarrow B_1'B_2')&=\langle B_1'\vert i\rangle\langle B_2'\vert j\rangle\langle m\vert B_1\rangle\langle n\vert B_2\rangle\nonumber\\
	&\hspace{.5cm}\times\sum_{p,q,b,c}^{'}H_1[p,b,i]H_1[q,c,j]H_1[q,m,b]H_1[p,n,c]\mathcal V^{\crossedboxdiagram}\,.\label{eq:V-crossed-box-def-1}
\end{align}
After comparing this to the potential in the more convenient isospin basis,
\begin{align}
	V^{\crossedboxdiagram}(B_1B_2\rightarrow B_1'B_2')&=(-)^{\#(\Sigma^+)}\sum_{I}C^{B_1B_2B_1'B_2'}(I)\mathcal N^{\crossedboxdiagram}\mathcal V^{\crossedboxdiagram}\,,
\end{align}
we find the isospin-dependent prefactors as
\begin{align}
	\mathcal N^{\crossedboxdiagram}&=\mathcal I^{\crossedboxdiagram}(I)f_{B_1B_1^IP_1}f_{B_2B_2^IP_2}f_{B_1^IB_1'P_2}f_{B_2^IB_2'P_1}\,,\label{eq:crossed-box-isospin}
\end{align}
where the isospin factors $\mathcal I^{\crossedboxdiagram}(I)$ can be found in Tab.~\ref{tab:isospin-factors-crossed-box}. They are equivalent to the ones in Ref.~\cite{Haidenbauer:2013oca}. We further verified that the $\mathcal N^{\crossedboxdiagram}$ fulfill the SU(3) symmetry relations discussed in Ref.~\cite{ourFirstPaper}.

Next, we investigate the case of intermediate decuplet baryon(s). The isospin-dependent amplitudes for external Cartesian baryon fields $\psi_i$ are
\begin{align}
	\mathcal M^{\crossedboxleftdec}[i,j;m,n]&\coloneqq\sum_{p,q,b,c}^{'}H_\text{in}^\text{dec}[p,b,i]H_1[q,c,j]H_\text{out}^\text{dec}[q,m,b]H_1[p,n,c]\,,\\
	\mathcal M^{\crossedboxrightdec}[i,j;m,n]&\coloneqq\sum_{p,q,b,c}^{'}H_1[p,b,i]H_\text{in}^\text{dec}[q,c,j]H_1[q,m,b]H_\text{out}^\text{dec}[p,n,c]\,,\\
	\mathcal M^{\crossedboxbothdec}[i,j;m,n]&\coloneqq\sum_{p,q,b,c}^{'}H_\text{in}^\text{dec}[p,b,i]H_\text{in}^\text{dec}[q,c,j]H_\text{out}^\text{dec}[q,m,b]H_\text{out}^\text{dec}[p,n,c]\,,
\end{align}
which leads to the isospin-dependent prefactors
\begin{align}
	\mathcal N^{\crossedboxleftdec}&=\mathcal C\, \mathcal I^{\crossedboxleftdec}(I) f_{B_2B_2^IP_2}f_{B_2^IB_2'P_1}\left(\frac{h_A}{2f_0}\right)^2\,,\label{eq:crossed-box-left-dec-isospin}\\
	\mathcal N^{\crossedboxrightdec}&=\mathcal C\, \mathcal I^{\crossedboxrightdec}(I) f_{B_1B_1^IP_1}f_{B_1^IB_1'P_2}\left(\frac{h_A}{2f_0}\right)^2\,,\label{eq:crossed-box-right-dec-isospin}\\
	\mathcal N^{\crossedboxbothdec}&=\mathcal C^2\, \mathcal I^{\crossedboxbothdec}(I) \left(\frac{h_A}{2f_0}\right)^4\,.\label{eq:crossed-box-both-dec-isospin}
\end{align}
The resulting isospin factors can be found in Tabs.~\ref{tab:isospin-factors-crossed-box-1dec} and \ref{tab:isospin-factors-crossed-box-2dec}. Further, the factor of $\mathcal C$ takes the spin-3/2 nature of the intermediate decuplet baryons into account. Unlike the product of two spin-1/2 matrices at one baryon leg with an intermediate octet baryon ($\sigma^i\sigma^j=\delta^{ij}+i\epsilon^{ijk}\sigma^k$), we encounter $\mathcal S^i\mathcal S^{j\dagger}=(2\delta^{ij}-i\epsilon^{ijk}\sigma^k)/3$ in the case of an intermediate spin-3/2 baryon. Thus, we obtain different values of $\mathcal C$ for the central ($C$), tensor ($T$), and spin-spin ($S$) potentials,
\begin{equation}
	\mathcal C_C=\frac 23\,, \qquad \qquad\mathcal C_{T}=\mathcal C_S=-\frac 13\,.
\end{equation}
The inclusion of the factors of $\mathcal C$ allows us to compute the kinematic potential with intermediate decuplet excitations (\crossedboxleftdec, \crossedboxrightdec, and \crossedboxbothdec) with the same formulas as with only intermediate octet baryons (\crossedboxdiagram), while taking the correct decuplet masses into account.

\begin{table}
	\centering
	\caption{Isospin factors $\mathcal I^{\crossedboxleftdec}(I)$ and $\mathcal I^{\crossedboxrightdec}(I)$ for the two-meson exchange crossed box diagrams with one intermediate decuplet baryon. $B_1^I$ ($B_2^I$) denotes the intermediate octet baryon at the left (right) baryon leg, while the intermediate decuplet baryon at the left (right) baryon leg is denoted as $T_1^I$ ($T_2^I$). Further, the order of the exchanged mesons matters: the first meson $P_1$ corresponds to the lower meson at the left baryon leg depicted in Fig.~\ref{fig:crossed-box} (with Cartesian label $q$ and four-momentum $l_1^\mu$), while the second meson $P_2$ refers to the upper one (with Cartesian label $p$ and four-momentum $l_2^\mu$).}\label{tab:isospin-factors-crossed-box-1dec}
		\setlength{\tabcolsep}{.4em}
		\resizebox{\textwidth}{!}{
			\begin{tabular}{@{\hspace{.2em}}c @{\extracolsep{\halffill}} c |cc @{\extracolsep{\halffill}} c |cc @{\extracolsep{\halffill}} c |cc @{\extracolsep{\halffill}} c |cc@{\hspace{.2em}}}
				\specialrule{1pt}{0pt}{0pt}
			\rule{0pt}{1.2em}channel&&\multirow{2}{*}{$B_1^IT_2^IP_1P_2$}&\multirow{2}{*}{$\mathcal I^{\crossedboxrightdec}(I)$}&&\multirow{2}{*}{$B_1^IT_2^IP_1P_2$}&\multirow{2}{*}{$\mathcal I^{\crossedboxrightdec}(I)$}&&\multirow{2}{*}{$T_1^IB_2^IP_1P_2$}&\multirow{2}{*}{$\mathcal I^{\crossedboxleftdec}(I)$}&&\multirow{2}{*}{$T_1^IB_2^IP_1P_2$}&\multirow{2}{*}{$\mathcal I^{\crossedboxleftdec}(I)$}\\
			(isospin)&&&&&&&&&&&&\rule[-0.5em]{0pt}{1.2em}\\\hline
			\rule{0pt}{1.2em}$NN\rightarrow NN$&&&&&&&&&&&&\\
			$(I=0)$&&$N\Delta\pi\pi$&4&&&&&$\Delta N\pi\pi$&4&&&\\
			&&$\Sigma\Sigma^* KK$&$1/2$&&$\Lambda\Sigma^* KK$&$1/2$&&$\Sigma^*\Sigma KK$&$1/2$&&$\Sigma^*\Lambda KK$&$1/2$\rule[-0.5em]{0pt}{1.2em}\\
			\rule{0pt}{1.2em}$(I=1)$&&$N\Delta \pi\pi$&$4/3$&&&&&$\Delta N\pi\pi$&$4/3$&&&\\
			&&$\Sigma\Sigma^* KK$&$5/6$&&$\Lambda\Sigma^* KK$&$1/6$&&$\Sigma^*\Sigma KK$&$5/6$&&$\Sigma^*\Lambda KK$&$1/6$\rule[-0.5em]{0pt}{1.2em}\\\hline
			\rule{0pt}{1.2em}$\Lambda N\rightarrow \Lambda N$&&&&&&&&&&&&\\
			$(I=1/2)$&&$\Sigma\Delta\pi\pi$&2&&$\Xi\Sigma^* KK$&$1/2$&&$\Sigma^*N\pi\pi$&$3/2$&&$\Xi^*\Sigma KK$&$3/2$\\
			&&$\Sigma\Sigma^* \pi K$&$-\sqrt 3/2$&&&&&$\Xi^*\Lambda KK$&$1/2$&&$\Sigma^*\Sigma \pi K$&$-\sqrt 3/2$\rule[-0.5em]{0pt}{1.2em}\\\hline
			\rule{0pt}{1.2em}$\Lambda N\rightarrow \Sigma N$&&&&&&&&&&&&\\
			$(I=1/2)$&&$\Sigma\Delta\pi\pi$&$2/\sqrt 3$&&$\Xi\Sigma^* KK$&$-1/2\sqrt 3$&&$\Sigma^*N\pi\pi$&$1$&&$\Sigma^*N\pi\eta$&$\sqrt 3/2$\\
			&&$\Sigma\Sigma^* \pi K$&$1/\sqrt 3$&&$\Lambda\Sigma^*\eta K$&$-1/2$&&$\Xi^*\Sigma KK$&$-1/2$&&$\Xi^*\Lambda KK$&$1/2$\\
			&&$N\Delta K\pi$&$4/\sqrt 3$&&&&&$\Sigma^*\Sigma \pi K$&$-1$&&$\Sigma^*\Lambda \pi K$&$1/2$\rule[-0.5em]{0pt}{1.2em}\\\hline
			\rule{0pt}{1.2em}$\Sigma N\rightarrow \Lambda N$&&&&&&&&&&&&\\
			$(I=1/2)$&&$\Sigma\Delta\pi\pi$&$2/\sqrt 3$&&$\Xi\Sigma^* KK$&$-1/2\sqrt 3$&&$\Sigma^*N\pi\pi$&$1$&&$\Sigma^*N\eta\pi$&$\sqrt 3/2$\\
			&&$\Sigma\Sigma^* \pi K$&$-1$&&$\Lambda\Sigma^* \pi K$&$1/2$&&$\Xi^*\Sigma KK$&$-1/2$&&$\Xi^*\Lambda KK$&$1/2$\\
			&&&&&&&&$\Sigma^*\Sigma \pi K$&$1/\sqrt 3$&&$\Sigma^*\Lambda \eta K$&$-1/2$\\
			&&&&&&&&$\Delta N K\pi$&$4/\sqrt 3$&&&\rule[-0.5em]{0pt}{1.2em}\\\hline
			\rule{0pt}{1.2em}$\Sigma N\rightarrow \Sigma N$&&&&&&&&&&&&\\
			$(I=1/2)$&&$\Sigma\Delta\pi\pi$&$2$&&$\Lambda\Delta\pi\pi$&$4/3$&&$\Sigma^*N\pi\pi$&$0$&&$\Sigma^*N\eta\eta$&$1/2$\\
			&&&&&&&&$\Sigma^*N\eta\pi$&$-1/\sqrt 3$&&$\Sigma^*N\pi\eta$&$-1/\sqrt 3$\\
			&&$\Xi\Sigma^* KK$&$5/6$&&&&&$\Xi^*\Sigma KK$&$5/6$&&$\Xi^*\Lambda KK$&$-1/6$\\
			&&$\Sigma\Sigma^* \pi K$&$0$&&$\Sigma\Sigma^* \eta K$&$-1/2\sqrt 3$&&$\Sigma^*\Sigma \pi K$&$0$&&$\Sigma^*\Sigma \eta K$&$-1/2\sqrt 3$\\
			&&$\Lambda\Sigma^* \pi K$&$1/3$&&$N\Delta K\pi$&$-4/3$&&$\Sigma^*\Lambda \pi K$&$1/3$&&$\Delta N K\pi$&$-4/3$\rule[-0.5em]{0pt}{1.2em}\\
			\rule{0pt}{1.2em}$(I=3/2)$&&$\Sigma\Delta\pi\pi$&$1$&&$\Lambda\Delta\pi\pi$&$1/3$&&$\Sigma^*N\pi\pi$&$1/2$&&$\Sigma^*N\eta\eta$&$1/2$\\
			&&&&&&&&$\Sigma^*N\eta\pi$&$1/2\sqrt 3$&&$\Sigma^*N\pi\eta$&$1/2\sqrt 3$\\
			&&$\Xi\Sigma^* KK$&$1/3$&&&&&$\Xi^*\Sigma KK$&$1/3$&&$\Xi^*\Lambda KK$&$1/3$\\
			&&$\Sigma\Sigma^* \pi K$&$1/2$&&$\Sigma\Sigma^* \eta K$&$1/\sqrt 3$&&$\Sigma^*\Sigma \pi K$&$1/2$&&$\Sigma^*\Sigma \eta K$&$1/\sqrt 3$\\
			&&$\Lambda\Sigma^* \pi K$&$-1/6$&&$N\Delta K\pi$&$2/3$&&$\Sigma^*\Lambda \pi K$&$-1/6$&&$\Delta N K\pi$&$2/3$\rule[-0.5em]{0pt}{1.2em}\\
			\specialrule{1pt}{0pt}{0pt}
			\end{tabular}}
\end{table}
\begin{table}
	\centering
	\caption{Isospin factors $\mathcal I^{\crossedboxbothdec}(I)$ for the two-meson exchange crossed box diagrams with two intermediate decuplet baryons. $T_1^I$ ($T_2^I$) denotes the intermediate decuplet baryon at the left (right) baryon leg. Further, the order of the exchanged mesons matters: the first meson $P_1$ corresponds to the lower meson at the left baryon leg depicted in Fig.~\ref{fig:crossed-box} (with Cartesian label $q$ and four-momentum $l_1^\mu$), while the second meson $P_2$ refers to the upper one (with Cartesian label $p$ and four-momentum $l_2^\mu$).}\label{tab:isospin-factors-crossed-box-2dec}
\setlength{\tabcolsep}{.4em}
\resizebox{\textwidth}{!}{
	\begin{tabular}{@{\hspace{.2em}}c @{\extracolsep{\halffill}} c |cc @{\extracolsep{\halffill}} c |cc @{\extracolsep{\halffill}} c |cc @{\extracolsep{\halffill}} c |cc@{\hspace{.2em}}}
		\specialrule{1pt}{0pt}{0pt}
	\rule{0pt}{1.2em}channel&&\multirow{2}{*}{$T_1^IT_2^IP_1P_2$}&\multirow{2}{*}{$\mathcal I^{\crossedboxbothdec}(I)$}&&\multirow{2}{*}{$T_1^IT_2^IP_1P_2$}&\multirow{2}{*}{$\mathcal I^{\crossedboxbothdec}(I)$}&&\multirow{2}{*}{$T_1^IT_2^IP_1P_2$}&\multirow{2}{*}{$\mathcal I^{\crossedboxbothdec}(I)$}&&\multirow{2}{*}{$T_1^IT_2^IP_1P_2$}&\multirow{2}{*}{$\mathcal I^{\crossedboxbothdec}(I)$}\\
	(isospin)&&&&&&&&&&&&\rule[-0.5em]{0pt}{1.2em}\\\hline
	\rule{0pt}{1.2em}$NN\rightarrow NN$&&&&&&&&&&&&\\
	$(I=0)$&&$\Delta\Delta\pi\pi$&$2/3$&&$\Sigma^*\Sigma^*KK$&$1/12$&&&&&&\rule[-0.5em]{0pt}{1.2em}\\
	\rule{0pt}{1.2em}$(I=1)$&&$\Delta\Delta\pi\pi$&$14/9$&&$\Sigma^*\Sigma^*KK$&$5/36$&&&&&&\rule[-0.5em]{0pt}{1.2em}\\\hline
		\rule{0pt}{1.2em}$\Lambda N\rightarrow \Lambda N$&&&&&&&&&&&&\\
		$(I=1/2)$&&$\Sigma^*\Delta\pi\pi$&1&&$\Xi^*\Sigma^*KK$&$1/4$&&$\Sigma^*\Sigma^*\pi K$&$1/4$&&&\rule[-0.5em]{0pt}{1.2em}\\\hline
		\rule{0pt}{1.2em}$\Lambda N\rightarrow \Sigma N$&&&&&&&&&&&&\\
		$(I=1/2)$&&$\Sigma^*\Delta\pi\pi$&$-1/3$&&$\Xi^*\Sigma^*KK$&$-1/12$&&$\Sigma^*\Sigma^*\pi K$&$-1/6$&&&\rule[-0.5em]{0pt}{1.2em}\\\hline
		\rule{0pt}{1.2em}$\Sigma N\rightarrow \Lambda N$&&&&&&&&&&&&\\
		$(I=1/2)$&&$\Sigma^*\Delta\pi\pi$&$-1/3$&&$\Xi^*\Sigma^*KK$&$-1/12$&&$\Sigma^*\Sigma^*\pi K$&$-1/6$&&&\rule[-0.5em]{0pt}{1.2em}\\\hline
		\rule{0pt}{1.2em}$\Sigma N\rightarrow \Sigma N$&&&&&&&&&&&&\\
		$(I=1/2)$&&$\Sigma^*\Delta\pi\pi$&$1/3$&&$\Xi^*\Sigma^*KK$&$5/36$&&$\Sigma^*\Sigma^*\pi K$&0&&$\Sigma^*\Sigma^*\eta K$&$-1/12$\\
		&&$\Delta\Delta K\pi$&$-4/9$&&&&&&&&&\rule[-0.5em]{0pt}{1.2em}\\
		\rule{0pt}{1.2em}$(I=3/2)$&&$\Sigma^*\Delta\pi\pi$&$1/6$&&$\Xi^*\Sigma^*KK$&$1/18$&&$\Sigma^*\Sigma^*\pi K$&$1/12$&&$\Sigma^*\Sigma^*\eta K$&$1/6$\\
		&&$\Delta\Delta K\pi$&$11/9$&&&&&&&&&\rule[-0.5em]{0pt}{1.2em}\\
		\specialrule{1pt}{0pt}{0pt}
		\end{tabular}}
\end{table}

To the best of our knowledge, there are no published isospin factors for intermediate decuplet excitations in the general SU(3) case. We verified the SU(2) case by extracting the corresponding isospin factors from the $NN$ potential with intermediate $\Delta$'s~\cite{Kaiser:1998wa}. Furthermore, these SU(2) factors can be reproduced explicitly from the isospin structure. For the crossed box diagram \crossedboxdiagram with two intermediate nucleons, we find
\begin{equation}
	\tau_1^b\tau_1^a\tau_2^a\tau_2^b=3+2\boldsymbol{\tau_1}\cdot\boldsymbol{\tau_2}=\left\{\begin{array}{lr}-3\,,\qquad&\text{for }I=0\,,\\
		5\,,&\text{for }I=1\,.
	\end{array}\right.
\end{equation}
Likewise, for an intermediate $N\Delta$ or $\Delta N$ state, we obtain
\begin{equation}
	T_1^bT_1^{a\dagger}\tau_2^a\tau_2^b=2-\frac23\boldsymbol{\tau_1}\cdot\boldsymbol{\tau_2}=\left\{\begin{array}{lr}4\,,\qquad&\text{for }I=0\,,\\
		4/3\,,&\text{for }I=1\,, 	\end{array}\right.
\end{equation}
where we used $T^iT^{j\dagger}=(2\delta^{ij}-i\epsilon^{ijk}\tau^k)/3$ for the isospin-3/2-to-isospin-1/2 transition matrix $T$. In the case of an intermediate $\Delta\Delta$ state, the isospin structure reads
\begin{equation}
	T_1^bT_1^{a\dagger}T_2^aT_2^{b\dagger}=\frac{12}9+\frac29\boldsymbol{\tau_1}\cdot\boldsymbol{\tau_2}=\left\{\begin{array}{lr}2/3\,,\qquad&\text{for }I=0\,,\\
		14/9\,,&\text{for }I=1\,. 	\end{array}\right.
\end{equation}
All these results agree with the subset of SU(2) isospin factors in Tabs.~\ref{tab:isospin-factors-crossed-box},~\ref{tab:isospin-factors-crossed-box-1dec}, and~\ref{tab:isospin-factors-crossed-box-2dec}.

%%%%%%%%%%%%%%%%%%%%%%%%%%%%%%%%%%%%
%%%%%%%%%%%%%%%%%%%%%%%%%%%%%%%%%%%%
\subsection{Spectral functions}\label{sec:crossed-box-kinematics}

We compute the spectral functions of the crossed box diagram \crossedboxdiagram from the heavy-baryon version of the kinematic potential,
\begin{align}
	\mathcal V^{\crossedboxdiagram}&=i\int\frac{d^4l_1}{(2\pi)^4}\int\frac{d^4l_2}{(2\pi)^4}\frac{\bar u_v2S_{(1)}\cdot l_2P^+_v2S_{(1)}\cdot l_1u_v}{\delta_1-v\cdot l_1+i\epsilon}\frac{\bar u_v2S_{(2)}\cdot l_1P^+_v2S_{(2)}\cdot l_2u_v}{\delta_2+\delta m-v\cdot l_1+i\epsilon}\nonumber\\
	&\hspace{2cm}\times \frac{(2\pi)^4\delta^{(4)}(p_1-p_1'-l_1-l_2)}{\left[l_1^2-M_1^2+i\epsilon\right]\left[l_2^2-M_2^2+i\epsilon\right]}\,,
\end{align}
with
\begin{equation}
	\delta_1=m_1-m_{1I}\,,\qquad\qquad \delta_2=m_2-m_{2I}\,.
\end{equation}
The right-leg propagator follows from the intermediate baryon momentum $\bar k_2=p_2+l_2=p_2+(p_1-p_1')-l_1$ together with $v\cdot(p_1-p_1')=v_0\mu=\delta m$. In contrast to the planar box, it depends on $-v\cdot l_1$, like the left-leg propagator. We mark all quantities related to this propagator with a bar.

Fortunately, it is possible to reuse substantial parts of the planar box \boxdiagram calculation (Sec.~\ref{sec:planar-box-kinematics}) for the spectral functions of the crossed box diagram \crossedboxdiagram. First, we again effectively reduce the number of baryon propagators to one. For this, we make use of partial fraction decomposition
\begin{align}
	&\frac 1{(\delta_1-v\cdot l_1+i\epsilon)(\delta_2+\delta m-v\cdot l_1+i\epsilon)}\nonumber\\
	&\qquad=\frac 1{\delta_1-\delta_2-\delta m}\left(-\frac 1{\delta_1-v\cdot l_1+i\epsilon}+\frac 1{\delta_2+\delta m-v\cdot l_1+i\epsilon}\right)\,,
\end{align}
for $\delta_1-\delta_2-\delta m\neq0$ (denoted by $\crossedboxdiagram\,(\neq)$ in the remainder of this manuscript) and
\begin{equation}
	\frac 1{(\delta_1-v\cdot l_1+i\epsilon)(\delta_2+\delta m-v\cdot l_1+i\epsilon)}=-\frac\partial{\partial\delta_1}\frac 1{\delta_1-v\cdot l_1+i\epsilon}\,,
\end{equation}
for $\delta_1-\delta_2-\delta m=0$ (denoted by $\crossedboxdiagram\,(=)$). Notice that this case also follows when taking the limit $\delta_1\rightarrow\delta_2+\delta m$ of the case $\crossedboxdiagram\,(\neq)$.

Next, we examine the spin structure of the baryon legs. Following the steps from Sec.~\ref{sec:planar-box-kinematics}, the spin structures of the left and right baryon legs read
  \begin{align}
  	\bar u_v &2S_{(1)}\cdot l_2 P_v^+2S_{(1)}\cdot l_1 u_v\nonumber\\
  	&=\vert\mathbf l\vert^2(-1+x^2\mathbf v^2)-\omega_1\omega_2\mathbf v^2+ix\vert\mathbf l\vert (\omega_1-\omega_2)v_0\vert\mathbf v\vert+(\omega_1+\omega_2)(\mathbf l\times \boldsymbol{\sigma_1})\cdot\mathbf v\,,\\
  	\bar u_v &2S_{(2)}\cdot( -l_1) P_v^+2S_{(2)}\cdot (-l_2) u_v\nonumber\\
  	&=\vert\mathbf l\vert^2(-1+x^2\mathbf v^2)-\omega_1\omega_2\mathbf v^2+ix\vert\mathbf l\vert (\omega_1-\omega_2)v_0\vert\mathbf v\vert-(\omega_1+\omega_2)(\mathbf l\times \boldsymbol{\sigma_2})\cdot\mathbf v\,,
  \end{align}
  respectively. After multiplying both terms with each other and omitting vanishing terms (linear in $l_x$ and $l_y$), we obtain
  \begin{align}
  	S^{\crossedboxdiagram}(x)&=\left( \vert\mathbf l\vert^2(-1+x^2\vert\mathbf v\vert^2)-\omega_1\omega_2\mathbf v^2+ix\vert\mathbf l\vert (\omega_1-\omega_2)v_0\sqrt{1-v_0^2}\right)^2\nonumber\\
  	&\qquad-(\omega_1+\omega_2)^2(\mathbf l\times\boldsymbol{\sigma_1})\cdot\mathbf v\,(\mathbf l\times\boldsymbol{\sigma_2})\cdot\mathbf v\,.
  \end{align}
  Clearly, the central contribution of the spin structure is
  \begin{align}
  	S^{\crossedboxdiagram}_C(x)
  	&=\left( \vert\mathbf l\vert^2(-1+x^2\vert\mathbf v\vert^2)-\omega_1\omega_2\mathbf v^2+ix\vert\mathbf l\vert (\omega_1-\omega_2)v_0\sqrt{1-v_0^2}\right)^2=S^{\boxdiagram}_C(x)\,,
  \end{align}
  while the spin structure of the tensor contribution reads
  \begin{align}
  	S^{\crossedboxdiagram}_T(x)&=-\frac{\vert \mathbf l\vert^2(1-x^2)}2=-S^{\boxdiagram}_T(x)\,.
  \end{align}
The spin-spin potential is related to the tensor one via the familiar relation $\mathcal V_S=-\mathbf q^2\mathcal V_T$.

Following the same steps as outlined in Sec.~\ref{sec:planar-box-kinematics}, we obtain
\begin{align}
	\text{disc}\left(\mathcal V^{\crossedboxdiagram\,(=)}_X\right)&=\frac i{4\pi\mu\vert\mathbf v\vert^2w}\int_{-1}^1dx\,S^{\crossedboxdiagram}_X(x)\frac\partial{\partial b_1}\frac 1{b_1+ix}\,,\label{eq:disc-crossed-box-eq-start}\\
	\text{disc}\left(\mathcal V^{\crossedboxdiagram\,(\neq)}_X\right)&=\frac i{4\pi\mu\vert\mathbf v\vert^2w}\int_{-1}^1dx\,S^{\crossedboxdiagram}_X(x)\frac 1{b_1-b_{\bar 2}}\left(\frac 1{b_1+ix}-\frac 1{b_{\bar 2}+ix}\right)\,,\label{eq:disc-crossed-box-neq-start}
\end{align}
where $X$ represents either a central ($C$) or tensor ($T$) potential. Analogously to $b_1=2a_1/w=2(\delta_1-v_0\omega_1)/(\vert\mathbf v\vert w)$, we define $b_{\bar 2}=2a_{\bar 2}/w=2(\delta_2+\delta m-v_0\omega_1)/(\vert\mathbf v\vert w)$.
%%%%%%%%%%%%%%%%%%%%%%%%%%%%%%%%%%%%
%%%%%%%%%%%%%%%%%%%%%%%%%%%%%%%%%%%%
\subsubsection{Tensor and spin-spin contribution}\label{sec:crossed-box-tensor}\phantom{x}
\newline
\newline
For the tensor potential we use $S^{\crossedboxdiagram}_T(x)=-S^{\boxdiagram}_T(x)$. Then, the normal contribution for $\delta_1=\delta_2+\delta m$ reads
  \begin{align}
  	\text{disc}\left(\mathcal V^{\crossedboxdiagram\, (=)}_T\right)&=\frac i{4\pi\mu\vert\mathbf v\vert^2w}\int_{-1}^1dx\left(-S^{\boxdiagram}_T(x)\right)\frac\partial{\partial b_1}\frac 1{b_1+ix}\nonumber\\
  	&=\text{disc}\left(\mathcal V^{\boxdiagram\, \text{irr}}_T\right)\,.
\end{align}
In contrast to the irreducible planar box diagram \boxdiagram, where either $a1$ or $a2$ contributes, each with one on-shell intermediate nucleon, the two coinciding baryon propagators of $\crossedboxdiagram\,(=)$ produce a double pole at $x=ib_1$. Its residue yields a single anomalous contribution in which both intermediate nucleons are set on-shell with generalized Cutkosky cutting rules; we therefore call it doubly anomalous and denote it by $a1\bar 2$. It equals the limit $b_{\bar 2}\rightarrow b_1$ of the sum of the anomalous contributions $a1$ and $a\bar 2$ of $\crossedboxdiagram\,(\neq)$ given below, which explains the factor of 2 relative to $a1$ of the irreducible \boxdiagram. It exists only for $b_1>0$. Since the location of the complex-valued pole at $x=ib_1$, relative to the real axis, is here the same as for the anomalous contribution $a1$ of the irreducible \boxdiagram, we can simply reuse the results from Sec.~\ref{sec:planar-box-tensor}. The doubly anomalous contribution $a1\bar 2 $ follows as
\begin{align}
\text{disc}\left(\mathcal V^{\crossedboxdiagram\,(=)}_{T,\,a1\bar2}\right)&=\frac i{4\pi\mu\vert\mathbf v\vert^2w}\oint_{\gamma_1}dx\left(-S^{\boxdiagram}_T(x)\right)\frac\partial{\partial b_1}\frac 1{i(x-ib_1)}\nonumber\\
&=2\,\text{disc}\left(\mathcal V^{\boxdiagram\,\text{irr}}_{T,\,a1}\right)\,.
\end{align}

Likewise, we obtain the results for $\delta_1\neq\delta_2+\delta m$. Then, the normal contribution reads
\begin{align}
	\text{disc}\left(\mathcal V^{\crossedboxdiagram\, (\neq)}_T\right)	&=\frac i{4\pi\mu\vert\mathbf v\vert^2w}\int_{-1}^1 dx\left(-S^{\boxdiagram}_T(x)\right)\frac{1}{b_1-b_{\bar 2}}\left(\frac {1}{b_1+ix}-\frac {1}{b_{\bar2}+ix}\right)\nonumber\\
  	&=	\left.\text{disc}\left(\mathcal V^{\boxdiagram\, \text{tot}}_T\right)\right\vert_{\delta_2\rightarrow-\delta_2-\delta m}\,,
  \end{align}
where the replacement rule $\delta_2\rightarrow-\delta_2-\delta m$ further implies $b_2\rightarrow b_{\bar 2}$ and $a_2\rightarrow a_{\bar 2}$. The corresponding anomalous contribution $a1$ has the same analytic structure as $a1$ of the total \boxdiagram, i.e., the complex-valued pole at $x=ib_1$ is located in the upper half plane (for $\mu>M_1+M_2$) if an anomalous contribution exists, i.e., for $b_1>0$ (intermediate nucleon at the left baryon leg adjacent to an incoming hyperon). Then
\begin{align}
	\text{disc}\left(\mathcal V^{\crossedboxdiagram\, (\neq)}_{T,\, a1}\right)&=\frac i{4\pi\mu\vert\mathbf v\vert^2w}\oint_{\gamma_1}dx\left(-S^{\boxdiagram}_T(x)\right)\frac{1}{b_1-b_{\bar 2}}\frac 1{i(x-ib_1)}\nonumber\\
	&=\left.\text{disc}\left(\mathcal V^{\boxdiagram\, \text{tot}}_{T,\, a1}\right)\right\vert_{\delta_2\rightarrow-\delta_2-\delta m}\,.
\end{align}
For the anomalous contribution $a\bar 2$, which exists for $b_{\bar 2}>0$ (for $\mu>M_1+M_2$), i.e., for an intermediate nucleon at the right baryon leg adjacent to an outgoing hyperon, the pole at $x=ib_{\bar 2}$ is located in the upper half plane, unlike the pole $x=ib_2$ for the total \boxdiagram. Thus, the anomalous contribution $a\bar 2$ is obtained by integrating along a clockwise contour $\gamma_{\bar 2}$ around the pole at $x=ib_{\bar 2}$, which results in a different overall sign compared to the anomalous contribution $a2$ of the total \boxdiagram. We obtain
\begin{align}
	\text{disc}\left(\mathcal V^{\crossedboxdiagram\, (\neq)}_{T,\, a\bar2}\right)&=\frac i{4\pi\mu\vert\mathbf v\vert^2w}\oint_{\gamma_{\bar2}}dx\left(-S^{\boxdiagram}_T(x)\right)\frac{1}{b_1-b_{\bar 2}}\frac {-1}{i(x-ib_{\bar2})}\nonumber\\
	&=-\left.\text{disc}\left(\mathcal V^{\boxdiagram\, \text{tot}}_{T,\, a2}\right)\right\vert_{\delta_2\rightarrow-\delta_2-\delta m}\,.
\end{align}

Again, the spectral functions follow directly from the discontinuities. Using the results of the tensor contribution to the planar box diagram in Sec.~\ref{sec:planar-box-tensor}, we obtain
\begin{align}
	\rho_T^{\crossedboxdiagram\,(=)}&=\frac{\mathcal N^{\crossedboxdiagram}}{16\pi}\frac w{\mu\vert\mathbf v\vert^2}\left(1-b_1\arctan\left(\frac 1{b_1}\right)\right)\,,\label{eq:crossed-box-eq-spectral-function-T}\\
	\rho_{T,\,a1\bar 2}^{\crossedboxdiagram\,(=)}&=\frac{\mathcal N^{\crossedboxdiagram}}{16\pi}2\pi\frac{a_1}{\mu\vert\mathbf v\vert^2}\,,\label{eq:crossed-box-eq-spectral-function-Ta12}\\
	\rho_T^{\crossedboxdiagram\,(\neq)}&=\frac{\mathcal N^{\crossedboxdiagram}}{16\pi}\left(\frac w{2\mu\vert\mathbf v\vert^2}-\frac{4a_1^2+ w^2}{4\mu\vert\mathbf v\vert(\delta_1-\delta_2-\delta m)}\arctan\left(\frac 1{b_1}\right)\right.\nonumber\\
	&\hspace{1cm}\left.+\frac{4a_{\bar 2}^2+ w^2}{4\mu\vert\mathbf v\vert(\delta_1-\delta_2-\delta m)}\arctan\left(\frac 1{b_{\bar 2}}\right)\right)\,,\label{eq:crossed-box-neq-spectral-function-T}\\
	\rho_{T,\,a1}^{\crossedboxdiagram\,(\neq)}&=\frac{\mathcal N^{\crossedboxdiagram}}{16\pi}\pi \frac{w^2+4a_1^2}{4\mu\vert\mathbf v\vert(\delta_1-\delta_2-\delta m)}\,,\label{eq:crossed-box-neq-spectral-function-Ta1}\\
	\rho_{T,\,a\bar 2}^{\crossedboxdiagram\,(\neq)}&=\frac{\mathcal N^{\crossedboxdiagram}}{16\pi}(-\pi) \frac{w^2+4a_{\bar 2}^2}{4\mu\vert\mathbf v\vert(\delta_1-\delta_2-\delta m)}\,,\label{eq:crossed-box-neq-spectral-function-Ta2}
\end{align}
with the baryon mass splitting $\delta_{1,2}=m_{1,2}-m_{1I,2I}$. Further, $b_{1,\bar2}=2a_{1,\bar2}/w$ with $a_{1}=(\delta_{1}-v_0\omega_1)/\vert\mathbf v\vert $, $a_{\bar 2}=(\delta_2+\delta m-v_0\omega_1)/\vert\mathbf v\vert$, $w=\sqrt{(\mu^2-(M_1+M_2)^2)(\mu^2-(M_1-M_2)^2)/\mu^2}$, $\omega_i=\sqrt{M_i^2+w^2/4}$, $v^\mu=(v_0,\mathbf v)$, $v_0=\delta m/\mu$, and $\vert\mathbf v\vert=\sqrt{1-v_0^2}$. The anomalous spectral functions $\rho_{T,\,a1\bar2}^{\crossedboxdiagram\,(=)}$ and $\rho_{T,\,a1}^{\crossedboxdiagram\,(\neq)}$ only contribute for $b_1>0$, while $\rho_{T,\,a\bar2}^{\crossedboxdiagram\,(\neq)}$ only contributes for $b_{\bar2}>0$ (all for $\mu>M_1+M_2$). Below the normal threshold, the anomalous contributions extend down to the anomalous threshold $\mu_\text{thr.}^\text{anom.}$. We numerically verified that these results agree with the ones from the explicit calculation in Appendix~\ref{sec:alternative-crossed-box-tensor}. Notice that we keep the isospin-dependent prefactor $\mathcal N^{\crossedboxdiagram}$ general. For only intermediate octet baryons, we use $\mathcal N^{\crossedboxdiagram}$ as defined in Eq.~(\ref{eq:crossed-box-isospin}). If intermediate decuplet excitations occur, the appropriate usage of $\mathcal N^{\crossedboxleftdec}$, $\mathcal N^{\crossedboxrightdec}$, or $\mathcal N^{\crossedboxbothdec}$ is implied, see Eqs.~(\ref{eq:crossed-box-left-dec-isospin}),~(\ref{eq:crossed-box-right-dec-isospin}), and~(\ref{eq:crossed-box-both-dec-isospin}), respectively.

%%%%%%%%%%%%%%%%%%%%%%%%%%%%%%%%%%%%
%%%%%%%%%%%%%%%%%%%%%%%%%%%%%%%%%%%%
\subsubsection{Central contribution}\label{sec:crossed-box-central}\phantom{x}
\newline
\newline
The central contribution to the crossed box diagram can be computed analogously to the tensor contribution in Sec.~\ref{sec:crossed-box-tensor}. Since $S_C^{\crossedboxdiagram}(x)=S_C^{\boxdiagram}(x)$, while $S_T^{\crossedboxdiagram}(x)=-S_T^{\boxdiagram}(x)$, the relations to the planar box acquire an additional minus sign compared to the ones of the tensor contribution. We obtain the discontinuities
\begin{align}
	\text{disc}\left(\mathcal V^{\crossedboxdiagram\, (=)}_C\right)&=-	\text{disc}\left(\mathcal V^{\boxdiagram\, \text{irr}}_C\right)\,,\nonumber\\
	\text{disc}\left(\mathcal V^{\crossedboxdiagram\, (=)}_{C,\,a1\bar2}\right)&=-2\,	\text{disc}\left(\mathcal V^{\boxdiagram\, \text{irr}}_{C,\,a1}\right)\,,\nonumber\\
	\text{disc}\left(\mathcal V^{\crossedboxdiagram\, (\neq)}_C\right)&=-\left.	\text{disc}\left(\mathcal V^{\boxdiagram\, \text{tot}}_C\right)\right\vert_{\delta_2\rightarrow-\delta_2-\delta m}\,,\nonumber\\
	\text{disc}\left(\mathcal V^{\crossedboxdiagram\, (\neq)}_{C,\,a1}\right)&=-\left.	\text{disc}\left(\mathcal V^{\boxdiagram\, \text{tot}}_{C,\,a1}\right)\right\vert_{\delta_2\rightarrow-\delta_2-\delta m}\,,\nonumber\\
	\text{disc}\left(\mathcal V^{\crossedboxdiagram\, (\neq)}_{C,\,a\bar2}\right)&=\left.	\text{disc}\left(\mathcal V^{\boxdiagram\, \text{tot}}_{C,\,a2}\right)\right\vert_{\delta_2\rightarrow-\delta_2-\delta m}\,.
\end{align}

Consequently, the spectral functions for the central contribution of the crossed box diagram read
\begin{align}
	\rho_C^{\crossedboxdiagram\,(=)}&=\frac{\mathcal N^{\crossedboxdiagram}}{16\pi}\frac {4}{ w^2\mu\vert\mathbf v\vert^3}\left(4\alpha_2+\frac 83\alpha_4-8\alpha_4 b_1^2-6\tilde \alpha_4 b_1\right.\nonumber\\
	&\hspace{3cm}\left.-2\frac{\alpha_0+\alpha_2+\alpha_4-(\tilde\alpha_2+\tilde\alpha_4)b_1}{1+b_1^2}\right.\nonumber\\
	&\hspace{3cm}\left.-2\left(2\alpha_2b_1+\tilde\alpha_2-4\alpha_4b_1^3-3\tilde\alpha_4 b_1^2\right)\arctan\left(\frac 1{b_1}\right)\right)\,,\label{eq:crossed-box-eq-spectral-function-C}\\
	\rho_{C,\,a1\bar 2}^{\crossedboxdiagram\,(=)}&=\frac{\mathcal N^{\crossedboxdiagram}}{16\pi}\frac{-4\pi}{\mu\vert\mathbf v\vert}\left(2\delta_1-\delta m\right)\left(\frac{w^2}4+a_1^2\vert\mathbf v\vert^2+\omega_1\omega_2\vert\mathbf v\vert^2 +a_1(\omega_1-\omega_2)v_0\vert\mathbf v\vert\right)\,,\label{eq:crossed-box-eq-spectral-function-Ca12}\\
	\rho_C^{\crossedboxdiagram\,(\neq)}&=-\frac{\mathcal N^{\crossedboxdiagram}}{16\pi } \left(-\frac{8}{w^2\mu\vert\mathbf v\vert^3}\left(\alpha_2+\alpha_4\left(\frac{1}3-b_1^2-b_1b_{\bar 2}-b_{\bar 2}^2\right)-\tilde\alpha_4(b_1+b_{\bar 2})\right)\right.\nonumber\\
	&\hspace{1cm} -4\frac{\alpha_0-\alpha_2b_1^2-\tilde\alpha_2b_1+\alpha_4b_1^4+\tilde\alpha_4b_1^3}{w\mu \vert\mathbf v\vert^2(\delta_1-\delta_2-\delta m)}\arctan\left(\frac 1{b_1}\right)\nonumber\\
	&\hspace{1cm}\left. + 4\frac{\alpha_0-\alpha_2b_{\bar 2}^2-\tilde\alpha_2b_{\bar 2}+\alpha_4b_{\bar 2}^4+\tilde\alpha_4b_{\bar 2}^3}{w\mu \vert\mathbf v\vert^2(\delta_1-\delta_2-\delta m)}\arctan\left(\frac 1{b_{\bar 2}}\right)\right)\,,\label{eq:crossed-box-neq-spectral-function-C}\\
	\rho_{C,\,a1}^{\crossedboxdiagram\,(\neq)}&=-\frac{\mathcal N^{\crossedboxdiagram}}{16\pi}\frac{2\pi}{(\delta_1-\delta_2-\delta m)\mu\vert\mathbf v\vert}\nonumber\\
	&\hspace{1cm}\times\left(\frac{w^2}4+a_1^2\vert\mathbf v\vert^2+\omega_1\omega_2\vert\mathbf v\vert^2 +a_1(\omega_1-\omega_2)v_0\vert\mathbf v\vert\right)^2\,,\label{eq:crossed-box-neq-spectral-function-Ca1}\\
	\rho_{C,\,a\bar 2}^{\crossedboxdiagram\,(\neq)}&=\frac{\mathcal N^{\crossedboxdiagram}}{16\pi}\frac{2\pi}{(\delta_1-\delta_2-\delta m)\mu\vert\mathbf v\vert}\nonumber\\
	&\hspace{1cm}\times\left(\frac{w^2}4+a_{\bar 2}^2\vert\mathbf v\vert^2+\omega_1\omega_2\vert\mathbf v\vert^2 +a_{\bar 2}(\omega_1-\omega_2)v_0\vert\mathbf v\vert\right)^2\,,\label{eq:crossed-box-neq-spectral-function-Ca2}
\end{align}
where $b_{\bar 2}=2a_{\bar 2}/w=2(\delta_2+\delta m-v_0\omega_1)/(\vert\mathbf v\vert w)$ and all other needed variables can be found in Eqs.~(\ref{eq:start-variables}) to~(\ref{eq:end-variables}). As for the tensor contribution, $\rho_{C,\,a1\bar2}^{\crossedboxdiagram\,(=)}$ and $\rho_{C,\,a1}^{\crossedboxdiagram\,(\neq)}$ only contribute for $b_1>0$, while $\rho_{C,\,a\bar2}^{\crossedboxdiagram\,(\neq)}$ only contributes for $b_{\bar2}>0$ (all for $\mu>M_1+M_2$). Below the normal threshold, the anomalous contributions extend down to the anomalous threshold $\mu_\text{thr.}^\text{anom.}$. Again, we numerically verified that these results agree with the ones from the explicit calculation in Appendix~\ref{sec:alternative-crossed-box-central}. Notice that we keep the isospin-dependent prefactor $\mathcal N^{\crossedboxdiagram}$ general. For only intermediate octet baryons, we use $\mathcal N^{\crossedboxdiagram}$ as defined in Eq.~(\ref{eq:crossed-box-isospin}). If intermediate decuplet excitations occur, the appropriate usage of $\mathcal N^{\crossedboxleftdec}$, $\mathcal N^{\crossedboxrightdec}$, or $\mathcal N^{\crossedboxbothdec}$ is implied, see Eqs.~(\ref{eq:crossed-box-left-dec-isospin}),~(\ref{eq:crossed-box-right-dec-isospin}), and~(\ref{eq:crossed-box-both-dec-isospin}), respectively.
\section{Coordinate-space potentials}\label{sec:2ME-coordinate-space-visualization}
After calculating all contributions to the complete $YN$ two-meson exchange potential, we investigate how our results differ from previous NLO $YN$ two-meson exchange potentials~\cite{Petschauer2011,Petschauer:2013axa,Haidenbauer:2013oca,Haidenbauer:2019boi,Petschauer:2020urh}, which we refer to as ``the previous potentials'' in the following. This can best be achieved by comparing the large-distance behavior in coordinate space. Notice that previously, no coordinate-space versions have been published\footnote{In Ref.~\cite{Petschauer2011} (summarized in the proceedings contribution~\cite{Petschauer:2013axa}), only momentum-space plots are presented. Refs.~\cite{Haidenbauer:2013oca,Haidenbauer:2019boi,Petschauer:2020urh} only use the two-meson exchanges inside a complete $YN$ potential.}, thus we simply use the results where all octet and decuplet baryon masses are $m_8$ and $m_{10}$, respectively. With this choice, we are able to reproduce their formulae.

We obtain the coordinate-space potentials via a Fourier transformation of the momentum-space versions of the process $B_1(\mathbf p)+B_2(-\mathbf p)\rightarrow B_1'(\mathbf p')+B_2'(-\mathbf p')$. If the momentum-space potential depends only on the three-momentum transfer $\mathbf q=\mathbf p'-\mathbf p$, we can straightforwardly formulate the coordinate-space potential without the need for additional spin- and space-exchange operators, which may hamper a simple interpretation. Therefore, we retain the original ordering of the baryons, i.e., $YN\rightarrow Y'N'$ for direct no-strangeness-transfer diagrams ($\pi\pi$, $\pi\eta$, $\eta\eta$, and $KK$) and $YN\rightarrow N'Y'$ for diagrams with strangeness exchange ($\pi K$ and $\eta K$). This choice consequently prohibits a direct comparison between the coordinate-space potentials of the two diagram types, as the definition of $\mathbf q$, and therefore also the corresponding Fourier transform, differs for no-strangeness- and strangeness-exchange diagrams. This is, however, not a problem for a qualitative analysis since, given the different large-distance behaviors of the different two-meson exchanges, we only compare contributions with the same exchanged mesons. However, it is necessary to retain a single definition of $\mathbf q$ for applications of the complete two-meson exchange potential in momentum space. This is achieved by explicitly swapping the outgoing baryons for $YN\rightarrow N'Y'$, see Appendix~\ref{sec:exchange-diagrams-momentum-space}.

After performing the Fourier transformation of the isospin potential $V_I(\mathbf q)$, we decompose the coordinate-space version as
\begin{gather}
	V(\mathbf r)=V_C(r)+V_S(r)\,\boldsymbol{\sigma_1}\cdot\boldsymbol{\sigma_2} +V_T(r)S_{12}\,,
\end{gather}
with $S_{12}=\boldsymbol{\sigma_1}\cdot \hat r\, \boldsymbol{\sigma_2}\cdot \hat r-\boldsymbol{\sigma_1}\cdot\boldsymbol{\sigma_2}/3$ and
\begin{align}
	V_C(r)&=\frac 1{2\pi^2 r}\int_{\mu_\text{thr.}}^\infty d\mu\mu e^{-r\sqrt{\mu^2-q_0^2}}\rho_C(\mu)\,,\\
	V_S(r)&=\frac 1{2\pi^2 r}\int_{\mu_\text{thr.}}^\infty d\mu\mu e^{-r\sqrt{\mu^2-q_0^2}}\frac{2}3(\mu^2-q_0^2)\rho_T(\mu)\,,\\
	V_T(r)&=\frac 1{2\pi^2 r^3}\int_{\mu_\text{thr.}}^\infty d\mu\mu e^{-r\sqrt{\mu^2-q_0^2}}\left(-3-3r\sqrt{\mu^2-q_0^2}-r^2(\mu^2-q_0^2)\right)\rho_T(\mu)\,.
\end{align}
Here, we have already used $V_{I;\,S}(\mathbf q)=-\mathbf q^2V_{I;\,T}(\mathbf q)$, i.e., $\rho_S=(\mu^2-q_0^2)\rho_T$ for the planar box and crossed box diagrams. The threshold $\mu_\text{thr.}$ in these integrals is understood to be the normal threshold $\mu_\text{thr.}^\text{norm.}=M_1+M_2$ for the normal contributions and
\begin{alignat}{2}
	&\pi K:\qquad\quad &\mu_\text{thr.}^\text{anom.}&=\sqrt{M_K^2+M_\pi^2+2M_\pi\sqrt{M_K^2-(m_Y-m_N)^2}}\,,\label{eq:threshold-anom-piK}\\
	&\eta K:\qquad\quad &\mu_\text{thr.}^\text{anom.}&=\sqrt{M_K^2+M_\eta^2+2M_\eta\sqrt{M_K^2-(m_Y-m_N)^2}}\,,\label{eq:threshold-anom-etaK}\\
	&KK:\qquad\quad &\mu_\text{thr.}^\text{anom.}&=2\sqrt{M_K^2-(m_Y-m_N)^2}\,,\label{eq:threshold-anom-KK}
\end{alignat}
for the anomalous parts.

Since these anomalous contributions for the $\pi K$, $\eta K$, and $KK$ exchanges are a new feature compared to the previous potentials, we naturally aim to investigate their influence on the coordinate-space potentials. To achieve this, we must first define \textit{what exactly} their effect is. A first definition is based on the computations of the spectral function performed in Ref.~\cite{ourFirstPaper} and here. The anomalous contribution then refers to all terms obtained via the generalized Cutkosky cutting rule where additionally the intermediate nucleon is set on-shell. Then, the central potential reads
\begin{equation}
	V_C(r)=\underbrace{\frac 1{2\pi^2r}\int_{\mu_\text{thr.}^\text{norm.}}^\infty d\mu\mu e^{-r\sqrt{\mu^2-q_0^2}}\rho_C(\mu)}_{V_C^\text{normal}(r)}+\underbrace{\frac 1{2\pi^2r}\int_{\mu_\text{thr.}^\text{anom.}}^\infty d\mu\mu e^{-r\sqrt{\mu^2-q_0^2}}\rho_{C,\, a}(\mu)}_{V_C^\text{anomalous}(r)}\,.\label{eq:potential-split-normal-anomalous}
\end{equation}
Analogous relations hold for the tensor and spin-spin contributions. However, this separation may appear arbitrary when considering the discussion around Eqs.~(\ref{eq:discussion-on-sign-of-a1-1}) and~(\ref{eq:discussion-on-sign-of-a1-2}). There, we noticed that for \boxdiagram tot and $\crossedboxdiagram\,(\neq)$, the anomalous part does not formally vanish when taking the limit $m_Y\rightarrow m_N$, where we do not expect any anomalous contribution. Consequently, the anomalous contribution contains parts of the complete potential that we would not associate with it. A clear separation of the effects of the normal and anomalous parts of the potential therefore cannot be accomplished in this fashion. Alternatively, we can focus on the thresholds of the spectral functions. We then define
\begin{align}
	V_C(r)&=\underbrace{\frac 1{2\pi^2r}\int_{\mu_\text{thr.}^\text{norm.}}^\infty d\mu\mu e^{-r\sqrt{\mu^2-q_0^2}}\left(\rho_C(\mu)+\rho_{C,\,a}(\mu)\right)}_{V_C^\text{regular}(r)}\nonumber\\
	&\qquad+\underbrace{\frac 1{2\pi^2r}\int_{\mu_\text{thr.}^\text{anom.}}^{\mu_\text{thr.}^\text{norm.}} d\mu\mu e^{-r\sqrt{\mu^2-q_0^2}}\rho_{C,\, a}(\mu)}_{V_C^\text{additional}(r)}\,.\label{eq:potential-split-regular-additional}
\end{align}
Here, we define the regular contribution to the coordinate-space potential as the complete spectral function integrated from the normal threshold to infinity. The effect of the slightly lower anomalous threshold is now contained in the additional part of the potential, which is only integrated from the anomalous threshold to the normal one. Since the anomalous threshold is just slightly lower, the additional contribution is consequently much smaller than the regular one. In Eqs.~(\ref{eq:potential-split-normal-anomalous}) and~(\ref{eq:potential-split-regular-additional}), a sum over all diagrams is implied, each with its own thresholds, and $\rho_{C,\,a}$ denotes the sum of all anomalous contributions ($a1$, $a2$, $a\bar 2$, or $a1\bar 2$) of a diagram.

Before we investigate coordinate-space potentials and interpret the effect of the anomalous contributions following both possible separation choices, we first study the asymptotic behavior of the potentials following Eqs.~(\ref{eq:potential-split-normal-anomalous}) and~(\ref{eq:potential-split-regular-additional}). For large distances $r$, the asymptotic behavior of the potentials follows $\exp(-\mu^*r)$ (up to powers of $1/r$), with $\mu^*=\sqrt{\mu_\text{thr.}^2-q_0^2}$. Recall that $q_0$ is the constant energy transfer, $q_0=0$ for direct no-strangeness-transfer diagrams $YN\rightarrow Y'N'$ while $q_0=m_N-m_Y$ for strangeness-exchange diagrams $YN\rightarrow N'Y'$. Then
\begin{alignat}{2}
	&\pi\pi\text{ norm.}:\qquad\quad &\mu^*&=2M_\pi=\SI{275}{\MeV}\,,\\
	&\pi\eta\text{ norm.}:&\mu^*&=M_\pi+M_\eta=\SI{685}{\MeV}\,,\\
	&\eta\eta\text{ norm.}:&\mu^*&=2M_\eta=\SI{1096}{\MeV}\,,\\
	&KK\text{ norm.}:&\mu^*&=2M_K=\SI{991}{\MeV}\,,\\
	&KK\text{ anom.}:\qquad\quad&\mu^*&=2\sqrt{M_K^2-(m_Y-m_N)^2}=\SI{916}{\MeV}\,,\\
	&\pi K\text{ norm.}:&\mu^*&=\sqrt{(M_\pi+M_K)^2-(m_Y-m_N)^2}=\SI{604}{\MeV}\,,\label{eq:mu*-piK}\\
	&\pi K\text{ anom.}:&\mu^*&=M_\pi+\sqrt{M_K^2-(m_Y-m_N)^2}=\SI{595}{\MeV}\,,\label{eq:mu*-piK-anom}\\
	&\eta K\text{ norm.}:&\mu^*&=\sqrt{(M_\eta+M_K)^2-(m_Y-m_N)^2}=\SI{1026}{\MeV}\,,\\
	&\eta K\text{ anom.}:&\mu^*&=M_\eta+\sqrt{M_K^2-(m_Y-m_N)^2}=\SI{1006}{\MeV}\,,
\end{alignat}
where $\mu^*$ has the same values for the regular and additional contributions (see Eq.~(\ref{eq:potential-split-regular-additional})) as for the normal and anomalous parts (see Eq.~(\ref{eq:potential-split-normal-anomalous})), respectively. Notice that, for a chosen two-meson exchange, the values $\mu^*$ for the anomalous contributions are always slightly lower than for the normal ones. This indicates that the anomalous (and additional) parts of the potential are somewhat more long-range. For comparison, we also list the values for the previous potentials. There, $q_0=0$ by definition and only normal contributions occur,
\begin{alignat}{2}
	&\pi\pi:\qquad\quad &\mu^*_\text{previous}&=2M_\pi=\SI{275}{\MeV}\,,\\
	&\pi\eta:&\mu^*_\text{previous}&=M_\pi+M_\eta=\SI{685}{\MeV}\,,\\
	&\eta\eta:&\mu^*_\text{previous}&=2M_\eta=\SI{1096}{\MeV}\,,\\
	&KK:&\mu^*_\text{previous}&=2M_K=\SI{991}{\MeV}\,,\\
	&\pi K:&\mu^*_\text{previous}&=M_\pi+M_K=\SI{633}{\MeV}\,,\label{eq:mu*-piK-Mun}\\
	&\eta K:&\mu^*_\text{previous}&=M_\eta+M_K=\SI{1044}{\MeV}\,.
\end{alignat}
Clearly, the values for the normal contributions of the direct no-strangeness-transfer diagrams $YN\rightarrow Y'N'$, i.e., of the $\pi\pi$, $\pi\eta$, $\eta\eta$, and $KK$ two-meson exchanges, coincide with the previous ones. However, the anomalous $KK$ contribution has a smaller $\mu^*$ than the previous potential. For the strangeness-exchange diagrams ($\pi K$ and $\eta K$), the $\mu^*_\text{previous}$ are larger than ours, due to the zero-valued energy transfer $q_0=0$ and the absence of anomalous thresholds in the previous potentials.

\begin{figure}
	\centering
	\includegraphics[width=.495\textwidth]{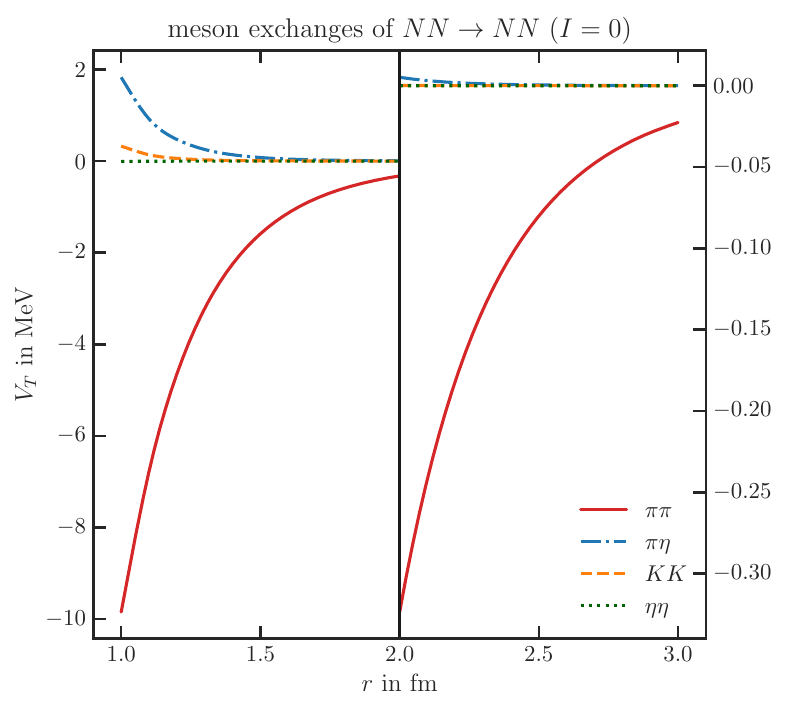}
	\caption{Contributions of the different two-meson exchanges to the tensor potential $V_T$ of $NN\rightarrow NN$ ($I=0$) in coordinate space.}
	\label{fig:NN0-2ME}
\end{figure}
Given the abundance of different particle channels, types of potentials, and exchanged mesons, it is impractical to show and analyze all different potentials. Thus, we restrict ourselves to a few insightful examples. The numerical values of all coupling constants and masses used can be found in a \textit{Mathematica}~\cite{Mathematica} notebook, which is provided upon request by the authors. We use $M_\pi=\SI{137.3}{\MeV}$, $M_K=\SI{495.6}{\MeV}$, $M_\eta=\SI{548}{\MeV}$, $m_N=\SI{938.9}{\MeV}$, $m_\Xi=\SI{1318}{\MeV}$, $m_\Delta=\SI{1232}{\MeV}$, $m_{\Sigma^*}=\SI{1385}{\MeV}$, $m_{\Xi^*}=\SI{1533}{\MeV}$, $f_\pi=\SI{92.4}{\MeV}$, $f_K=1.19f_\pi$, $f_\eta=1.3f_\pi$, $g_A=1.26$, and $\alpha=0.4$. For the previous potentials, $m_8=(m_N+m_Y+m_\Xi)/3$ and $m_{10}=(m_\Delta+m_{\Sigma^*}+m_{\Xi^*})/3$. Two of these choices deserve a remark. First, we use $m_Y=(m_N+m_\Xi)/2$ for the hyperon mass, which by the Gell-Mann--Okubo relation approximates $(3m_\Lambda+m_\Sigma)/4$, as we do not distinguish between the $\Lambda$ and $\Sigma$ masses in our NLO formulation of the potential. Second, we use the three-flavor large-$N_c$ value of the decuplet--octet--meson coupling, $h_A=2\sqrt 2 g_A(1-\alpha)$. Note that we have further considered SU(3) symmetry breaking in the coupling constants by using distinct values for the pion, kaon, and eta decay constants $f_{\pi,K,\eta}$. This only leads to different total strengths for the different meson exchanges.

The different long-range behaviors of the different meson exchanges become apparent when looking at the different contributions to the $NN\rightarrow NN$ two-meson exchange tensor potential, see Fig.~\ref{fig:NN0-2ME}. For large distances, the $\pi\pi$ exchange completely dominates. Among the heavier exchanges, the $\pi\eta $ exchange is noticeably stronger than the $KK$ and $\eta\eta$ exchanges. Consequently, we now restrict ourselves to comparing only potentials with the same exchanged mesons. For the $YN$ two-meson exchange potentials, we encounter the most interesting results for $\pi K$, $\eta K$, and $KK$ exchanges, given the appearance of anomalous contributions there.

\newsavebox{\myTotalLine}
\savebox{\myTotalLine}{\raisebox{3\height}{\scalebox{1.25}{\begin{tikzpicture}
				\draw[thick, solid,color=tabred] (0,0) --(.415,0);
\end{tikzpicture}}}}
\newsavebox{\myNormalLine}
\savebox{\myNormalLine}{\raisebox{3\height}{\scalebox{1.25}{\begin{tikzpicture}
				\draw[thick, dash pattern={on 2.925pt off 1.325pt},color=taborange] (0,0) --(.415,0);
\end{tikzpicture}}}}
\newsavebox{\myRegularLine}
\savebox{\myRegularLine}{\raisebox{3\height}{\scalebox{1.25}{\begin{tikzpicture}
				\draw[thick, dash pattern={on 2.925pt off 1.325pt},color=tabpink] (0,0) --(.415,0);
\end{tikzpicture}}}}
\newsavebox{\myAnomalousLine}
\savebox{\myAnomalousLine}{\raisebox{3\height}{\scalebox{1.25}{\begin{tikzpicture}
				\draw[thick, dash pattern={on .8pt off 1.325pt},color=mpldarkgreen] (0,0) --(.415,0);
\end{tikzpicture}}}}
\newsavebox{\myAdditionalLine}
\savebox{\myAdditionalLine}{\raisebox{3\height}{\scalebox{1.25}{\begin{tikzpicture}
				\draw[thick, dash pattern={on .8pt off 1.325pt},color=tabbrown] (0,0) --(.415,0);
\end{tikzpicture}}}}
\newsavebox{\MunichLine}
\savebox{\MunichLine}{\raisebox{3\height}{\scalebox{1.25}{\begin{tikzpicture}
				\draw[thick,dash pattern={on 5.05pt off 1.325pt on .8pt off 1.33pt},color=tabblue] (0,0) --(.415,0);
\end{tikzpicture}}}}

\begin{figure}
	\centering
	\begin{subfigure}{0.495\textwidth}
		\includegraphics[width=\textwidth]{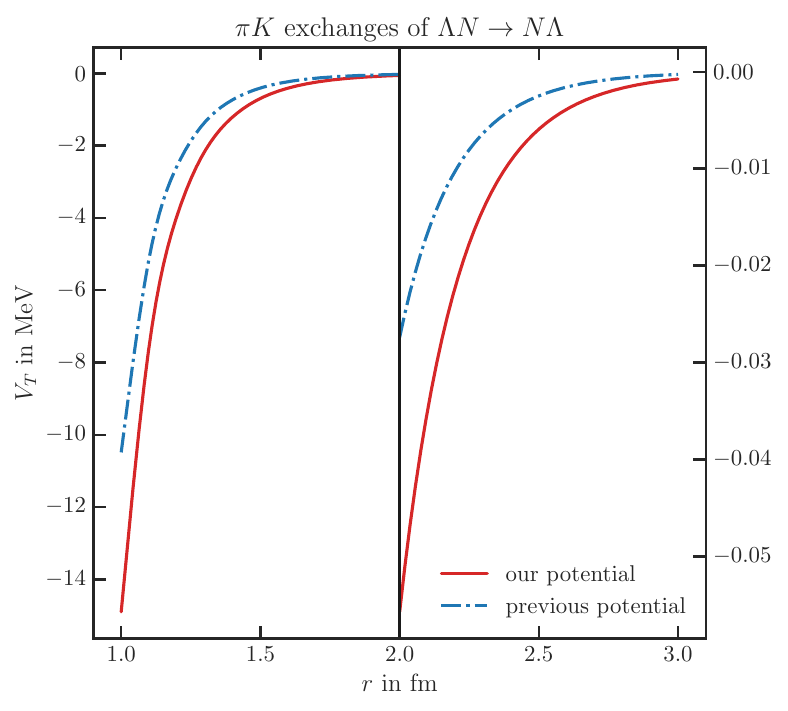}
		\caption{}\label{fig:VT-LL-piK}
	\end{subfigure}
	\begin{subfigure}{0.495\textwidth}
		\includegraphics[width=\textwidth]{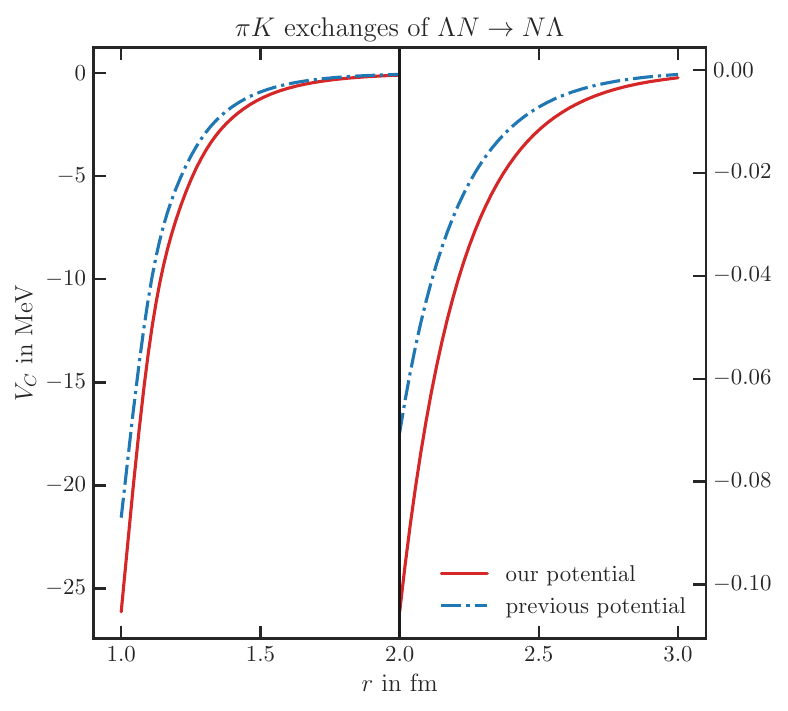}
		\caption{}\label{fig:VC-LL-piK}
	\end{subfigure}
	\begin{subfigure}{0.495\textwidth}
	\includegraphics[width=\textwidth]{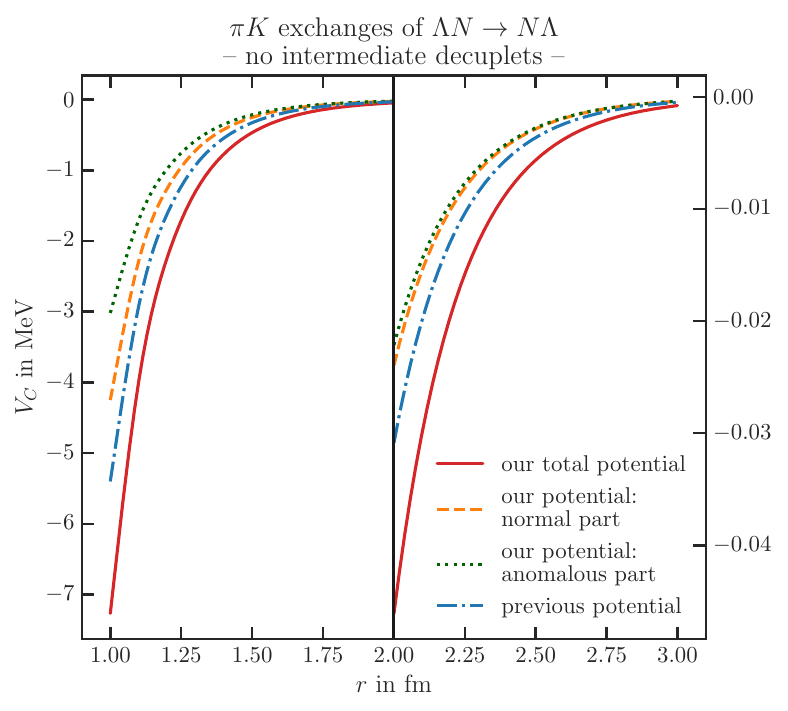}
	\caption{}\label{fig:VC-LL-octet-piK}
	\end{subfigure}
	\begin{subfigure}{0.495\textwidth}
	\includegraphics[width=\textwidth]{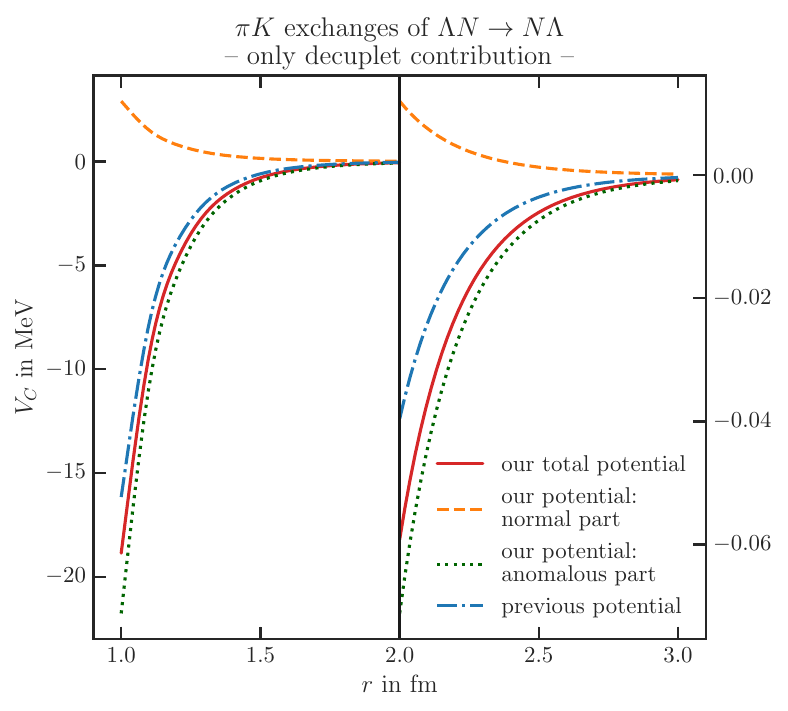}
	\caption{}\label{fig:VC-LL-decuplet-piK}
	\end{subfigure}
	\begin{subfigure}{0.495\textwidth}
	\includegraphics[width=\textwidth]{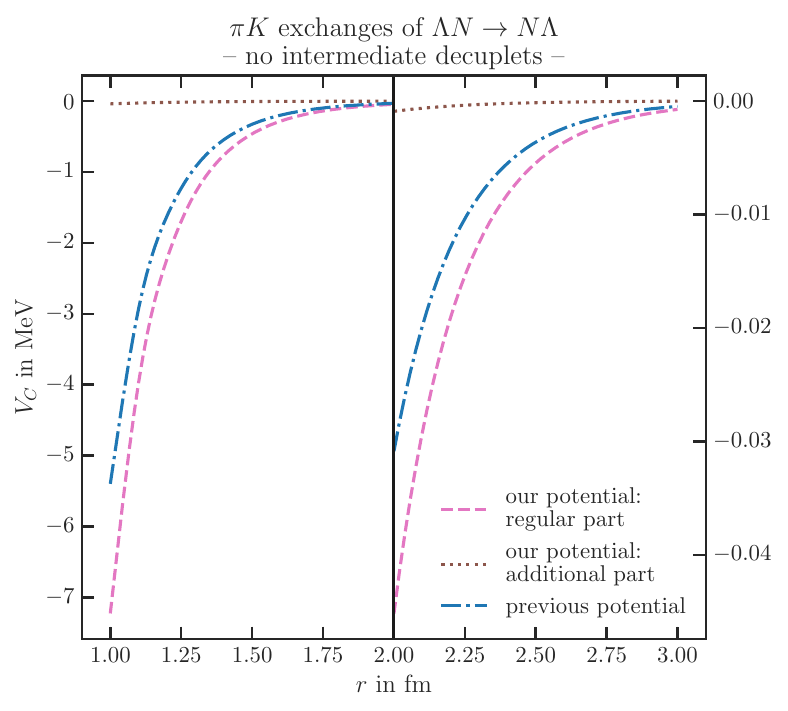}
	\caption{}\label{fig:VC-LL-octet-piK-v}
	\end{subfigure}
	\begin{subfigure}{0.495\textwidth}
	\includegraphics[width=\textwidth]{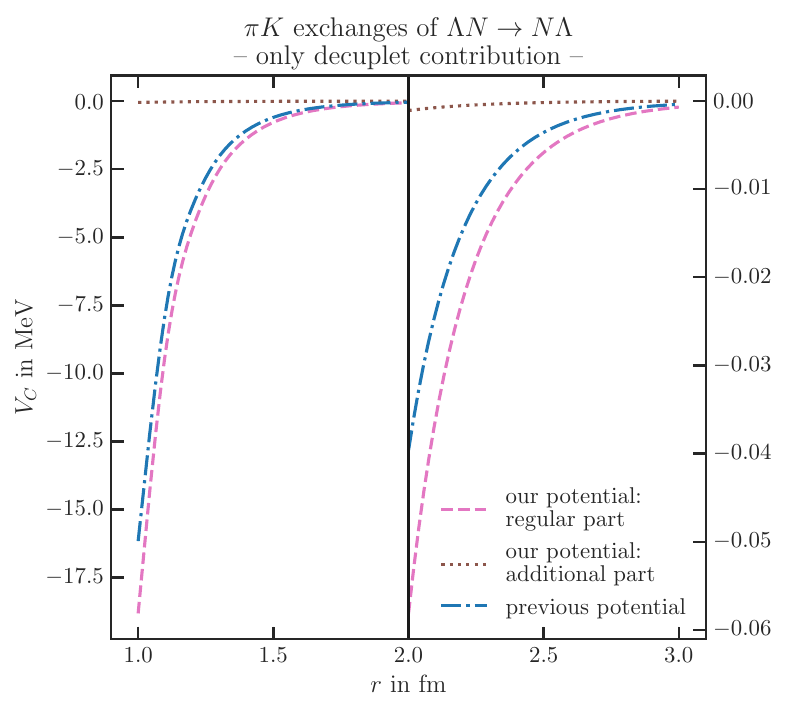}
	\caption{}\label{fig:VC-LL-decuplet-piK-v}
	\end{subfigure}
	\caption{$\pi K$ exchange potentials of $\Lambda N\rightarrow N\Lambda $ in coordinate space. For our potentials \mbox{(lines \usebox{\myTotalLine}\,,\,\usebox{\myNormalLine}\,,\,\usebox{\myAnomalousLine}\,,\,\usebox{\myRegularLine}\,,\,\usebox{\myAdditionalLine})}, we use the physical baryon masses $m_N,\, m_Y,\, m_\Xi,\, m_\Delta,\,m_{\Sigma^*},\,m_{\Xi^*}$ (with $m_{\Sigma,\Lambda}=m_Y$), while the previous potential \mbox{(line \usebox{\MunichLine})} is computed with $m_N=m_Y=m_\Xi=m_8$ and $m_\Delta=m_{\Sigma^*}=m_{\Xi^*}=m_{10}$.}
	\label{fig:V-LL-piK}
\end{figure}

\begin{figure}
	\centering
	\begin{subfigure}{0.495\textwidth}
		\includegraphics[width=\textwidth]{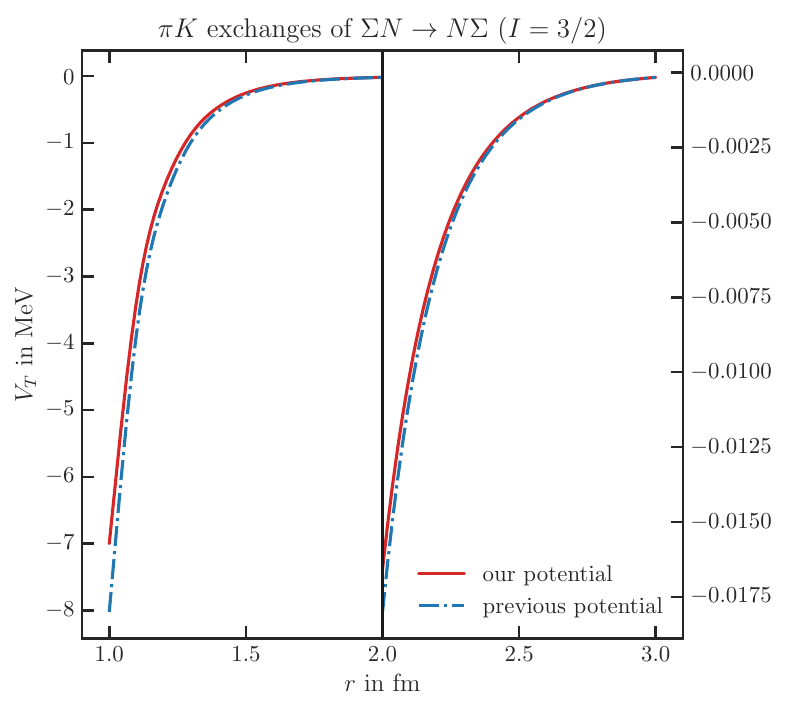}
		\caption{}\label{fig:VT-SS3-piK}
	\end{subfigure}
	\begin{subfigure}{0.495\textwidth}
		\includegraphics[width=\textwidth]{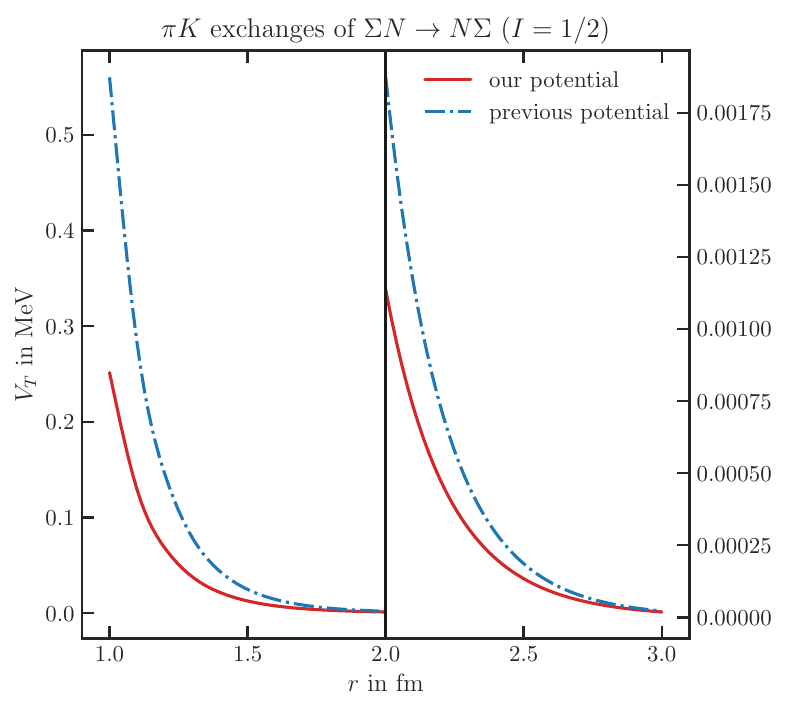}
		\caption{}\label{fig:VT-SS1-piK}
	\end{subfigure}
	\begin{subfigure}{0.495\textwidth}
		\includegraphics[width=\textwidth]{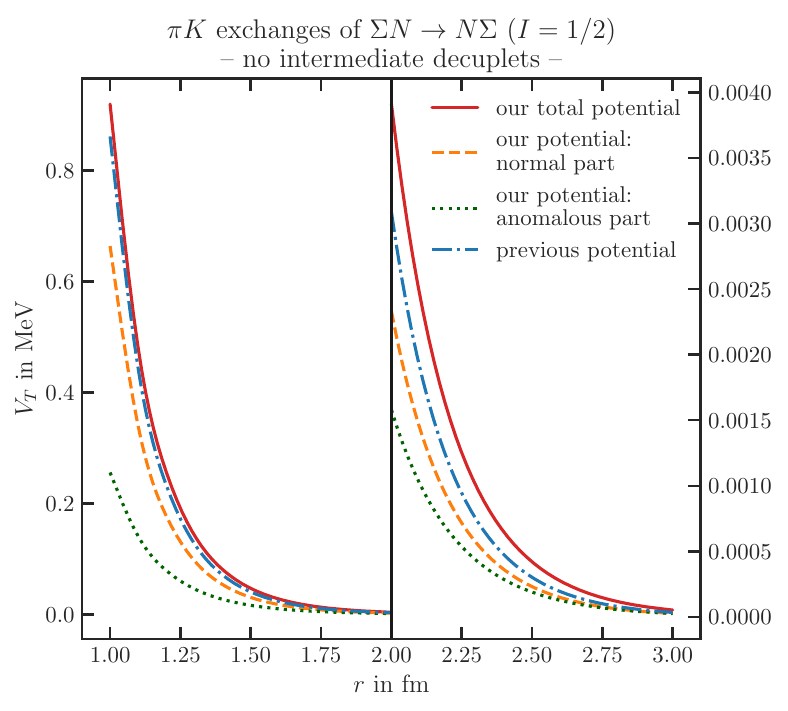}
		\caption{}\label{fig:VT-SS1-octet-piK}
	\end{subfigure}
	\begin{subfigure}{0.495\textwidth}
		\includegraphics[width=\textwidth]{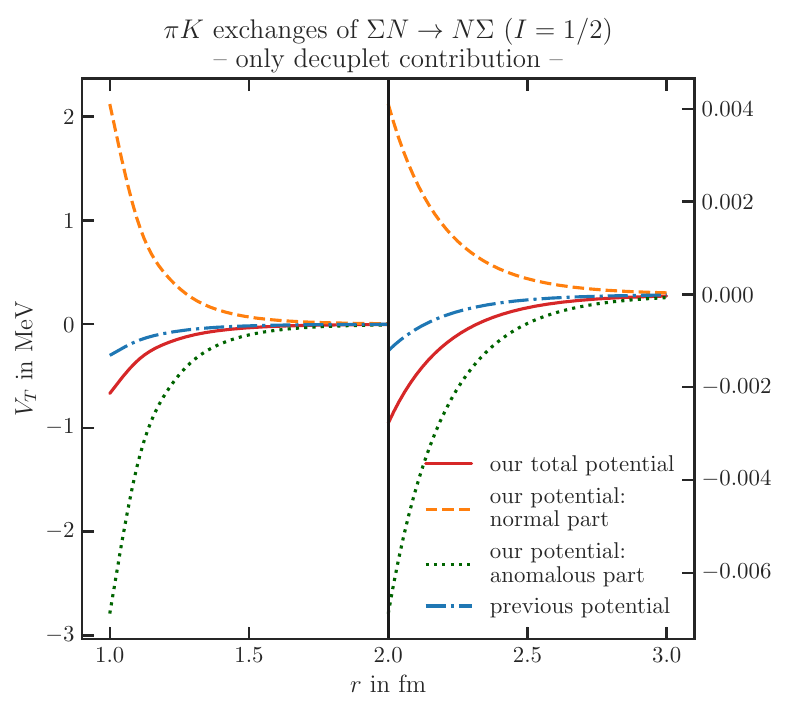}
		\caption{}\label{fig:VT-SS1-decuplet-piK}
	\end{subfigure}
	\begin{subfigure}{0.495\textwidth}
	\includegraphics[width=\textwidth]{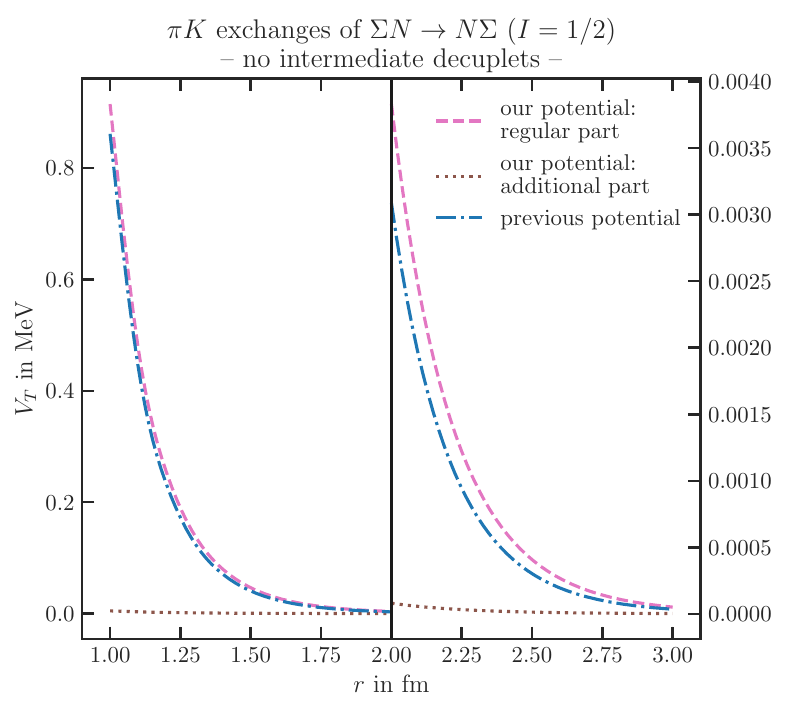}
	\caption{}\label{fig:VT-SS1-octet-piK-v}
	\end{subfigure}
	\begin{subfigure}{0.495\textwidth}
	\includegraphics[width=\textwidth]{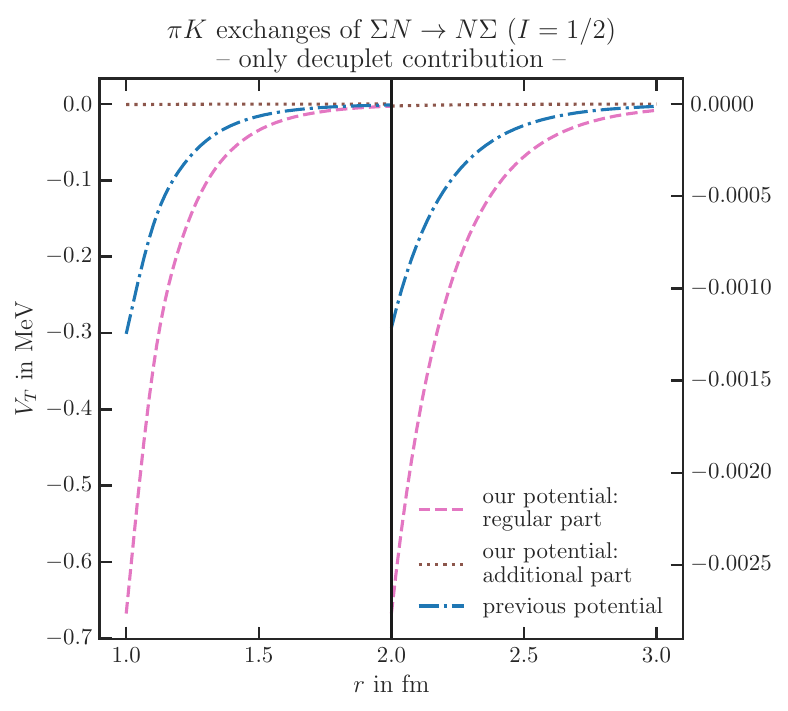}
	\caption{}\label{fig:VT-SS1-decuplet-piK-v}
	\end{subfigure}
	\caption{$\pi K$ exchange potentials of $\Sigma N\rightarrow N\Sigma $ in coordinate space. For our potentials \mbox{(lines \usebox{\myTotalLine}\,,\,\usebox{\myNormalLine}\,,\,\usebox{\myAnomalousLine}\,,\,\usebox{\myRegularLine}\,,\,\usebox{\myAdditionalLine})}, we use the physical baryon masses $m_N,\, m_Y,\, m_\Xi,\, m_\Delta,\,m_{\Sigma^*},\,m_{\Xi^*}$ (with $m_{\Sigma,\Lambda}=m_Y$), while the previous potential \mbox{(line \usebox{\MunichLine})} is computed with $m_N=m_Y=m_\Xi=m_8$ and $m_\Delta=m_{\Sigma^*}=m_{\Xi^*}=m_{10}$.}
	\label{fig:V-SS-piK}
\end{figure}

\begin{figure}
	\centering
	\begin{subfigure}{0.495\textwidth}
		\includegraphics[width=\textwidth]{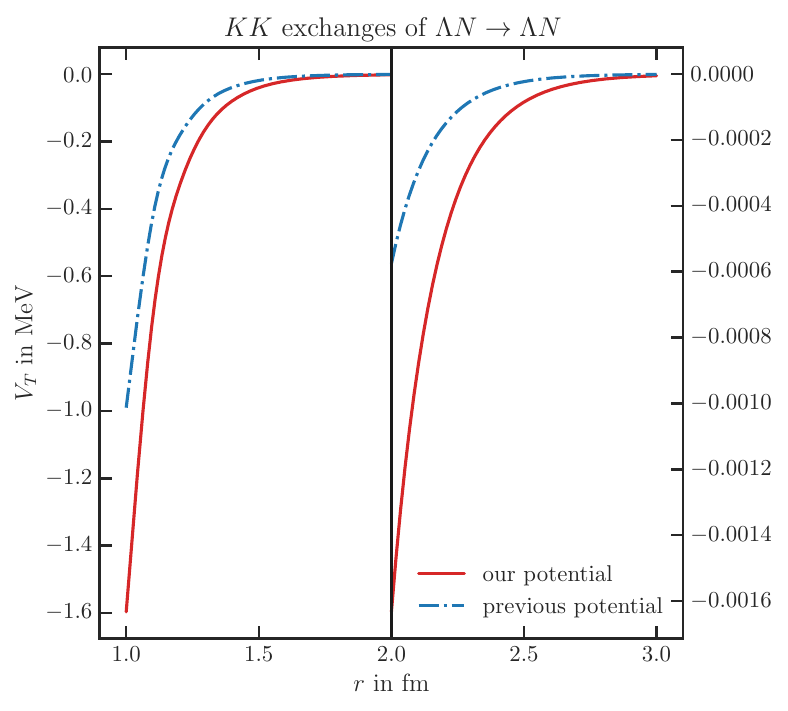}
		\caption{}\label{fig:VT-LL-KK}
	\end{subfigure}
	\begin{subfigure}{0.495\textwidth}
		\includegraphics[width=\textwidth]{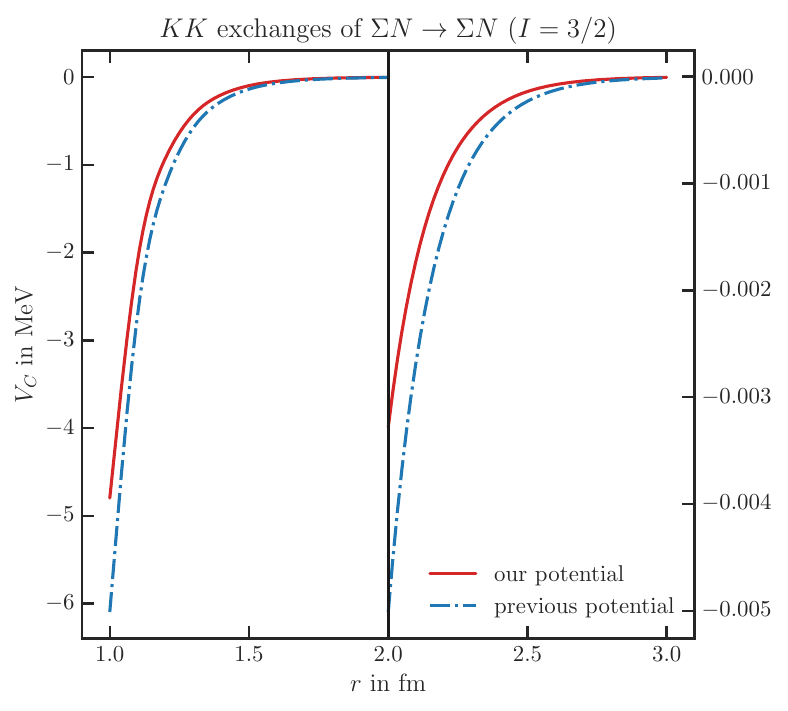}
		\caption{}\label{fig:VC-SS3-KK}
	\end{subfigure}
	\begin{subfigure}{0.495\textwidth}
		\includegraphics[width=\textwidth]{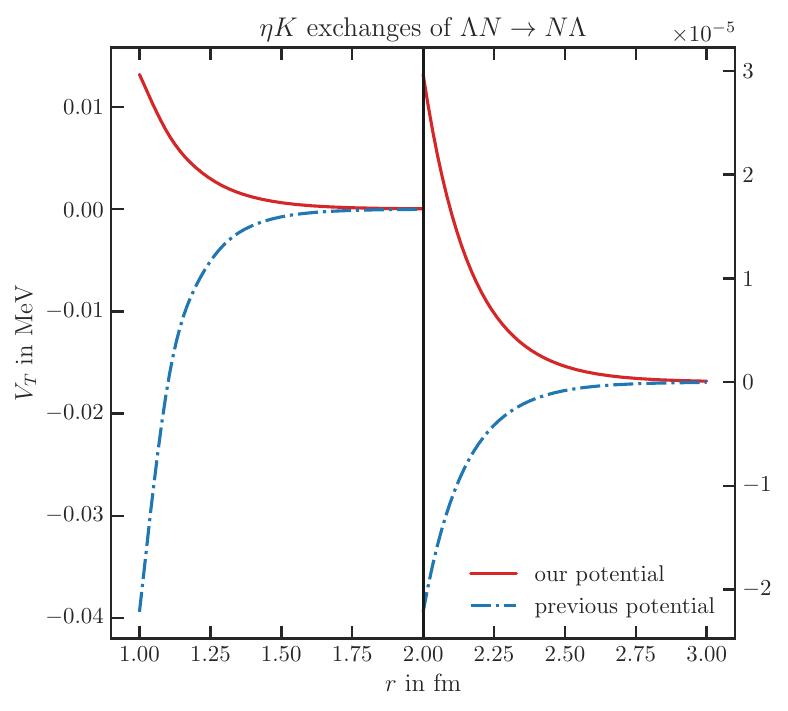}
		\caption{}\label{fig:VT-LL-etaK}
	\end{subfigure}
	\begin{subfigure}{0.495\textwidth}
	\includegraphics[width=\textwidth]{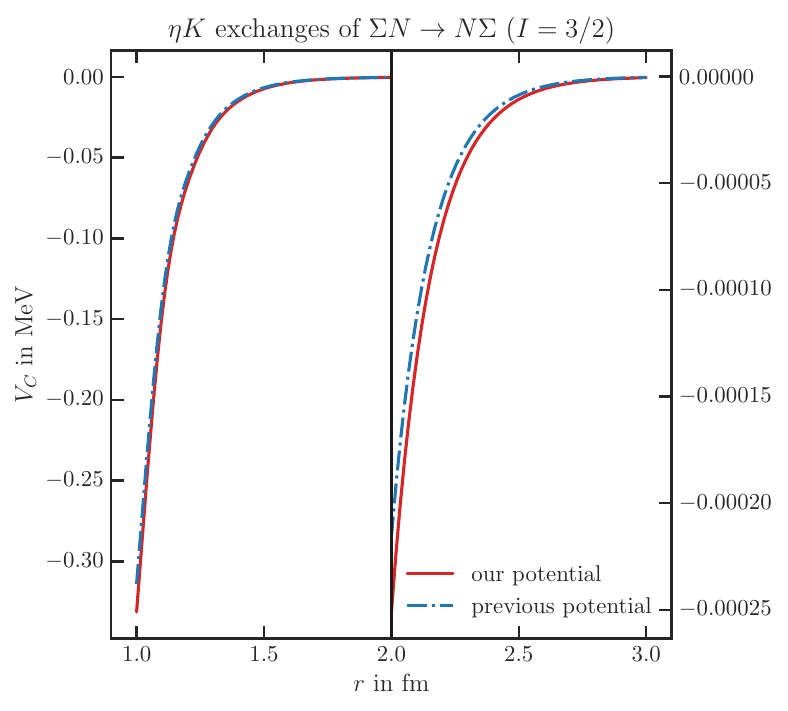}
	\caption{}\label{fig:VC-SS3-etaK}
	\end{subfigure}
	\caption{$KK$ exchange potentials of $\Lambda N\rightarrow \Lambda N$ and $\Sigma N\rightarrow \Sigma N$ ($I=3/2$) and $\eta K$ exchange potentials of $\Lambda N\rightarrow N\Lambda$ and $\Sigma N\rightarrow N\Sigma$ ($I=3/2$) in coordinate space. For our potentials \mbox{(line \usebox{\myTotalLine})}, we use the physical baryon masses $m_N,\, m_Y,\, m_\Xi,\, m_\Delta,\,m_{\Sigma^*},\,m_{\Xi^*}$ (with $m_{\Sigma,\Lambda}=m_Y$), while the previous potential \mbox{(line \usebox{\MunichLine})} is computed with $m_N=m_Y=m_\Xi=m_8$ and $m_\Delta=m_{\Sigma^*}=m_{\Xi^*}=m_{10}$.}
	\label{fig:V-KK-etaK}
\end{figure}

In Fig.~\ref{fig:V-LL-piK}, coordinate-space potentials of the $\pi K$ exchanges of $\Lambda N\rightarrow N\Lambda $ can be found. We immediately notice that our total potential (line \usebox{\myTotalLine}) is somewhat stronger than the previous one (line \usebox{\MunichLine}), see Figs.~\ref{fig:VT-LL-piK} and \ref{fig:VC-LL-piK}. In fact, it is also slightly more long-range, as already expected from the different asymptotic behavior $\exp(-\mu^*r)$ (up to powers of $1/r$) with the values of $\mu^*$ in Eqs.~(\ref{eq:mu*-piK}), (\ref{eq:mu*-piK-anom}), and (\ref{eq:mu*-piK-Mun}). Notice that our normal (and regular) contribution is also more long-range than the one of the previous potentials, due to the non-zero energy transfer $q_0$. Splitting up the potential into a part with only octet baryons and another part with the intermediate decuplet baryon contribution is also insightful (of the previous potentials, only Refs.~\cite{Petschauer2011,Petschauer:2013axa} include intermediate decuplet baryons), see Figs.~\ref{fig:VC-LL-octet-piK} and \ref{fig:VC-LL-decuplet-piK}. Again, we see that our total potential (line \usebox{\myTotalLine}) is slightly stronger and more long-range than the previous one (line \usebox{\MunichLine}).

We further investigate what effect the normal (line \usebox{\myNormalLine}) and anomalous contributions (line \usebox{\myAnomalousLine}) have. In the case of no intermediate decuplet baryons (Fig.~\ref{fig:VC-LL-octet-piK}), the anomalous contribution is somewhat smaller, albeit more long-range, cf. $\mu^*_\text{norm.}=\SI{604}{\MeV}$ and $\mu^*_\text{anom.}=\SI{595}{\MeV}$. While the decuplet contribution (Fig.~\ref{fig:VC-LL-decuplet-piK}) follows the same asymptotic behavior, its normal and anomalous contributions have opposite signs. Additionally, the anomalous contribution dominates strongly. This is a direct consequence of the separation according to Eq.~(\ref{eq:potential-split-normal-anomalous}): for diagrams with intermediate decuplet baryons, the anomalous part contains contributions that do not vanish for $m_Y\rightarrow m_N$ (see the discussion at Eqs.~(\ref{eq:discussion-on-sign-of-a1-1}) and~(\ref{eq:discussion-on-sign-of-a1-2})), and which the normal part of opposite sign partly compensates. The separation following Eq.~(\ref{eq:potential-split-regular-additional}) into the regular (line \usebox{\myRegularLine}) and additional part (line \usebox{\myAdditionalLine}) is presented in Figs.~\ref{fig:VC-LL-octet-piK-v} and~\ref{fig:VC-LL-decuplet-piK-v}. As expected, the regular contribution dominates almost exclusively.

We now turn to the $\pi K$ exchanges of $\Sigma N\rightarrow N\Sigma $. Some coordinate-space potentials can be found in Fig.~\ref{fig:V-SS-piK}, where we focus on the tensor potentials of the isospin $I=3/2$ and $I=1/2$ channels shown in Figs.~\ref{fig:VT-SS3-piK} and \ref{fig:VT-SS1-piK}, respectively. In contrast to the $\Lambda N\rightarrow N\Lambda $ case, we observe that our potentials are now weaker (by up to a factor of about two for $I=1/2$, and only slightly for $I=3/2$), but still more long-range. This feature can be explained by studying the contributions without and with decuplet baryons. As an example, for the tensor potential of the isospin channel $I=1/2$, see Fig.~\ref{fig:VT-SS1-piK}, this is done in Figs.~\ref{fig:VT-SS1-octet-piK} and \ref{fig:VT-SS1-decuplet-piK}. Here we again find that our potential is stronger than the previous potential for both cases. Once added up, i.e., the complete potential without \textit{and} with decuplets, the different signs of these contributions lead to our potential being weaker. We further find similar relative behaviors between the normal and anomalous contributions as in the $\Lambda N\rightarrow N\Lambda $ channel. Again, we observe that the regular contribution (line \usebox{\myRegularLine}) dominates completely over the additional term (line \usebox{\myAdditionalLine}), see Figs.~\ref{fig:VT-SS1-octet-piK-v} and \ref{fig:VT-SS1-decuplet-piK-v}.

Finally, we present as examples $KK$ ($\eta K$) exchanges of $\Lambda N\rightarrow \Lambda N$ ($\Lambda N\rightarrow N\Lambda$) and $\Sigma N\rightarrow \Sigma N$ ($\Sigma N\rightarrow N\Sigma$) in Fig.~\ref{fig:V-KK-etaK}. For the $\Lambda N\rightarrow \Lambda N$ $KK$ exchange (Fig.~\ref{fig:VT-LL-KK}), we observe that our potential is somewhat stronger and more long-range than the previous version, just like the $\pi K$ exchange of $\Lambda N\rightarrow N\Lambda$ in Fig.~\ref{fig:V-LL-piK}. In contrast, our central $\Sigma N\rightarrow \Sigma N$ $KK$ exchange is weaker and appears to be of shorter range than the previous potential, see Fig.~\ref{fig:VC-SS3-KK}. Splitting up the potential in the normal and anomalous contributions, we find that the normal contributions dominate heavily. Thus, we do not observe an enhanced long-range behavior through the anomalous part. For the $\eta K$ exchange of $\Lambda N\rightarrow N\Lambda$ (Fig.~\ref{fig:VT-LL-etaK}), our potential and the previous one even differ in sign. This can be explained by the scarcity of diagrams that contribute to this process. Only two planar box diagrams (intermediate baryons $\Lambda N$ and $N\Lambda$) and two crossed box diagrams (intermediate baryons $NN$ and $\Lambda\Lambda$) contribute to the tensor potential. The sign change compared to the previous potential is caused by the anomalous contributions. Lastly, the $\eta K$ exchange of $\Sigma N\rightarrow N\Sigma$ (Fig.~\ref{fig:VC-SS3-etaK}) shows a very small enhancement of our potential compared to the previous one.

%%%%%%%%%%%%%%%%%%%%%%%%%%%%%%%%%%%%
%%%%%%%%%%%%%%%%%%%%%%%%%%%%%%%%%%%%
\FloatBarrier
\section{Summary and conclusions}\label{sec:summary}

In this paper, we have calculated the spectral functions of the $YN$ two-meson exchange potentials stemming from the planar and crossed box diagrams using the methods developed in Ref.~\cite{ourFirstPaper}. Together with the results for the football and triangle diagrams, we have derived the complete $YN$ two-meson exchange potential at NLO while additionally allowing for intermediate decuplet excitations. We further analyzed the two-meson exchange potential in coordinate space. Our main conclusions are summarized below.

\begin{itemize}
	\item The key feature of this work is the inclusion of different baryon masses for both the octet and decuplet baryons. These SU(3)-breaking contributions were first considered in our earlier publication~\cite{ourFirstPaper}. We use an averaged hyperon mass $m_{\Lambda,\Sigma}=m_Y$ and treat all other baryon mass differences as being of the order of the soft scale, $m_{B_i}-m_{B_j}\sim Q$. Formally, the baryon mass splittings thus enter the spectral functions without additional suppression, i.e., at the same chiral order (NLO) as the terms already present in the previous potentials of Refs.~\cite{Petschauer2011,Petschauer:2013axa,Haidenbauer:2013oca,Haidenbauer:2019boi,Petschauer:2020urh}. As a consequence, anomalous contributions~\cite{Karplus:1958zz,Nambu:1958zze,Zwicky:2016lka,Zhiboedov,Hannesdottir:2022bmo} appear for the $\pi K$, $\eta K$, and $KK$ exchanges. They are related to the leading Landau singularity~\cite{Landau:1959fi} of the triangle diagram\footnote{We reduced the analytic structure of the planar and crossed box diagrams to that of the triangle diagram via derivatives and partial fraction decomposition.} and occur in diagrams where an intermediate nucleon is adjacent to a heavier external hyperon.

	\item Using this setup, we computed the planar and crossed box diagrams of the $YN$ two-meson exchanges. A summary of the spectral functions of all possible two-meson exchange diagrams can be found in Tab.~\ref{tab:summary-spectral-functions}. Here, we distinguish between the irreducible planar box (\boxdiagram irr) and the total planar box needed for intermediate decuplet excitations (\boxdiagram tot). Likewise, we list two results for the crossed box diagram. For $\delta_1-\delta_2-\delta m=0$, we use $\crossedboxdiagram\,(=)$, while for $\delta_1-\delta_2-\delta m\neq 0$ it is $\crossedboxdiagram\,(\neq)$. If all octet and decuplet baryon masses are set to $m_8$ and $m_{10}$, respectively, we reproduce the previous results~\cite{Petschauer2011,Petschauer:2013axa,Haidenbauer:2013oca,Haidenbauer:2019boi,Petschauer:2020urh}. Additionally, a user-friendly \textit{Mathematica} notebook with the spectral functions is available from the authors upon request. There, all 245 non-vanishing $YN$ two-meson exchange diagrams are added up so that one can work with the complete two-meson exchange potential, where each isospin channel is counted separately and diagrams related by time reversal are combined. Out of these 245 diagrams, 56 have anomalous contributions. Apart from the spectral functions, the \textit{Mathematica} notebook also contains implementations of the potentials in momentum and coordinate space.
		\begin{table}
		\centering
		\caption{Summary of the results of the two-meson exchange spectral functions. The spin-spin spectral functions can be obtained via $\rho_S=(\mu^2-\delta m^2)\rho_T$. An additional subscript $a$ indicates the anomalous contributions, while the lack of it corresponds to the normal contribution. Whenever two equations are quoted for the anomalous spectral functions, they refer to the two baryon legs at which the anomalous cut can appear.}\label{tab:summary-spectral-functions}
		\setlength{\tabcolsep}{1em}
		\begin{tabular}{lllll}
			\br
			&$\rho_C$&$\rho_{C,\,a}$&$\rho_T$&$\rho_{T,\,a}$\\
			\mr
			\football&Eq.~(\ref{eq:football-spectral-function-C}) &&&\\\addlinespace[.3em]
			\trileft&Eq.~(\ref{eq:triangle-left-spectral-function-C}) & Eq.~(\ref{eq:triangle-left-spectral-function-Ca}) &&\\%\addlinespace[.3em]
			\triright&Eq.~(\ref{eq:triangle-right-spectral-function-C}) & Eq.~(\ref{eq:triangle-right-spectral-function-Ca}) &&\\\addlinespace[.3em]
			\boxdiagram irr&Eq.~(\ref{eq:planar-box-irr-spectral-function-C})&Eqs.~(\ref{eq:planar-box-irr-spectral-function-Ca1}) and~(\ref{eq:planar-box-irr-spectral-function-Ca2})&Eq.~(\ref{eq:planar-box-irr-spectral-function-T})&Eqs.~(\ref{eq:planar-box-irr-spectral-function-Ta1}) and~(\ref{eq:planar-box-irr-spectral-function-Ta2})\\%\addlinespace[.3em]
			\boxdiagram tot&Eq.~(\ref{eq:planar-box-dec-spectral-function-C})&Eqs.~(\ref{eq:planar-box-dec-spectral-function-Ca1}) and~(\ref{eq:planar-box-dec-spectral-function-Ca2})&Eq.~(\ref{eq:planar-box-dec-spectral-function-T})&Eqs.~(\ref{eq:planar-box-dec-spectral-function-Ta1}) and~(\ref{eq:planar-box-dec-spectral-function-Ta2})\\\addlinespace[.3em]
			$\crossedboxdiagram\,(=)$&Eq.~(\ref{eq:crossed-box-eq-spectral-function-C})&Eq.~(\ref{eq:crossed-box-eq-spectral-function-Ca12})&Eq.~(\ref{eq:crossed-box-eq-spectral-function-T})&Eq.~(\ref{eq:crossed-box-eq-spectral-function-Ta12})\\%\addlinespace[.3em]
			$\crossedboxdiagram\,(\neq)$&Eq.~(\ref{eq:crossed-box-neq-spectral-function-C})&Eqs.~(\ref{eq:crossed-box-neq-spectral-function-Ca1}) and~(\ref{eq:crossed-box-neq-spectral-function-Ca2})&Eq.~(\ref{eq:crossed-box-neq-spectral-function-T})&Eqs.~(\ref{eq:crossed-box-neq-spectral-function-Ta1}) and~(\ref{eq:crossed-box-neq-spectral-function-Ta2})\\
			\br
		\end{tabular}
	\end{table}
	\item Following Sec.~\ref{sec:2ME-coordinate-space-visualization}, we note that in coordinate space, some of our potentials are of slightly longer range than the previous ones~\cite{Petschauer2011,Petschauer:2013axa,Haidenbauer:2013oca,Haidenbauer:2019boi,Petschauer:2020urh}. This relates to using the physical baryon masses and the appearance of anomalous contributions. Furthermore, we find that in coordinate space our potentials are always of the same order as the ones using equal octet and equal decuplet baryon masses. Whether our potential is somewhat stronger or weaker depends on the isospin channel and the potential at hand. Recall that we add up a series of diagrams to obtain the complete two-meson exchange, where the kinematic diagrams $\mathcal V$ are multiplied with different coupling constants and isospin factors. Together, they form the prefactors $\mathcal N$, which differ in magnitude and even in sign between the diagrams. Since the baryon mass splittings affect the kinematic parts of the individual diagrams differently, these changes can add up or partly cancel in the sum. Consequently, no simple prediction can be made on the relative strength of our complete potential compared to the ones with SU(3) symmetry in the baryon masses.
\end{itemize}

The analysis carried out in Ref.~\cite{ourFirstPaper} and here can be used in the future to develop a refined chiral $YN$ potential that takes into account contributions from intermediate decuplet excitations. Previously, Ref.~\cite{Haidenbauer:2013oca} found that a description of the $YN$ data of comparable quality is achieved in the chiral EFT potential when only the longest-range two-pion exchange is kept instead of the complete SU(3)-symmetric two-meson exchanges (with physical meson masses and without decuplet excitations). It remains to be seen whether including our full SU(3)-symmetry-breaking two-meson exchange potential and the resulting appearance of anomalous contributions produces any noticeable effects. A future $YN$ potential fitted to lattice-QCD data may further benefit from our two-meson exchange potential, specifically as we allow for varying meson \textit{and} baryon masses.

\FloatBarrier
\section*{Acknowledgments}

This work has been supported by the MKW NRW under the funding code NW21-024-A, by the European Research Council (ERC) under the European Union’s Horizon 2020 research and innovation programme (grant agreement No.~885150), and by BMBF through the ErUM-Data project DEMOS.

During the preparation of this manuscript, the authors used Claude Opus 5.5 (Anthropic) to support proofreading and the checking of the internal consistency of formulas, derivations, and isospin factors. The authors reviewed, validated, and critically assessed all AI-assisted outputs and take full responsibility for the content of the manuscript.
\appendix
\renewcommand{\thesection}{\Alph{section}}
\makeatletter
\def\@seccntformat#1{Appendix \csname the#1\endcsname.\quad}
\makeatother

\section{Alternative calculation of the planar box diagram}\label{sec:planar-box-alternative}

In this appendix, we present an alternative calculation of the kinematic planar box diagram using Feynman diagrams in order to verify the spectral functions obtained from the Cutkosky-cutting-rule-based calculation in Sec.~\ref{sec:planar-box-kinematics}. After setting the stage for the alternative calculation, we show the results for the tensor and spin-spin contributions in Sec.~\ref{sec:alternative-planar-box-tensor} and for the central contribution in Sec.~\ref{sec:alternative-planar-box-central}.

\begin{figure}
	\centering
	\resizebox{0.365\linewidth}{!}{\begin{tikzpicture}
		\begin{feynman}
			\def \l{3cm}
			\def\o{4.cm}
			\def\u{1.2cm}
			\vertex at (0,-\l) (ld){$(E_\mathbf{p}^1,\mathbf{p})$};
			\vertex at (0,0) (lm);
			\vertex at (0,\l) (lu){$(E_{\mathbf{p}'}^{1'},\mathbf{p}')$} ;
			\vertex at (\o,-\l) (rd){$(E_{\mathbf{p}}^{2},-\mathbf{p})$} ;
			\vertex at (\o,0) (rm);
			\vertex at (\o,\l) (ru){$(E_{\mathbf{p}'}^{2'},-\mathbf{p}')$} ;
			\vertex at (0,-\u) (ldm);
			\vertex at (0,\u) (lum);
			\vertex at (\o,\u) (rum);
			\vertex at (\o,-\u) (rdm);
			\diagram* {
				(ld)--[fermion](ldm),
				(ldm)--[fermion,edge label=$k_1$](lum),
				(lum)--[fermion](lu),
				(rd)--[fermion](rdm),
				(rdm)--[fermion,edge label'=$k_2$](rum),
				(rum)--[fermion](ru),
				(rum)--[charged scalar,edge label'={$q_2=l+q$}](lum),
				(ldm)--[charged scalar,edge label'={$q_1=l$}](rdm),
			};
		\end{feynman}
	\end{tikzpicture}}
	\caption{Two-meson exchange \boxdiagram planar box diagram with momenta of the respective particles.}
	\label{fig:feynman-diagram-planar-box}
\end{figure}
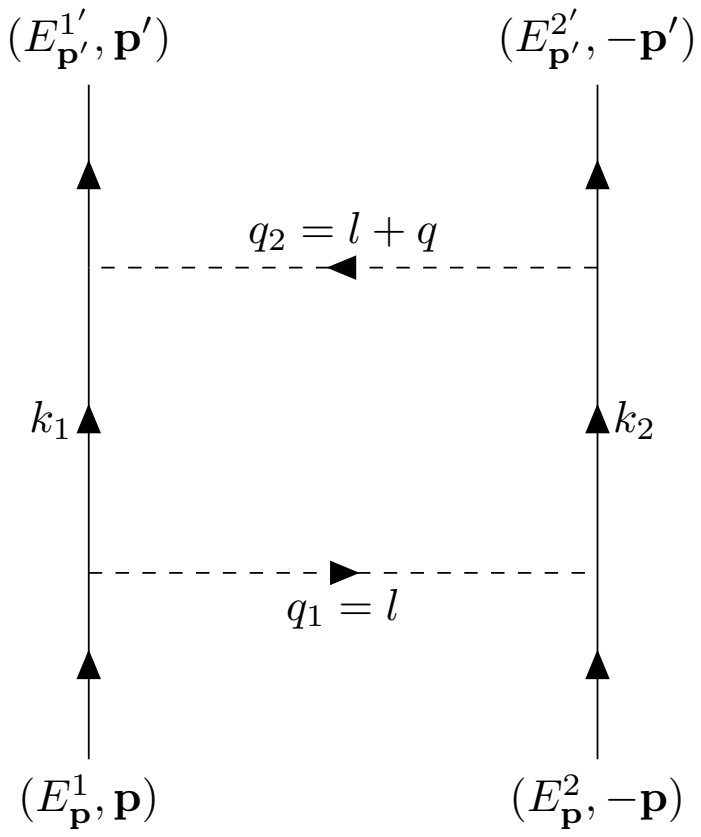

The kinematic structure of the planar box diagram is presented in Fig.~\ref{fig:feynman-diagram-planar-box}. Using Feynman rules, we obtain
\begin{align}
	\mathcal V^{\boxdiagram}&= i\int\frac{d^4l}{(2\pi)^4}\bar u_1(\mathbf{p'})(-\slashed q_2)\gamma_5i\frac{\slashed k_1+m_{1I}}{k_1^2-m_{1I}^2+i\epsilon}\slashed q_1\gamma_5u_1(\mathbf{p})\frac i{q_1^2-M_1^2+i\epsilon}\nonumber\\
	&\qquad\qquad\times \bar u_2(-\mathbf{p'})\slashed q_2\gamma_5i\frac{\slashed k_2+m_{2I}}{k_2^2-m_{2I}^2+i\epsilon}(-\slashed q_1)\gamma_5u_2(-\mathbf{p})\frac i{q_2^2-M_2^2+i\epsilon}\,,
\end{align}
where the momenta of the exchanged mesons are $q_1=l$ and $q_2=l+q$, and their masses are $M_1$ and $M_2$, respectively. The intermediate baryon momentum at the left leg is $k_1=(E_{\mathbf{p}}^1-l_0,\mathbf{p}-\mathbf{l})$, while the intermediate baryon momentum at the right leg is $k_2=(E_{\mathbf{p}}^2+l_0,-\mathbf{p}+\mathbf{l})$.

Next, we focus on the spin structure. Performing a $1/m$ expansion gives us a leading term of
\begin{equation}
	\bar u \gamma^\mu\gamma_5(\slashed k+m_I)\gamma^\nu\gamma_5u\approx (k^0+m_I) \delta_i^\mu\delta_j^\nu(\delta_{ij}+i\epsilon_{ijk}\sigma_k)\,.\label{eq:1/m-expansion-spin-structure-box}
\end{equation}
Then, the baryon propagators simplify to
\begin{alignat}{2}
	\frac{k_1^0+m_{1I}}{k_1^2-m_{1I}^2+i\epsilon}&\approx\frac 1{k_1^0-m_{1I}+i\epsilon}=\frac 1{-l_0+\delta_1+i\epsilon}\,,\qquad &\delta_1&=m_1-m_{1I}\,,\\
	\frac{k_2^0+m_{2I}}{k_2^2-m_{2I}^2+i\epsilon}&\approx\frac 1{k_2^0-m_{2I}+i\epsilon}=\frac 1{l_0+\delta_2+i\epsilon}\,,\qquad\qquad &\delta_2&=m_2-m_{2I}\,.
\end{alignat}
We then introduce a Feynman parameter and perform the integration shift $l\rightarrow l'=l+qx$,
\begin{align}
	\mathcal V^{\boxdiagram}&= i\int_0^1dx\int\frac{d^4l}{(2\pi)^4}\frac{q_{2,\mu}q_{1,\nu}\delta_i^\mu\delta_j^\nu(\delta_{ij}+i\epsilon_{ijk}\sigma_1^k)q_{2,\alpha}q_{1,\beta}\delta_a^\alpha\delta_b^\beta(\delta_{ab}+i\epsilon_{abc}\sigma_2^c)}{\left[l_0^2-l_{01}^2+i\epsilon\right]^2(-l_0+l_{02}+i\epsilon)(l_0-l_{03}+i\epsilon)}\,,
\end{align}
with
\begin{equation}
	l_{01}=\left[\mathbf l^2+x(1-x)(\mathbf q^2-q_0^2)+xM_2^2+(1-x)M_1^2\right]^{1/2}\,,
\end{equation}
and
\begin{equation}
	l_{02}=\delta_1+q_0x\,,\qquad\quad l_{03}=-\delta_2+q_0x\,.
\end{equation}
Here, $q_0=0$ for direct no-strangeness-exchange diagrams, while $q_0=m_N-m_Y$ for strangeness-exchange diagrams. Thus, following the notation of Sec.~\ref{sec:planar-box-kinematics}, $q_0=-\delta m$. Note that after the integration shift, the meson momenta read
\begin{equation}
	q_1=l-qx\,,\qquad\quad q_2=l-qx+q\,.
\end{equation}
Inserting this in the spin structure yields
\begin{align}
	q_{2,\mu}q_{1,\nu}\delta_i^\mu&\delta_j^\nu(\delta_{ij}+i\epsilon_{ijk}\sigma_1^k)q_{2,\alpha}q_{1,\beta}\delta_a^\alpha\delta_b^\beta(\delta_{ab}+i\epsilon_{abc}\sigma_2^c)\nonumber\\
	&=\left(\mathbf l^2+\mathbf q^2(x^2-x)+\mathbf l\cdot \mathbf q (1-2x)+i(\mathbf q\times\mathbf l)\cdot \boldsymbol{\sigma_1}\right)\nonumber\\
	&\hspace{2cm}\times\left(\mathbf l^2+\mathbf q^2(x^2-x)+\mathbf l\cdot \mathbf q (1-2x)+i(\mathbf q\times\mathbf l)\cdot \boldsymbol{\sigma_2}\right)\,.
\end{align}

Next, we perform dimensional regularization, where we absorb the mass dimensions of all quantities into the scale $\lambda$. The dimensionless quantities are then denoted by a tilde, e.g., $M_1=\lambda \tilde M_1$, except for the loop momentum where $\vert\mathbf l\vert=\lambda k$. Using
\begin{align}
	\int \frac{d^{D-1}k}{(2\pi)^{D-1}}k_i f(k^2)&=0\,,\label{eq:box-simplification-for-spin-structure-beginning}\\
	\int \frac{d^{D-1}k}{(2\pi)^{D-1}}k_i k_jf(k^2)&=\frac{\delta_{ij}}{D-1}\int \frac{d^{D-1}k}{(2\pi)^{D-1}}k^2 f(k^2)\,,
\end{align}
we find
\begin{align}
	&\int \frac{d^{D-1}k}{(2\pi)^{D-1}}(\mathbf k\cdot\mathbf q)^2 f(k^2)=\frac1{D-1}\int \frac{d^{D-1}k}{(2\pi)^{D-1}}\mathbf q^2k^2 f(k^2)\,,\\
	&\int \frac{d^{D-1}k}{(2\pi)^{D-1}}(\mathbf k\cdot\mathbf q)i(\mathbf q\times\mathbf k)\cdot \boldsymbol{\sigma_i}f(k^2)=0\,,\\
	&\int \frac{d^{D-1}k}{(2\pi)^{D-1}}i(\mathbf q\times\mathbf k)\cdot \boldsymbol{\sigma_1}\,i(\mathbf q\times\mathbf k)\cdot \boldsymbol{\sigma_2} f(k^2)\nonumber\\
	&\qquad=\frac1{D-1}\int \frac{d^{D-1}k}{(2\pi)^{D-1}}i^2k^2(\mathbf q\times\boldsymbol{\sigma_1})\cdot(\mathbf q\times\boldsymbol{\sigma_2}) f(k^2)\nonumber\\
	&\qquad=\frac1{D-1}\int \frac{d^{D-1}k}{(2\pi)^{D-1}}k^2\left((\mathbf q\cdot\boldsymbol{\sigma_1})(\mathbf q\cdot\boldsymbol{\sigma_2})-\mathbf q^2\boldsymbol{\sigma_1}\cdot\boldsymbol{\sigma_2}\right) f(k^2)\,,\label{eq:box-simplification-for-spin-structure-end}
\end{align}
which readily gives us the familiar relation $\mathcal V_S=-\mathbf q^2 \mathcal V_T$. After using these simplifications, the potential reads
\begin{align}
	\mathcal V^{\boxdiagram}&= i\lambda^7\int_0^1dx\int\frac{dl_0}{2\pi}\int\frac{d^{D-1}k}{(2\pi)^{D-1}}\nonumber\\
	&\quad\times\frac{ \left[k^2+\tilde q^2(x^2-x)\right]^2+\frac{k^2}{D-1}\left[\tilde q^2(1-2x)^2+(\mathbf{\tilde q}\cdot \boldsymbol{\sigma_1})(\mathbf{\tilde q}\cdot \boldsymbol{\sigma_2}) -\tilde q^2\boldsymbol{\sigma_1}\cdot\boldsymbol{\sigma_2}\right]}{\left[l_0^2-l_{01}^2+i\epsilon\right]^2(-l_0+l_{02}+i\epsilon)(l_0-l_{03}+i\epsilon)}\,.\label{eq:v-box}
\end{align}

In the next step, we focus on the simplification of the baryon propagators. In principle, one could either perform the $dl_0$ integration directly and then try to solve the remaining integrals, or one could try to join all propagators together by introducing two more Feynman parameters. Instead of following these steps, we simplify the baryon propagators in such a way that we effectively only have to deal with one at a time. Then, we can reuse our techniques from the alternative computation of the triangle diagram in Ref.~\cite{ourFirstPaper}.

In the case of an intermediate hyperon-nucleon state, we only have to consider the irreducible contribution to the \boxdiagram diagram. Then
\begin{equation}
	l_{02}-l_{03}=\delta_1+\delta_2=0\,,\qquad\Rightarrow\qquad l_{02}=l_{03}\,.
\end{equation}
Following the closing remarks of Sec.~\ref{sec:iterated-planar-box-diagram}, the baryon propagators for the irreducible contribution read
\begin{align}
	-\frac 12\left(\frac 1{(-l_0+l_{02}+i\epsilon)^2}+\frac 1{(l_0-l_{02}+i\epsilon)^2}\right)=\frac 12\frac{\partial}{\partial l_{02}}\left(\frac 1 {-l_0+l_{02}+i\epsilon}-\frac 1 {l_0-l_{02}+i\epsilon}\right)\,.
\end{align}
For at least one intermediate decuplet baryon, we need the total \boxdiagram diagram. In this case,
\begin{equation}
	l_{02}-l_{03}=\delta_1+\delta_2\neq0\,,
\end{equation}
and thus partial fraction decomposition can be used to simplify the baryon propagators,
\begin{align}
	\frac 1{(-l_0+l_{02}+i\epsilon)(l_0-l_{03}+i\epsilon)}&=\frac 1{l_{02}-l_{03}}\left(\frac 1{-l_0+l_{02}+i\epsilon}+\frac 1{l_0-l_{03}+i\epsilon}\right)\,.
\end{align}

Next, we need to perform the $dl_0$ integration. For this, we use that the product of two baryon propagators can always be rewritten as a combination of single baryon propagators or their derivatives. Utilizing the same techniques as for the alternative computation of the triangle diagrams in Ref.~\cite{ourFirstPaper}, we define
\begin{align}
	I(l_{02})&\coloneqq i\int_{-\infty}^\infty \frac{dl_0}{2\pi}\frac 1{\left[l_0^2-l_{01}^2+i\epsilon\right]^2(-l_0+l_{02}+i\epsilon)}\nonumber\\
	&=i\int_{-\infty}^\infty \frac{dl_0}{2\pi}2\int_0^\infty dy\frac{\Gamma(3)}{\Gamma(2)\Gamma(1)} \frac 1{\left[l_0^2-l_{01}^2+i\epsilon-2yl_0+2yl_{02}\right]^3}\nonumber\\
	&=4i\int_{-\infty}^\infty \frac{dl_0}{2\pi}\int_{-l_{02}}^\infty dy \frac 1{\left[l_0^2-l_{01}^2-y^2+l_{02}^2+i\epsilon\right]^3}\nonumber\\
	&=\frac 34\int_{-l_{02}}^\infty dy \frac 1{\left[l_{01}^2+y^2-l_{02}^2-i\epsilon\right]^{5/2}}\nonumber\\
	&=\lambda^{-4}\frac 34\int_{-\tilde l_{02}}^\infty d\tilde y \frac 1{\left[k^2+\tilde s'-i\epsilon\right]^{5/2}}\,,\label{eq:dl_0-integration-performed}
\end{align}
with
\begin{align}
	s'&=s+y^2-l_{02}^2\,,\\
	s&=	x(1-x)(\mathbf q^2- q_0^2)+x M_2^2+(1-x)M_1^2\,.
\end{align}
We solve the $d^3l$ integration with dimensional regularization by setting $D=4-\eta$. With
\begin{equation}
	d^{D-1}k=k^{D-2}dkd\Omega_{D-1}\,, \qquad \int d\Omega_{D-1}=\frac {2\pi^{(D-1)/2}}{\Gamma\left(\frac{D-1}2\right)}\,,\label{eq:master-integral-part-1}
\end{equation}
and
\begin{equation}
	\int_0^\infty dk \frac{k^{D-2+n_1}}{(k^2+\tilde s)^{n/2}}=\frac{\Gamma\left(\frac{D+n_1-1}2\right)\Gamma\left(\frac{n+1-D-n_1}2\right)}{2\Gamma\left(\frac n2\right)} \tilde s^{-\frac{n+1-D-n_1}2}\,, \label{eq:master-integral-part-2}
\end{equation}
we obtain
\begin{align}
	&\int \frac {d^{D-1}k}{(2\pi)^{D-1}}\frac{k^{n_1}}{\left[k^2+\tilde s'-i\epsilon\right]^{5/2}}\nonumber\\
	&\qquad=\frac{(4\pi)^{\eta/2}}{6\pi^2}\frac{\Gamma\left(\frac{3-\eta+n_1}2\right)}{\Gamma\left(\frac{3-\eta}2\right)}\Gamma\left(\frac{2+\eta-n_1}2\right)(\tilde s'-i\epsilon)^{-\frac{2+\eta-n_1}2}\,.\label{eq:master-integral-box}
\end{align}
For the \boxdiagram, values of $n_1=0,2,4$ appear. The results for different $n_1$, expanded around $\eta=0$, are
\begin{alignat}{2}
	n_1&=0:\qquad\quad &\frac 1{6\pi^2}&\frac 1{\tilde s'-i\epsilon}\,,\label{eq:master-integral-box-n1=0}\\
	n_1&=2:\qquad\quad &\frac 1{4\pi^2}&\left(-R-1-\frac 23-\ln(\tilde s'-i\epsilon)\right)\,,\label{eq:master-integral-box-n1=2}\\
	n_1&=4:\qquad\quad&\frac{5}{8\pi^2}&\left(R+\frac{16}{15}+\ln(\tilde s'-i\epsilon)\right)\tilde s'\,,\label{eq:master-integral-box-n1=4}
\end{alignat}
with $R=-2/\eta+\gamma-1-\ln(4\pi)$.

\subsection{Tensor and spin-spin contribution}\label{sec:alternative-planar-box-tensor}

Following Eq.~(\ref{eq:v-box}), the tensor contribution to the planar box diagram reads
\begin{align}
	\mathcal V^{\boxdiagram}_T&= i\lambda^5\int_0^1dx\int\frac{dl_0}{2\pi}\int\frac{d^{D-1}k}{(2\pi)^{D-1}}\frac{ \frac{k^2}{D-1}}{\left[l_0^2-l_{01}^2+i\epsilon\right]^2(-l_0+l_{02}+i\epsilon)(l_0-l_{03}+i\epsilon)}\,,
\end{align}
while the spin-spin potential is obtained via $\mathcal V_S=-\mathbf q^2\mathcal V_T$. We begin with the irreducible \boxdiagram diagram, which has an intermediate hyperon-nucleon state. Using the formulae prepared in Eq.~(\ref{eq:dl_0-integration-performed}), we obtain
\begin{align}
	\mathcal V_T^{\boxdiagram\,\text{irr}}&=\lambda^4\int_0^1dx \frac{\partial}{\partial \tilde l_{02}}\int \frac{d^{D-1}k}{(2\pi)^{D-1}}\frac{k^2}{D-1}\frac 12 \left(I(l_{02})-I(-l_{02})\right)\,,
\end{align}
and subsequently
\begin{align}
	\mathcal V_T^{\boxdiagram\,\text{irr}}&=\frac {1}6\frac 34\frac 1{4\pi^2}\int_0^1dx \frac{\partial}{\partial \tilde l_{02}}\left( \int_{-\tilde l_{02}}^\infty d\tilde y-\int_{\tilde l_{02}}^\infty d\tilde y \right)\left(-R-1-\ln\left(\tilde s+\tilde y^2-\tilde l_{02}^2-i\epsilon\right)\right)\nonumber\\
	&=-\frac{1}{32\pi^2}\int_0^1dx\frac\partial{\partial l_{02}}\int_{- l_{02}}^{ l_{02}}dy\left(R+1+\ln\left(\frac{ s+ y^2- l_{02}^2-i\epsilon}{\lambda^2}\right)\right)\nonumber\\
	&=-\frac{1}{32\pi^2}\int_0^1dx\frac\partial{\partial l_{02}}\Biggl((R-1) y+2\sqrt{ l_{02}^2-s}\arctanh\left(\frac { y}{\sqrt{ l_{02}^2-s+i\epsilon}}\right)\nonumber\\
	&\hspace{5cm}+ y\ln\left( \frac{s+ y^2- l_{02}^2-i\epsilon}{\lambda^2}\right)\Biggr)_{ y=- l_{02}}^{ y= l_{02}}\,.
\end{align}
Here, the $\mathcal O(\eta)$ term of $1/(D-1)=\frac 13\left(1+\frac\eta3\right)+\mathcal O(\eta^2)$ combined with the pole in $R$ cancels the constant $-2/3$ of Eq.~(\ref{eq:master-integral-box-n1=2}); constant terms do not contribute to the imaginary part anyway.

Next, we extract the imaginary part of the potential at $q_0^2-\mathbf q^2=\mu^2$. For this, we use
\begin{align}
	\text{Im}\left(\ln \frac{s-i\epsilon}{\lambda^2}\right)&=-\pi\theta(-s)\,,\qquad\qquad\text{Im}\left( \ln\frac{-l_{02}^2+s+\infty-i\epsilon}{\lambda^2}\right)=0\,,\label{eq:im-ln}
\end{align}
while for the $\arctanh$ we first notice that there is no contribution for $l_{02}^2-s<0$, as
\begin{equation}
	\text{Im}\left(i\arctanh(i\alpha)\right)=0\,, \quad\text{ for } \alpha\in \mathbb{R}\,.
\end{equation}
Using $l_{02}^2-s>0$ and the $+i\epsilon$ prescription gives
\begin{align}
	\text{Im}\left(\arctanh\left(\frac{\infty}{\sqrt{l_{02}^2-s+i\epsilon}}\right)\right)&=-\frac \pi 2\theta(l_{02}^2-s)\,,\\	\text{Im}\left(\arctanh\left(\frac{-l_{02}}{\sqrt{l_{02}^2-s+i\epsilon}}\right)\right)&=\frac \pi 2\left(\theta(l_{02})-\theta(-l_{02})\right)\theta(s)\theta(l_{02}^2-s)\,.\label{eq:im-arctanh}
\end{align}
The imaginary part of the potential at $q_0^2-\mathbf q^2=\mu^2$ then reads
\begin{align}
	\text{Im}\left(\mathcal V_T^{\boxdiagram\,\text{irr}}\right)&=-\frac{1}{16\pi^2}\int_0^1dx\left(\pi\frac{l_{02}}{\sqrt{l_{02}^2-s}} \left(\theta(-l_{02})-\theta(l_{02})\right)\theta(s)\theta(l_{02}^2-s)-\pi \theta(-s) \right)\nonumber\\
	&=\frac{1}{16\pi}\int_0^1dx\left(\theta(-s)\left[ 1-\frac{\vert l_{02}\vert}{\sqrt{l_{02}^2-s}}\right] +\theta(l_{02}^2-s)\frac{\vert l_{02}\vert}{\sqrt{l_{02}^2-s}}\right)\,.
\end{align}
We numerically checked that this result indeed corresponds to the one in Sec.~\ref{sec:planar-box-tensor}.

Next, we study the total \boxdiagram diagram with at least one intermediate decuplet baryon. The potential reads
\begin{align}
	\mathcal V_T^{\boxdiagram\,\text{tot}}&=\lambda^4\int_0^1dx \frac{1}{\tilde l_{02}-\tilde l_{03}}\int \frac{d^{D-1}k}{(2\pi)^{D-1}}\frac{k^2}{D-1} \left(I(l_{02})+I(-l_{03})\right)\nonumber\\
	&=-\frac{1}{16\pi^2}\int_0^1dx\frac{1}{l_{02}-l_{03}}\nonumber\\
	&\qquad\times\left[ \int_{-l_{02}}^\infty dy\left(R+1+\ln\left(\frac{s+y^2-l_{02}^2-i\epsilon}{\lambda^2}\right)\right)\right.\nonumber\\
	&\qquad\quad\left. +\int_{l_{03}}^\infty dy\left(R+1+\ln\left(\frac{s+y^2-l_{03}^2-i\epsilon}{\lambda^2}\right)\right) \right]\nonumber\\
	&=-\frac{1}{16\pi^2}\int_0^1dx\frac{1}{l_{02}-l_{03}}\nonumber\\
	&\qquad\times\left[ \left\{(R-1)y+2\sqrt{ l_{02}^2-s}\arctanh\left(\frac { y}{\sqrt{ l_{02}^2-s+i\epsilon}}\right)\right.\right.\nonumber\\
	&\qquad\quad\left.\left.+y\ln\left( \frac{s+ y^2- l_{02}^2-i\epsilon}{\lambda^2}\right)\right\}_{ y=- l_{02}}^{ y= \infty}\right.\nonumber\\
	&\qquad\quad +\left\{(R-1)y+2\sqrt{ l_{03}^2-s}\arctanh\left(\frac { y}{\sqrt{ l_{03}^2-s+i\epsilon}}\right)\right.\nonumber\\
	&\qquad\quad\left.\left.+y\ln\left( \frac{s+ y^2- l_{03}^2-i\epsilon}{\lambda^2}\right)\right\}_{ y=l_{03}}^{ y= \infty} \right]\,,
\end{align}
which results in the following imaginary part of the potential at $q_0^2-\mathbf q^2=\mu^2$:
\begin{align}
	\text{Im}\left(\mathcal V_T^{\boxdiagram\,\text{tot}}\right)&=\frac{1}{16\pi}\int_0^1dx\frac{1}{l_{02}-l_{03}}\nonumber\\
	&\qquad\times\left[ \sqrt{l_{02}^2-s} \theta(l_{02}^2-s)(1+(\theta(l_{02})-\theta(-l_{02}))\theta(s))+l_{02}\theta(-s)\right.\nonumber\\
	&\qquad\quad\left.+\sqrt{l_{03}^2-s} \theta(l_{03}^2-s)(1+(\theta(-l_{03})-\theta(l_{03}))\theta(s))-l_{03}\theta(-s)\right]\nonumber\\
	&=\frac{1}{16\pi}\int_0^1dx\theta(-s)\left[1-\frac{\text{sgn}(l_{02})\sqrt{l_{02}^2-s}+\text{sgn}(-l_{03})\sqrt{l_{03}^2-s}}{l_{02}-l_{03}}\right]\nonumber\\
	&\quad+\frac{1}{16\pi}\int_0^1dx\frac{2\theta(l_{02})\theta(l_{02}^2-s)\sqrt{l_{02}^2-s}+2\theta(-l_{03})\theta(l_{03}^2-s)\sqrt{l_{03}^2-s}}{l_{02}-l_{03}}\,.\label{eq:ImV-box-dec}
\end{align}
Again, we numerically verified that this result coincides with the one in Sec.~\ref{sec:planar-box-tensor}.

\subsection{Central contribution}\label{sec:alternative-planar-box-central}
We now calculate the central potential of the \boxdiagram diagram. The spin structure reads
\begin{equation}
	\left[k^2+\tilde q^2(x^2-x)\right]^2+\frac{k^2}{D-1}\tilde q^2(1-2x)^2=k^4+k^2\tilde q^2\frac{1+10(x^2-x)}3+\tilde q^4(x^2-x)^2\,.
\end{equation}
Note that here we already set $D-1=3$, i.e., we omitted the $-\eta$ since it eventually does not contribute to the imaginary part of the potential. The central potential is
\begin{align}
	\mathcal V^{\boxdiagram}_C&= i\lambda^7\int_0^1dx\int\frac{dl_0}{2\pi}\int\frac{d^{D-1}k}{(2\pi)^{D-1}}\frac{ k^4+k^2\tilde q^2\frac{1+10(x^2-x)}3+\tilde q^4(x^2-x)^2}{\left[l_0^2-l_{01}^2+i\epsilon\right]^2(-l_0+l_{02}+i\epsilon)(l_0-l_{03}+i\epsilon)}\,.\label{eq:original-expression-V_C-planar-box-alternative}
\end{align}
We begin with the irreducible \boxdiagram diagram,
\begin{align}
	\mathcal V_C^{\boxdiagram\,\text{irr}}&=\lambda^6 \int_0^1dx \frac{\partial}{\partial \tilde l_{02}}\int \frac{d^{D-1}k}{(2\pi)^{D-1}}\left(k^4+k^2\tilde q^2\frac{1+10(x^2-x)}3+\tilde q^4(x^2-x)^2\right)\nonumber\\
	&\hspace{2cm}\times\frac 12 \left(I(l_{02})-I(-l_{02})\right)\,,
\end{align}
where the definition of $I(l_{02})$ can be found in Eq.~(\ref{eq:dl_0-integration-performed}). Next, we perform the $d^{D-1}k$ integration with Eqs.~(\ref{eq:master-integral-box}) to~(\ref{eq:master-integral-box-n1=4}). Here, terms that lead to vanishing imaginary parts are denoted by $+\cdots$. Then
\begin{align}
	\mathcal V_C^{\boxdiagram\,\text{irr}}&=\frac {\lambda^2}{\pi^2}\frac 34\int_0^1dx\frac 12 \frac{\partial}{\partial \tilde l_{02}}\left( \int_{-\tilde l_{02}}^\infty d\tilde y-\int_{\tilde l_{02}}^\infty d\tilde y \right)\left(\frac 58\ln(\tilde s'-i\epsilon)\tilde s'\right.\nonumber\\
	&\hspace{2cm}\left.-\frac 14\frac{\tilde q^2(1+10(x^2-x))}3\ln(\tilde s'-i\epsilon)+\frac 16 \frac{\tilde q^4(x^2-x)^2}{\tilde s'-i\epsilon}+\cdots \right)\,.
\end{align}
For the following $dy$ integration, we again only keep the relevant terms, which give non-vanishing contributions to the spectral function. They are
\begin{align}
	\int dy \ln\left(\frac{s'-i\epsilon}{\lambda^2}\right)s'&=-\frac 43\left(\sqrt{l_{02}^2-s}\right)^3 \arctanh\left(\frac y{\sqrt{l_{02}^2-s+i\epsilon}}\right)\nonumber\\
	&\qquad-\frac y3\left(3l_{02}^2-3s-y^2\right)\ln\left(\frac{-l_{02}^2+s+y^2-i\epsilon}{\lambda^2}\right)+\cdots\,,\\
	\int dy \ln\left(\frac{s'-i\epsilon}{\lambda^2}\right)&=2\sqrt{l_{02}^2-s} \arctanh\left(\frac y{\sqrt{l_{02}^2-s+i\epsilon}}\right)\nonumber\\
	&\qquad+y\ln\left(\frac{-l_{02}^2+s+y^2-i\epsilon}{\lambda^2}\right)+\cdots\,,\\
	\int dy\frac 1{s'-i\epsilon}&=-\frac 1{\sqrt{l_{02}^2-s}}\arctanh\left(\frac y{\sqrt{l_{02}^2-s+i\epsilon}}
	\right)\,.
\end{align}
Consequently,
\begin{align}
	\mathcal V_C^{\boxdiagram\,\text{irr}}&=\frac {1}{\pi^2}\frac 34\int_0^1dx \frac 12\frac{\partial}{\partial l_{02}}\left\{ \arctanh\left(\frac y{\sqrt{l_{02}^2-s+i\epsilon}}\right)\right.\nonumber\\
	&\qquad\times\left[\frac 58 \left(-\frac 43\left(\sqrt{l_{02}^2-s}\right)^3\right)-\frac{\mathbf q^2}{12}\left(1+10(x^2-x)\right)2\sqrt{l_{02}^2-s}\right.\nonumber\\
	&\qquad\quad\left.+\frac{\mathbf q^4}6(x^2-x)^2\frac {-1}{\sqrt{l_{02}^2-s}}\right]\nonumber\\
	&\qquad +\ln\left(\frac{-l_{02}^2+s+y^2-i\epsilon}{\lambda^2}\right)\left[ \frac 58\left(-\frac y3\right)\left(3l_{02}^2-3s-y^2\right)\right.\nonumber\\
	&\qquad\quad\left.\left. -\frac{\mathbf q^2}{12}\left(1+10(x^2-x)\right)y\right] +\cdots \right\}_{y=-l_{02}}^{y=l_{02}}\,,
\end{align}
which, after taking the derivative, reduces to
\begin{align}
	\mathcal V_C^{\boxdiagram\,\text{irr}}&=\frac {1}{\pi^2}\frac 34\int_0^1dx\left\{
	- l_{02} \arctanh\left(\frac {l_{02}}{\sqrt{l_{02}^2-s+i\epsilon}}\right)\right.\nonumber\\
	&\qquad\times\left[ \frac 52\sqrt{l_{02}^2-s} +\frac{\mathbf q^2(1+10(x^2-x))}{6\sqrt{l_{02}^2-s}} -\frac{\mathbf q^4(x^2-x)^2}{6\left(\sqrt{l_{02}^2-s}\right)^3} \right]-\frac{\mathbf q^4(x^2-x)^2}{6(l_{02}^2-s)}\nonumber\\
	&\qquad -\left.\ln\left(\frac{s-i\epsilon}{\lambda^2}\right)\left[\frac 5{24}\left(6l_{02}^2-3s\right)+\frac{\mathbf q^2(1+10(x^2-x))}{12}\right]+\cdots\right\}\,.\label{eq:VCirr-see-where-problematic}
\end{align}

Next, we calculate the imaginary part of this potential at analytically continued momenta $q^2\rightarrow\mu^2+i\epsilon$. Ideally, we would like to do this by reusing the formulae of Sec.~\ref{sec:alternative-planar-box-tensor}. There, we first took the imaginary part of the potential and used the resulting formulae to limit the $dx$ integration. Finally, we could simply compute the remaining $dx$ integration numerically. While this procedure works well for most terms in Eq.~(\ref{eq:VCirr-see-where-problematic}), it cannot be applied to the term proportional to $\left(\sqrt{l_{02}^2-s}\right)^{-3}$. Clearly, we expect a singularity to appear at $l_{02}^2-s=0$.

To better understand this, we first study the term with $1/\sqrt{l_{02}^2-s}$ more closely. Here, no divergences appear since
\begin{align}
	&\frac 1{\sqrt{l_{02}^2-s}}\left.\arctanh\left(\frac{l_{02}}{\sqrt{l_{02}^2-s}}\right)\right\vert_{q^2\rightarrow \mu^2+i\epsilon}\nonumber\\
	&\quad=\left(\frac P{\text{Re}(l_{02}^2-s)}-i\pi \delta_\epsilon(\text{Re}(l_{02}^2-s))\right)\left.\sqrt{l_{02}^2-s}\arctanh\left(\frac{l_{02}}{\sqrt{l_{02}^2-s}}\right)\right\vert_{q^2\rightarrow \mu^2+i\epsilon}\,,
\end{align}
where $P$ denotes the principal value prescription and $\delta_\epsilon(x)=(1/\pi)\epsilon/(\epsilon^2+x^2)$ is the Lorentzian smeared form of the delta function. For $\epsilon=0$, we clearly do not encounter any divergence at $l_{02}^2-s=0$. On the other hand, for the term $\left(\sqrt{l_{02}^2-s}\right)^{-3}$,
\begin{align}
	&\frac 1{\left(\sqrt{l_{02}^2-s}\right)^3}\left.\arctanh\left(\frac{l_{02}}{\sqrt{l_{02}^2-s}}\right)\right\vert_{q^2\rightarrow \mu^2+i\epsilon}\nonumber\\
	&\quad=\left(\frac P{\text{Re}(l_{02}^2-s)}-i\pi \delta_\epsilon(\text{Re}(l_{02}^2-s))\right)\left.\frac1{\sqrt{l_{02}^2-s}}\arctanh\left(\frac{l_{02}}{\sqrt{l_{02}^2-s}}\right)\right\vert_{q^2\rightarrow \mu^2+i\epsilon}\,.
\end{align}
Here, we in fact observe a divergence coming from the delta function and the remaining $1/\sqrt{l_{02}^2-s}$ when setting $\epsilon=0$. This does not, however, pose a problem: the $x$ integral of the complete term has a finite limit for $\epsilon\rightarrow0^+$. We therefore evaluate it at small finite $\epsilon$ and extrapolate to $\epsilon\rightarrow0^+$; close to the normal threshold, very small values of $\epsilon$ are needed.

Consequently, we keep this term separately, together with the term $\mathbf q^4(x^2-x)^2/(6(l_{02}^2-s))\rightarrow(\mu^2-q_0^2)^2(x^2-x)^2/(6(l_{02}^2-s))$ as both originate from the same term before taking the derivative. Then
\begin{align}
	\text{Im}\left(\mathcal V_{C}^{\boxdiagram\,\text{irr}}\right)&=\frac{3}{4\pi}\int_0^1dx\left\{ \frac{\vert l_{02}\vert}2\theta(s)\theta(l_{02}^2-s)\right.\nonumber\\
	&\qquad\times\left[ \frac 52\sqrt{l_{02}^2-s}+\frac{(q_0^2-\mu^2)(1+10(x^2-x))}{6\sqrt{l_{02}^2-s}}\right]\nonumber\\
	&\qquad\left.+\theta(-s)\left[\frac 54l_{02}^2-\frac 58s+\frac{(q_0^2-\mu^2)(1+10(x^2-x))}{12} \right] \right\}\nonumber\\
	&\quad+\frac 1{8\pi^2}\text{Im}\left(\int_0^1dx\frac{(q_0^2-\mu^2)^2(x^2-x)^2}{l_{02}^2-s}\right.\nonumber\\
	&\qquad\quad\times\left.\left[ \frac{l_{02}}{\sqrt{l_{02}^2-s}}\arctanh\left(\frac{l_{02}}{\sqrt{l_{02}^2-s}}\right)-1\right]\right)\nonumber\\
	&=\frac{1}{16\pi}\int_0^1dx\theta(-s)\left[ 15 l_{02}^2-\frac {15}2s+(q_0^2-\mu^2)(1+10(x^2-x))\right.\nonumber\\
	&\hspace{2cm}\left.-15\vert l_{02}\vert \sqrt{l_{02}^2-s}-\vert l_{02}\vert\frac{(q_0^2-\mu^2)(1+10(x^2-x))}{ \sqrt{l_{02}^2-s}}\right]\nonumber\\
	&\quad+\frac{1}{16\pi}\int_0^1dx\theta(l_{02}^2-s)\vert l_{02}\vert\nonumber\\
	&\qquad\quad\times\left[ 15 \sqrt{l_{02}^2-s}+\frac{(q_0^2-\mu^2)(1+10(x^2-x))}{ \sqrt{l_{02}^2-s}}\right]\nonumber\\
	&\quad+\frac 1{8\pi^2}\text{Im}\left(\int_0^1dx\frac{(q_0^2-\mu^2)^2(x^2-x)^2}{l_{02}^2-s}\right.\nonumber\\
	&\qquad\quad\times\left.\left[ \frac{l_{02}}{\sqrt{l_{02}^2-s}}\arctanh\left(\frac{l_{02}}{\sqrt{l_{02}^2-s}}\right)-1\right]\right)\,,\label{eq:Vboxirr-alternative}
\end{align}
where we need to evaluate the last term at $\mu+i\epsilon$ in the limit of $\epsilon\rightarrow0$. Eventually, the last term will give us contributions to both the normal and anomalous parts of the potential. Since this term requires special treatment, we also computed it in two other ways. In fact, we find that the results do not depend on the order in which we perform the integrations, derivatives, and taking of the imaginary part. One option is to perform the $\partial /\partial \delta_1$ derivative\footnote{Since $l_{02}=\delta_1+q_0x$ and $s$ does not depend on $\delta_1$, we can replace $\partial /\partial l_{02}$ with $\partial/\partial\delta_1$.} in the last step, after taking the imaginary part. We further verified that taking the imaginary part of the original expression in Eq.~(\ref{eq:original-expression-V_C-planar-box-alternative}) with the $dl_0$ integration performed via the residue theorem and the $d^3\mathbf l$ integration performed numerically gives the same result.

Altogether, we verified that the normal and anomalous parts yield the same results as in Sec.~\ref{sec:planar-box-central}. Notice that although the last term in Eq.~(\ref{eq:Vboxirr-alternative}) contributes to both the normal and anomalous parts, we can nevertheless separate the corresponding contributions. For $l_{02}=0$, there is no anomalous contribution, and the last term contributes only to the normal part, through $\text{Im}\,1/(s-i\epsilon)=\pi\delta(s)$. For $l_{02}\neq 0$, we do the following. We pull out a term proportional to $\theta(-s)$ from the last two lines in Eq.~(\ref{eq:Vboxirr-alternative}), and use standard methods to extract the imaginary part since we do not run into the singularity at $l_{02}^2-s=0$ for the term proportional to $\theta(-s)$. This term is then, by definition, a part of the normal contribution, and the complete imaginary part of the planar box reads
\begin{align}
	\text{Im}\left(\mathcal V_{C}^{\boxdiagram\,\text{irr}}\right)
	&=\frac{1}{16\pi}\int_0^1dx\theta(-s)\left[ 15 l_{02}^2-\frac {15}2s+(q_0^2-\mu^2)(1+10(x^2-x))\right.\nonumber\\
	&\hspace{2cm}-15\vert l_{02}\vert \sqrt{l_{02}^2-s}-\vert l_{02}\vert\frac{(q_0^2-\mu^2)(1+10(x^2-x))}{ \sqrt{l_{02}^2-s}}\nonumber\\
	&\hspace{2cm}\left.+ \vert l_{02}\vert \frac{(q_0^2-\mu^2)^2(x^2-x)^2}{\left(\sqrt{l_{02}^2-s}\right)^3} \right]\nonumber\\
	&\quad+\frac{1}{16\pi}\int_0^1dx\theta(l_{02}^2-s)\vert l_{02}\vert\nonumber\\
	&\qquad\quad\times\left[ 15 \sqrt{l_{02}^2-s}+\frac{(q_0^2-\mu^2)(1+10(x^2-x))}{ \sqrt{l_{02}^2-s}}\right]\nonumber\\
	&\quad+\frac 1{8\pi^2}\text{Im}\left(\int_0^1dx\frac{(q_0^2-\mu^2)^2(x^2-x)^2}{l_{02}^2-s}\right.\nonumber\\
	&\qquad\quad\times\left.\left[ \frac{l_{02}}{\sqrt{l_{02}^2-s}}\arctanh\left(\frac{l_{02}}{\sqrt{l_{02}^2-s}}\right)-1\right]\right)\nonumber\\
	&\quad -\frac 1{16\pi}\int_0^1dx\theta(-s)\vert l_{02}\vert \frac{(q_0^2-\mu^2)^2(x^2-x)^2}{\left(\sqrt{l_{02}^2-s}\right)^3}\,,
\end{align}
where the first integral (proportional to $\theta(-s)$) is the normal contribution, while the remaining three terms form the anomalous contribution. The term containing the explicit imaginary part must be evaluated at $\mu+i\epsilon$ in the limit $\epsilon\rightarrow0^+$.

Next, we calculate the total \boxdiagram diagram for the case of at least one intermediate decuplet baryon. The resulting potential reads
\begin{align}
	\mathcal V_C^{\boxdiagram\,\text{tot}}&=\lambda^7\int_0^1dx \int \frac{d^{D-1}k}{(2\pi)^{D-1}}\left(k^4+k^2\tilde q^2\frac{1+10(x^2-x)}3+\tilde q^4(x^2-x)^2\right)\nonumber\\
	&\qquad\times\frac 1{l_{02}-l_{03}} \left(I(l_{02})+I(-l_{03})\right)\nonumber\\
	&=
	\frac {1}{\pi^2}\frac 34\int_0^1\frac{ dx }{l_{02}-l_{03}}\Bigg\{\Bigg[ \arctanh\left(\frac y{\sqrt{l_{02}^2-s+i\epsilon}}\right)\nonumber\\
	&\qquad\times\left[\frac 58 \left(-\frac 43\left(\sqrt{l_{02}^2-s}\right)^3\right)-\frac{(q_0^2-\mu^2)}{12}\left(1+10(x^2-x)\right)2\sqrt{l_{02}^2-s}\right.\nonumber\\
	&\qquad\quad\left.+\frac{(q_0^2-\mu^2)^2}6(x^2-x)^2\frac {-1}{\sqrt{l_{02}^2-s}}\right]\nonumber\\
	&\qquad +\ln\left(\frac{-l_{02}^2+s+y^2-i\epsilon}{\lambda^2}\right)\left[ \frac 58\left(-\frac y3\right)\left(3l_{02}^2-3s-y^2\right)\right.\nonumber\\
	&\qquad\quad\left. -\frac{(q_0^2-\mu^2)}{12}\left(1+10(x^2-x)\right)y\right] +\cdots \Bigg]_{y=-l_{02}}^{y=\infty}\nonumber\\
	&\qquad +\quad \left( \text{same, but } l_{02}\rightarrow -l_{03}\right)\Bigg\}\,.
\end{align}
Using the same techniques as above, the imaginary part is found to be
\begin{align}
	\text{Im}\left(\mathcal V_C^{\boxdiagram\,\text{tot}}\right)&=\frac{3}{4\pi}\int_0^1\frac{dx}{l_{02}-l_{03}}\Bigg\{ \frac{\theta(l_{02}^2-s)}2\left( 1+(\theta(l_{02})-\theta(-l_{02}))\theta(s)\right)\nonumber\\
	&\qquad\times\left[ \frac 56 \left(\sqrt{l_{02}^2-s}\right)^3+\frac{(q_0^2-\mu^2)}6(1+10(x^2-x))\sqrt{l_{02}^2-s}\right.\nonumber\\
	&\qquad\quad\left.+\frac{(q_0^2-\mu^2)^2(x^2-x)^2}{6\sqrt{l_{02}^2-s}}\right]\nonumber\\
	&\qquad+\theta(-s)l_{02}\left( \frac 5{24}(2l_{02}^2-3s)+\frac{(q_0^2-\mu^2)}{12}(1+10(x^2-x))\right)\nonumber\\
	&\qquad+\quad(\text{same, but }l_{02}\rightarrow-l_{03})\Bigg\}\nonumber\\
	&=\frac{1}{16\pi}\int_0^1dx\Bigg\{ \theta(-s)\left(-\frac{15}2s+(q_0^2-\mu^2)(1+10(x^2-x))\right.\nonumber\\
	&\qquad\quad\left.+5l_{02}^2+5 l_{02}l_{03}+5l_{03}^2\right)\nonumber\\
	&\qquad+\frac{-\text{sgn}(l_{02})\theta(-s)+2\theta(l_{02})\theta(l_{02}^2-s)}{l_{02}-l_{03}}\Bigg( 5\left(\sqrt{l_{02}^2-s}\right)^3\nonumber\\
	&\qquad\quad+(q_0^2-\mu^2)\sqrt{l_{02}^2-s}(1+10(x^2-x))+\frac{(q_0^2-\mu^2)^2(x^2-x)^2}{\sqrt{l_{02}^2-s}}\Bigg)\nonumber\\
	&\qquad+\frac{-\text{sgn}(-l_{03})\theta(-s)+2\theta(-l_{03})\theta(l_{03}^2-s)}{l_{02}-l_{03}}\Bigg( 5\left(\sqrt{l_{03}^2-s}\right)^3\nonumber\\
	&\qquad\quad+(q_0^2-\mu^2)\sqrt{l_{03}^2-s}(1+10(x^2-x))+\frac{(q_0^2-\mu^2)^2(x^2-x)^2}{\sqrt{l_{03}^2-s}}\Bigg)\Bigg\}\,.
\end{align}
Again, we numerically verified that this result is in agreement with our expressions in Sec.~\ref{sec:planar-box-central}.
\section{Alternative calculation of the crossed box diagram}\label{sec:crossed-box-alternative}

In this appendix, we present an alternative calculation of the kinematic crossed box diagram using straightforward Feynman rules, in order to verify the spectral functions obtained from the Cutkosky-cutting-rule-based calculation in Sec.~\ref{sec:crossed-box-kinematics}. After setting the stage for the alternative calculation, we show the results for the tensor and spin-spin potential in Sec.~\ref{sec:alternative-crossed-box-tensor} and for the central contribution in Sec.~\ref{sec:alternative-crossed-box-central}.

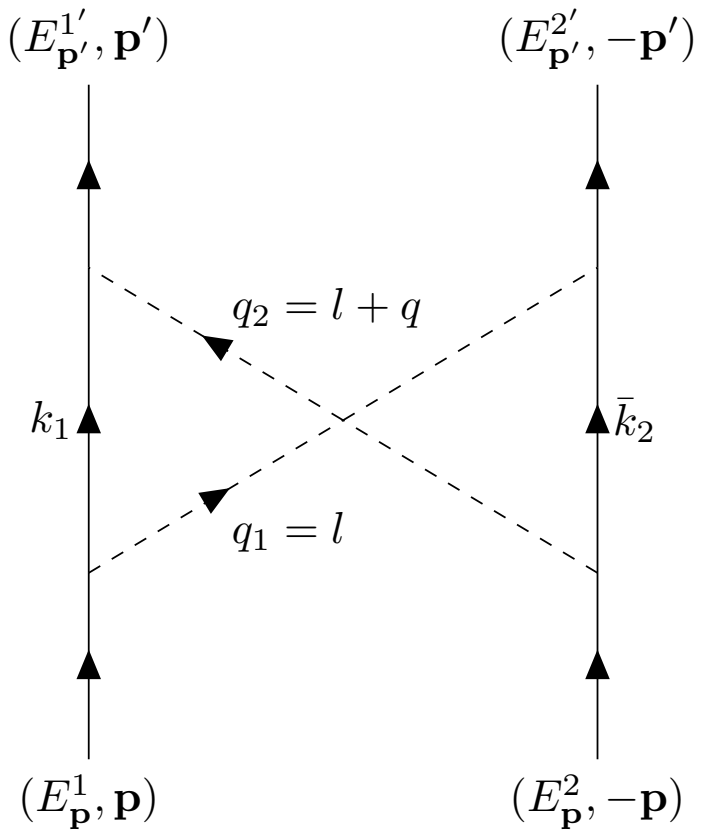
\begin{figure}
	\centering
	\resizebox{0.365\linewidth}{!}{\begin{tikzpicture}
		\begin{feynman}
			\def \l{3cm}
			\def\o{4.cm}
			\def\oo{2cm}
			\def\u{1.2cm}
			\vertex at (0,-\l) (ld){$(E_\mathbf{p}^1,\mathbf{p})$};
			\vertex at (0,0) (lm);
			\vertex at (0,\l) (lu){$(E_{\mathbf{p}'}^{1'},\mathbf{p}')$} ;
			\vertex at (\o,-\l) (rd){$(E_{\mathbf{p}}^{2},-\mathbf{p})$} ;
			\vertex at (\o,0) (rm);
			\vertex at (\o,\l) (ru){$(E_{\mathbf{p}'}^{2'},-\mathbf{p}')$} ;
			\vertex at (0,-\u) (ldm);
			\vertex at (0,\u) (lum);
			\vertex at (\o,\u) (rum);
			\vertex at (\o,-\u) (rdm);
			\vertex at (\oo,0) (m);
			\diagram* {
				(ld)--[fermion](ldm),
				(ldm)--[fermion,edge label=$k_1$](lum),
				(lum)--[fermion](lu),
				(rd)--[fermion](rdm),
				(rdm)--[fermion,edge label'=$\bar k_2$](rum),
				(rum)--[fermion](ru),
				(rdm)--[scalar] (m),
				(m)--[charged scalar,edge label'={$q_2=l+q$}](lum),
				(ldm)--[charged scalar,edge label'={$q_1=l$}](m),
				(m)--[scalar](rum),
			};
		\end{feynman}
	\end{tikzpicture}}
	\caption{Two-meson exchange \crossedboxdiagram crossed box diagram with momenta of the respective particles.}
	\label{fig:feynman-diagram-crossed-box}
\end{figure}

The kinematic structure of the crossed box diagram is shown in Fig.~\ref{fig:feynman-diagram-crossed-box}. Using Feynman rules, we obtain
\begin{align}
	\mathcal V^{\crossedboxdiagram}&= i\int\frac{d^4l}{(2\pi)^4}\bar u_1(\mathbf{p'})(-\slashed q_2)\gamma_5i\frac{\slashed k_1+m_{1I}}{k_1^2-m_{1I}^2+i\epsilon}\slashed q_1\gamma_5u_1(\mathbf{p})\frac i{q_1^2-M_1^2+i\epsilon}\nonumber\\
	&\qquad\qquad\times \bar u_2(-\mathbf{p'})(-\slashed q_1)\gamma_5i\frac{\slashed{\bar k}_2+m_{2I}}{\bar k_2^2-m_{2I}^2+i\epsilon}\slashed q_2\gamma_5u_2(-\mathbf{p})\frac i{q_2^2-M_2^2+i\epsilon}\,,
\end{align}
where the momenta of the exchanged mesons are $q_1=l$ and $q_2=l+q$, and their masses are $M_1$ and $M_2$, respectively. The intermediate baryon momentum at the left leg is $k_1=(E_{\mathbf{p}}^1-l_0,\mathbf{p}-\mathbf{l})$, while for the right baryon leg we have $\bar k_2=(E_{\mathbf{p}}^2-l_0-q_0,-\mathbf{p}-\mathbf{q}-\mathbf{l})$.

Again, extensive parts of the calculation of the \crossedboxdiagram are analogous to the \boxdiagram, see Appendix~\ref{sec:planar-box-alternative}. After performing a $1/m$ expansion of the spin structure, see Eq.~(\ref{eq:1/m-expansion-spin-structure-box}), introducing the Feynman parameter $x$ and shifting the loop momentum as in Appendix~\ref{sec:planar-box-alternative}, we find the spin structure
\begin{gather}
	\left(\mathbf l^2+\mathbf q^2(x^2-x)+\mathbf l\cdot \mathbf q (1-2x)+i(\mathbf q\times\mathbf l)\cdot \boldsymbol{\sigma_1}\right)\nonumber\\
	\times\left(\mathbf l^2+\mathbf q^2(x^2-x)+\mathbf l\cdot \mathbf q (1-2x)-i(\mathbf q\times\mathbf l)\cdot \boldsymbol{\sigma_2}\right)\,.
\end{gather}
This differs from the spin structure of the planar box only by the replacement $\boldsymbol{\sigma_2}\rightarrow-\boldsymbol{\sigma_2}$. Using Eqs.~(\ref{eq:box-simplification-for-spin-structure-beginning}) to (\ref{eq:box-simplification-for-spin-structure-end}) yields
\begin{align}
	\mathcal V^{\crossedboxdiagram}&= i\lambda^7\int_0^1dx\int\frac{dl_0}{2\pi}\int\frac{d^{D-1}k}{(2\pi)^{D-1}}\nonumber\\
	&\hspace{1cm}\times\frac{\left[k^2+\tilde q^2(x^2-x)\right]^2+\frac{k^2}{D-1}\left[\tilde q^2(1-2x)^2-(\mathbf{\tilde q}\cdot \boldsymbol{\sigma_1})(\mathbf{\tilde q}\cdot \boldsymbol{\sigma_2}) +\tilde q^2\boldsymbol{\sigma_1}\cdot\boldsymbol{\sigma_2}\right]}{\left[l_0^2-l_{01}^2+i\epsilon\right]^2(-l_0+l_{02}+i\epsilon)(-l_0+l_{03}+i\epsilon)}\label{eq:v-crossed-box}\,,
\end{align}
where now $l_{03}=\delta_2-q_0+q_0x$. With $l_{02}=\delta_1+q_0x$, we have to distinguish between $l_{02}-l_{03}=\delta_1-\delta_2+q_0$ being zero or not. For $l_{02}-l_{03}=0$, denoted by $\crossedboxdiagram\,(=)$, we reexpress the baryon propagators as
\begin{equation}
	\frac 1{(-l_0+l_{02}+i\epsilon)(-l_0+l_{03}+i\epsilon)}=\frac 1{(-l_0+l_{02}+i\epsilon)^2}=-\frac\partial{\partial l_{02}} \frac 1{-l_0+l_{02}+i\epsilon}\,,
\end{equation}
while for the general case $l_{02}-l_{03}\neq0$, denoted by $\crossedboxdiagram\,(\neq)$, we use partial fraction decomposition
\begin{equation}
	\frac 1{(-l_0+l_{02}+i\epsilon)(-l_0+l_{03}+i\epsilon)}=\frac 1{l_{02}-l_{03}}\left(-\frac 1{-l_0+l_{02}+i\epsilon}+\frac 1{-l_0+l_{03}+i\epsilon}\right)\,.\label{eq:cbox-partial-fraction}
\end{equation}

Next, we use Eq.~(\ref{eq:dl_0-integration-performed}) to perform the $dl_0$ integration while joining the meson propagators with the baryon propagator with a Feynman parameter $y$. We further need our master integral for the dimensional regularization, Eq.~(\ref{eq:master-integral-box}).
%%%%%%%%%%%%%%%%%%%%%%%%%%%%%%%%%%%%
%%%%%%%%%%%%%%%%%%%%%%%%%%%%%%%%%%%%
\subsection{Tensor and spin-spin contribution}\label{sec:alternative-crossed-box-tensor}
The tensor potential is obtained through
\begin{align}
	\mathcal V^{\crossedboxdiagram}_T&= i\lambda^5\int_0^1dx\int\frac{dl_0}{2\pi}\int\frac{d^{D-1}k}{(2\pi)^{D-1}}\nonumber\\
	&\hspace{1cm}\times\frac{-\frac{k^2}{D-1}}{\left[l_0^2-l_{01}^2+i\epsilon\right]^2(-l_0+l_{02}+i\epsilon)(-l_0+l_{03}+i\epsilon)}\,,\label{eq:cbox-tensor-start}
\end{align}
while the spin-spin potential is related to it via $\mathcal V_S=-\mathbf q^2\mathcal V_T$. In the subsequent calculations, we closely follow Sec.~\ref{sec:alternative-planar-box-tensor}.

As discussed above, we distinguish between the cases $l_{02}=l_{03}$ and $l_{02}\neq l_{03}$. In the first case, we have to solve
\begin{align}
	\mathcal V_T^{\crossedboxdiagram\,(=)}&=\lambda^4\int_0^1dx\left(-\frac{\partial}{\partial \tilde l_{02}}\right)\int \frac{d^{D-1}k}{(2\pi)^{D-1}}\frac{-k^2}{D-1}I(l_{02})\nonumber\\
	&=-\frac{1}{16\pi^2}\int_0^1dx\frac\partial{\partial l_{02}}\int_{-l_{02}}^\infty dy \left(R+1+\ln\left(\frac{s+y^2-l_{02}^2-i\epsilon}{\lambda^2}\right)\right)\nonumber\\
	&=-\frac{1}{16\pi^2}\int_0^1dx\frac\partial{\partial l_{02}} \left\{(R-1)y+2\sqrt{ l_{02}^2-s}\arctanh\left(\frac { y}{\sqrt{ l_{02}^2-s+i\epsilon}}\right)\right.\nonumber\\
	&\hspace{6cm}\left.+y\ln\left( \frac{s+ y^2- l_{02}^2-i\epsilon}{\lambda^2}\right)\right\}_{ y=- l_{02}}^{ y= \infty}\,.
\end{align}
The corresponding imaginary part at $q_0^2-\mathbf q^2=\mu^2$ reads
\begin{align}
	\text{Im}\left(\mathcal V_T^{\crossedboxdiagram\,(=)}\right)&=\frac{1}{16\pi}\int_0^1dx\left[\frac{l_{02}}{\sqrt{l_{02}^2-s}}\theta(l_{02}^2-s)(1+(\theta(l_{02})-\theta(-l_{02}))\theta(s)) +\theta(-s)\right]\nonumber\\
	&=\frac{1}{16\pi}\int_0^1dx\left(\theta(-s)\left[1-\frac{\vert l_{02}\vert}{\sqrt{l_{02}^2-s}}\right]+2\theta(l_{02})\theta(l_{02}^2-s)\frac{l_{02}}{\sqrt{l_{02}^2-s}}\right)\,.\label{eq:ImV-cbox-eq}
\end{align}
Next, we focus on the case $l_{02}\neq l_{03}$, for which we find
\begin{align}
	\mathcal V_T^{\crossedboxdiagram\,(\neq)}&=\lambda^4\int_0^1dx\frac 1{\tilde l_{02}-\tilde l_{03}}\int \frac{d^{D-1}k}{(2\pi)^{D-1}}\frac{-k^2}{D-1}\left(-I(l_{02})+I(l_{03})\right)\,.
\end{align}
Comparing with \boxdiagram for intermediate decuplet baryons, we can immediately read off the result: $I(l_{02})+I(-l_{03})$ for \boxdiagram must be replaced with $-I(l_{02})+I(l_{03})$, and we pick up a global minus sign from the tensor spin structure, cf.\ Eq.~(\ref{eq:cbox-tensor-start}). Then, comparing to the first equality in Eq.~(\ref{eq:ImV-box-dec}), we obtain
\begin{align}
	\text{Im}\left(\mathcal V_T^{\crossedboxdiagram\,(\neq)}\right)&=\frac{1}{16\pi}\int_0^1dx\frac{-1}{l_{02}-l_{03}}\nonumber\\
	&\quad\times\left[- \sqrt{l_{02}^2-s} \theta(l_{02}^2-s)(1+(\theta(l_{02})-\theta(-l_{02}))\theta(s))-l_{02}\theta(-s)\right.\nonumber\\
	&\hspace{1cm}\left.+\sqrt{l_{03}^2-s} \theta(l_{03}^2-s)(1+(\theta(l_{03})-\theta(-l_{03}))\theta(s))+l_{03}\theta(-s)\right]\nonumber\\
	&=\frac{1}{16\pi}\int_0^1dx\theta(-s)\left[1-\frac{\text{sgn}(l_{02})\sqrt{l_{02}^2-s}-\text{sgn}(l_{03})\sqrt{l_{03}^2-s}}{l_{02}-l_{03}}\right]\nonumber\\
	&\quad+\frac{1}{16\pi}\int_0^1dx\frac{2\theta(l_{02})\theta(l_{02}^2-s)\sqrt{l_{02}^2-s}-2\theta(l_{03})\theta(l_{03}^2-s)\sqrt{l_{03}^2-s}}{l_{02}-l_{03}}\,.\label{eq:ImV-cbox-neq}
\end{align}
It is straightforward to show that, in the limit $l_{03}\rightarrow l_{02}$, this result reduces to Eq.~(\ref{eq:ImV-cbox-eq}). Using $\text{sgn}(l_{02})=\theta(l_{02})- \theta(-l_{02})$, we find
\begin{align}
	\lim\limits_{l_{03}\rightarrow l_{02}}&\Bigg[\frac{-\theta(-s)\left(\text{sgn}(l_{02})\sqrt{l_{02}^2-s}-\text{sgn}(l_{03})\sqrt{l_{03}^2-s}\right)}{l_{02}-l_{03}}\nonumber\\
	&\qquad+\frac{2\theta(l_{02})\theta(l_{02}^2-s)\sqrt{l_{02}^2-s}-2\theta(l_{03})\theta(l_{03}^2-s)\sqrt{l_{03}^2-s}}{l_{02}-l_{03}}\Bigg]\nonumber\\
	&=\frac{\partial}{\partial l_{02}}\left(-\theta(-s)(\theta(l_{02})- \theta(-l_{02}))\sqrt{l_{02}^2-s}+2\theta(l_{02})\theta(l_{02}^2-s)\sqrt{l_{02}^2-s}\right)\nonumber\\
	&=-2\sqrt{l_{02}^2-s}\theta(-s)\delta(l_{02})-\theta(-s)\frac{\vert l_{02}\vert}{\sqrt{l_{02}^2-s}}\nonumber\\
	&\qquad\quad+4l_{02}\sqrt{l_{02}^2-s}\delta(l_{02}^2-s)\theta(l_{02})+2\sqrt{l_{02}^2-s}\theta(-s)\delta(l_{02})\nonumber\\
	&\qquad\quad+2\frac{l_{02}}{\sqrt{l_{02}^2-s}}\theta(l_{02})\theta(l_{02}^2-s)\nonumber\\
	&=-\theta(-s)\frac{\vert l_{02}\vert}{\sqrt{l_{02}^2-s}}+2\theta(l_{02})\theta(l_{02}^2-s)\frac{l_{02}}{\sqrt{l_{02}^2-s}}\,.
\end{align}
We numerically verified that the results of this subsection agree with those of Sec.~\ref{sec:crossed-box-tensor}. For this, we used the relation $q_0=-\delta m$.

%%%%%%%%%%%%%%%%%%%%%%%%%%%%%%%%%%%%
%%%%%%%%%%%%%%%%%%%%%%%%%%%%%%%%%%%%
\subsection{Central contribution}\label{sec:alternative-crossed-box-central}

We now turn to the central potential of the \crossedboxdiagram, starting from
\begin{align}
	\mathcal V^{\crossedboxdiagram}_C&= i\lambda^7\int_0^1dx\int\frac{dl_0}{2\pi}\int\frac{d^{D-1}k}{(2\pi)^{D-1}}\nonumber\\
	&\hspace{1cm}\times\frac{k^4+k^2\tilde q^2\frac{1+10(x^2-x)}3+\tilde q^4(x^2-x)^2}{\left[l_0^2-l_{01}^2+i\epsilon\right]^2(-l_0+l_{02}+i\epsilon)(-l_0+l_{03}+i\epsilon)}\,.
\end{align}
Unlike in Sec.~\ref{sec:alternative-crossed-box-tensor}, we start with the case $l_{02}\neq l_{03}$ and then take the limit $l_{03}\rightarrow l_{02}$. Since the baryon propagators are decomposed as in Eq.~(\ref{eq:cbox-partial-fraction}), the corresponding imaginary part can be obtained from the total \boxdiagram with intermediate decuplet excitations (see Sec.~\ref{sec:alternative-planar-box-central}) by the following replacements. We multiply the $l_{02}$ term by $-1$ and replace $-l_{03}\rightarrow l_{03}$ in the $l_{03}$ term, i.e., $I(l_{02})+I(-l_{03})\rightarrow-I(l_{02})+I(l_{03})$ as in Sec.~\ref{sec:alternative-crossed-box-tensor}. Unlike for the tensor contribution, no global sign appears, since the central spin structure is the same as for the planar box. Then
\begin{align}
	\text{Im}\left(\mathcal V_C^{\crossedboxdiagram\,(\neq)}\right)&=\frac{1}{16\pi}\int_0^1dx\Bigg\{\nonumber\\
	&\quad \theta(-s)\left(\frac{15}2s-(q_0^2-\mu^2)(1+10(x^2-x))-5l_{02}^2-5 l_{02}l_{03}-5l_{03}^2\right)\nonumber\\
	&\quad-\frac{-\text{sgn}(l_{02})\theta(-s)+2\theta(l_{02})\theta(l_{02}^2-s)}{l_{02}-l_{03}}\Bigg( 5\left(\sqrt{l_{02}^2-s}\right)^3\nonumber\\
	&\hspace{1cm}+(q_0^2-\mu^2)\sqrt{l_{02}^2-s}(1+10(x^2-x))+\frac{(q_0^2-\mu^2)^2(x^2-x)^2}{\sqrt{l_{02}^2-s}}\Bigg)\nonumber\\
	&\quad+\frac{-\text{sgn}(l_{03})\theta(-s)+2\theta(l_{03})\theta(l_{03}^2-s)}{l_{02}-l_{03}}\Bigg( 5\left(\sqrt{l_{03}^2-s}\right)^3\nonumber\\
	&\hspace{1cm}+(q_0^2-\mu^2)\sqrt{l_{03}^2-s}(1+10(x^2-x))+\frac{(q_0^2-\mu^2)^2(x^2-x)^2}{\sqrt{l_{03}^2-s}}\Bigg)\Bigg\}\,.
\end{align}

Next, we investigate the case $l_{02}=l_{03}$. We expect the results to be nearly identical (up to some prefactors) to those of the irreducible \boxdiagram diagram, given the similar structure of the baryon propagators. Starting from the case $l_{02}\neq l_{03}$, we clearly have to take the limit $l_{03}\rightarrow l_{02}$. This leads to the appearance of a derivative,
\begin{equation}
	\lim\limits_{l_{03}\rightarrow l_{02}}\frac{f(l_{02})-f(l_{03})}{l_{02}-l_{03}}=\frac{\partial f(l_{02})}{\partial l_{02}}=\frac{\partial f(l_{02})}{\partial \delta_1}\,.
\end{equation}
Then
\begin{align}
	\text{Im}\left(\mathcal V_C^{\crossedboxdiagram\,(=)}\right)&=\frac{1}{16\pi}\int_0^1dx \theta(-s)\left(\frac{15}2s-(q_0^2-\mu^2)(1+10(x^2-x))-15l_{02}^2\right)\nonumber\\
	&\quad-\frac 1{16\pi}\frac\partial{\partial\delta_1}\int_0^1dx\nonumber\\
	&\qquad\times\left(-\text{sgn}(l_{02})\theta(-s)+2\theta(l_{02})\theta(l_{02}^2-s)\right)\Bigg( 5\left(\sqrt{l_{02}^2-s}\right)^3\nonumber\\
	&\hspace{1cm}+(q_0^2-\mu^2)\sqrt{l_{02}^2-s}(1+10(x^2-x))+\frac{(q_0^2-\mu^2)^2(x^2-x)^2}{\sqrt{l_{02}^2-s}}\Bigg)\,,
\end{align}
which can be evaluated numerically. Additional care is needed when exchanging the derivative with the $dx$ integration for the last term proportional to $1/\sqrt{l_{02}^2-s}$; the same problem, and the same solution, appear for the irreducible \boxdiagram diagram, see Sec.~\ref{sec:alternative-planar-box-central}. Eventually, we can rewrite the potential as
\begin{align}
	\text{Im}\left(\mathcal V_{C}^{\crossedboxdiagram\,(=)}\right)
	&=-\frac{1}{16\pi}\int_0^1dx\theta(-s)\left[ 15 l_{02}^2-\frac {15}2s+(q_0^2-\mu^2)(1+10(x^2-x))\right.\nonumber\\
	&\hspace{2cm}\left.-15\vert l_{02}\vert \sqrt{l_{02}^2-s}\right.\nonumber\\
	&\hspace{1.5cm}-\left.\vert l_{02}\vert\frac{(q_0^2-\mu^2)(1+10(x^2-x))}{ \sqrt{l_{02}^2-s}}+ \vert l_{02}\vert \frac{(q_0^2-\mu^2)^2(x^2-x)^2}{\left(\sqrt{l_{02}^2-s}\right)^3} \right]\nonumber\\
	&\quad-\frac{2\theta(2\delta_1+q_0)}{16\pi}\int_0^1dx\theta(l_{02}^2-s)\vert l_{02}\vert\nonumber\\
	&\hspace{2cm}\times\left[ 15 \sqrt{l_{02}^2-s}+\frac{(q_0^2-\mu^2)(1+10(x^2-x))}{ \sqrt{l_{02}^2-s}}\right]\nonumber\\
	&\quad-\frac {2\theta(2\delta_1+q_0)}{8\pi^2}\text{Im}\left(\int_0^1dx\frac{(q_0^2-\mu^2)^2(x^2-x)^2}{l_{02}^2-s}\right.\nonumber\\
	&\hspace{2cm}\left.\times\left[ \frac{l_{02}}{\sqrt{l_{02}^2-s}}\arctanh\left(\frac{l_{02}}{\sqrt{l_{02}^2-s}}\right)-1\right]\right)\nonumber\\
	&\quad +\frac {2\theta(2\delta_1+q_0)}{16\pi}\int_0^1dx\theta(-s)\vert l_{02}\vert \frac{(q_0^2-\mu^2)^2(x^2-x)^2}{\left(\sqrt{l_{02}^2-s}\right)^3}\,,
\end{align}
where the last five lines originate from the anomalous contribution. As in Sec.~\ref{sec:alternative-planar-box-central}, the term with the imaginary part must be evaluated at $\mu+i\epsilon$ in the limit $\epsilon\rightarrow0$. The prefactor $\theta(2\delta_1+q_0)$ ensures that we only consider the anomalous part where it is required.\footnote{It is actually equivalent to $\theta(l_{02})$, since $l_{02}$ does not change sign for a specific diagram considered.} For $\delta_1=q_0=0$, we use $\theta(0)=1/2$.

We used the results of this section to numerically verify our other results for the central contribution of the crossed box diagram, Sec.~\ref{sec:crossed-box-central}. For this, we used the relation $q_0=-\delta m$.

\section{Strangeness-exchange diagrams in momentum space}\label{sec:exchange-diagrams-momentum-space}

In this appendix, we investigate how to include strangeness-exchange diagrams consistently for the complete two-meson exchange potential in momentum space. All results in this paper are computed for the process $B_1(\mathbf p)+B_2(-\mathbf p)\rightarrow B_1'(\mathbf p')+B_2'(-\mathbf p')$ in the center-of-mass frame, where $B_1'=N'$ and $B_2'=Y'$ for the strangeness-exchange diagrams $YN\rightarrow N'Y'$. However, we follow a convention where only the Clebsch--Gordan coefficients of the direct no-strangeness-exchange diagrams $YN\rightarrow Y'N'$ are used to obtain the potential $V(B_1B_2\rightarrow B_1'B_2')$, see Eq.~(\ref{eq:isospin-basis-introduction}). This choice affects the isospin factors $\mathcal I^\text{diagram}(I)$ and thus the isospin-dependent prefactors $\mathcal N^\text{diagram}$: for strangeness-exchange diagrams $YN\rightarrow N'Y'$, they effectively contain the factor $(-1)^{I-I^{1'}-I^{2'}}$, which stems from interchanging the two final-state isospins in the Clebsch--Gordan coefficient. We can then conveniently add up all isospin potentials $V_I$ and multiply the results by the Clebsch--Gordan coefficients.

To include this feature in the kinematic potential $\mathcal V$, we must exchange the outgoing baryons for strangeness-exchange diagrams $YN\rightarrow N'Y'$. The need for this procedure becomes clear from the general structure of the results. The spin-space decomposition of the kinematic potential reads
\begin{equation}
	\mathcal V(\mathbf q)=\mathcal V_C(\mathbf q)\,+\, \mathcal V_S(\mathbf q)\,\boldsymbol{\sigma_1}\cdot\boldsymbol{\sigma_2}\,+\,\mathcal V_T(\mathbf q)\,\boldsymbol{\sigma_1}\cdot\mathbf q\,\boldsymbol{\sigma_2}\cdot\mathbf q\,,\label{eq:direct-potential-in-spin-space}
\end{equation}
where $\mathbf q=\mathbf p'-\mathbf p$ is the three-momentum transfer of the baryons. For direct no-strangeness-transfer diagrams, i.e., $YN\rightarrow Y'N'$, the three-momentum transfer $\mathbf q$ follows the usual definition of the momentum transfer between the final ($Y'$) and initial ($Y$) hyperon. In contrast, for strangeness-exchange diagrams, i.e., $YN\rightarrow N'Y'$, the three-momentum transfer $\mathbf q$ is now defined between the final nucleon ($N'$) and initial hyperon ($Y$). However, we must use a single definition when considering the complete two-meson exchange potential in momentum space. This is achieved by swapping the outgoing baryons of the strangeness-exchange-type diagrams $YN\rightarrow N'Y'$, as visualized in Fig.~\ref{fig:exchange-of-outgoing-baryons}. In order to match the conventions of this swapped potential with those of the direct no-strangeness-transfer diagrams $YN\rightarrow Y'N'$, we perform the following steps. First, a global factor $-1$ accounts for the interchange of the two outgoing baryons (antisymmetry of fermionic states). As a second step, we exchange the spins of the outgoing baryons with the spin-exchange operator $P_\sigma=(1+\boldsymbol{\sigma_1}\cdot\boldsymbol{\sigma_2})/2$. Finally, we replace $\mathbf p'\rightarrow-\mathbf p'$ in the original potential formulated for $YN\rightarrow N'Y'$, so that we effectively follow the chosen convention of the baryon momenta of the direct no-strangeness-transfer diagrams $YN\rightarrow Y'N'$. This further leads to $\mathbf q\rightarrow-\mathbf k$ with $\mathbf k=\mathbf p'+\mathbf p$, while the constant energy transfer $q_0=m_N-m_Y$ remains unchanged. In total, we obtain
\begin{figure}
	\centering
	\begin{tikzpicture}
		\begin{feynman}
			\def \l{2.5cm}
			\def\o{2.cm}
			\vertex at (0,-\l) (ld) {$Y(\mathbf p)$};
			\vertex at (0,0) (lm);
			\vertex at (0,\l) (lu) {$N'(\mathbf p')$};
			\vertex at (\o,-\l) (rd) {$N(-\mathbf p)$};
			\vertex at (\o,0) (rm);
			\vertex at (\o,\l) (ru) {$Y'(-\mathbf p')$};
			\diagram* {
				(ld)--[fermion](lm),
				(lm)--[fermion](lu),
				(rd)--[fermion](rm),
				(rm)--[fermion](ru),
			};
		\end{feynman}
		\draw[fill=lightgray] (1,0) ellipse (1.15cm and 0.4cm);
		\draw[->] (4,0) -- (5,0);
		\begin{feynman}
			\def \l{2.5cm}
			\def\o{9.cm}
			\def\lo{7cm}
			\vertex at (\lo,-\l) (ld) {$Y(\mathbf p)$};
			\vertex at (\lo,0) (lm);
			\vertex at (\lo,\l) (lu) {$Y'(-\mathbf p')$};
			\vertex at (\o,-\l) (rd) {$N(-\mathbf p)$};
			\vertex at (\o,0) (rm);
			\vertex at (\o,\l) (ru) {$N'(\mathbf p')$};
			\diagram* {
				(ld)--[fermion](lm),
				(lm)--[fermion](ru),
				(rd)--[fermion](rm),
				(rm)--[fermion](lu),
			};
		\end{feynman}
		\draw[fill=lightgray] (8,0) ellipse (1.15cm and 0.4cm);
	\end{tikzpicture}
	\caption{Manual exchange of outgoing baryons for strangeness-exchange diagrams $Y(\mathbf p)+N(-\mathbf p)\rightarrow N'(\mathbf p')+Y'(-\mathbf p')$.}
	\label{fig:exchange-of-outgoing-baryons}
\end{figure}
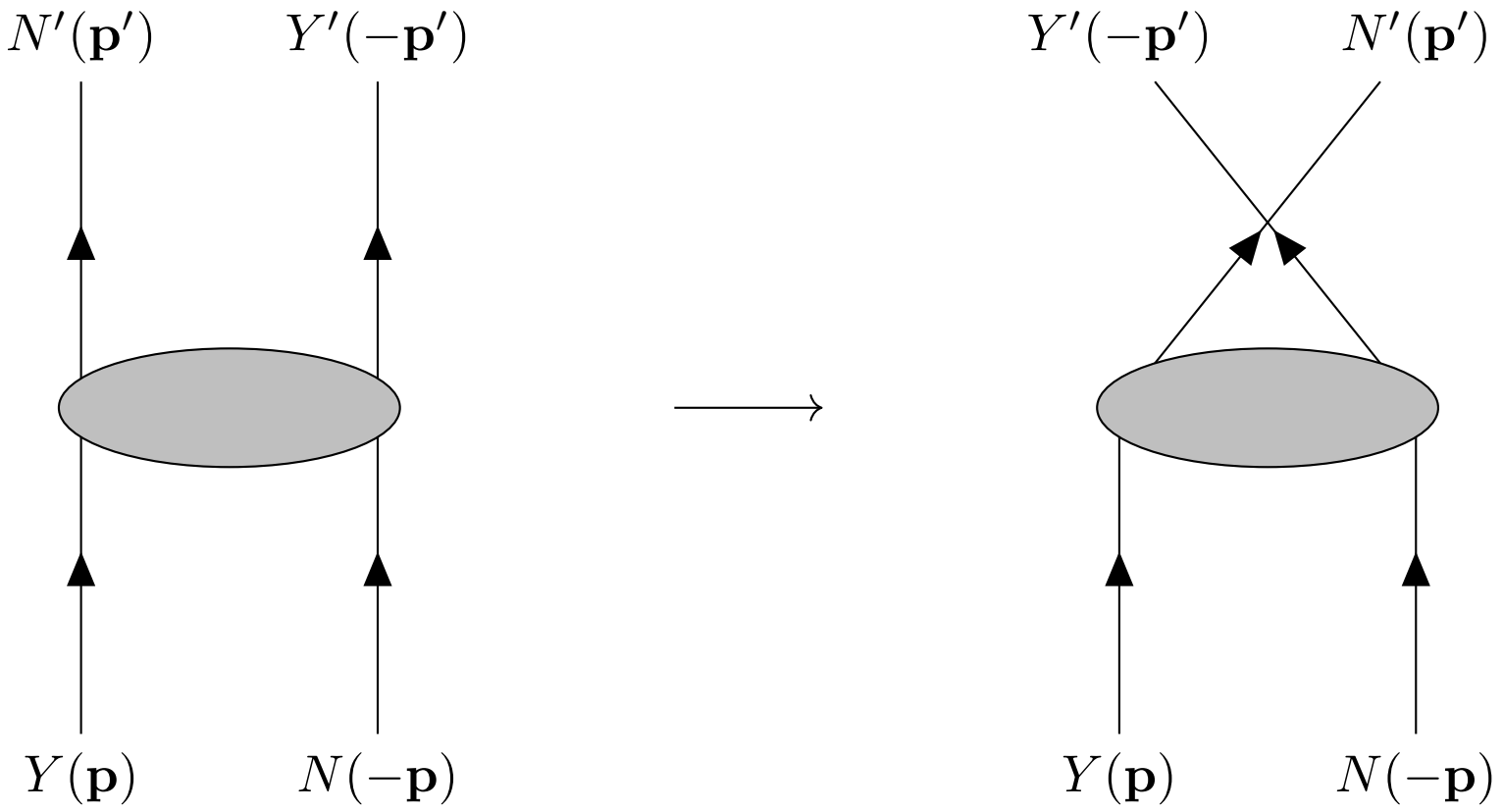
\begin{equation}
	\mathcal V_\text{exch.}(\mathbf k)=-\mathcal V(-\mathbf k)\,P_\sigma\,,
\end{equation}
with
\begin{align}
	\mathcal V_\text{exch.}(\mathbf k)&=-\mathcal V_C(\mathbf k)\,P_\sigma-\mathcal V_S(\mathbf k)\,\boldsymbol{\sigma_1}\cdot\boldsymbol{\sigma_2}\,P_\sigma-\mathcal V_T(\mathbf k)\,\boldsymbol{\sigma_1}\cdot \mathbf k\,\boldsymbol{\sigma_2}\cdot\mathbf k\,P_\sigma\nonumber\\
	&=-\frac { \mathcal V_C(\mathbf k)}2-\frac {3\mathcal V_S(\mathbf k)}2 -\frac {\mathbf k^2\mathcal V_T(\mathbf k)}2\nonumber\\
	&\quad+\left(-\frac {\mathcal V_C(\mathbf k)}2 +\frac {\mathcal V_S(\mathbf k)}2 +\frac {\mathbf k^2 \mathcal V_T(\mathbf k)}2 \right)\,\boldsymbol{\sigma_1}\cdot\boldsymbol{\sigma_2}-\mathcal V_T(\mathbf k)\,\boldsymbol{\sigma_1}\cdot \mathbf k\, \boldsymbol{\sigma_2}\cdot \mathbf k\,.
\end{align}
\bibliographystyle{iopart-num-doi}
\section*{References}
\bibliography{refs.bib}

\end{document}